\documentclass[preprint,prd,aps,showpacs,showkeys,nofootinbib]{revtex4}
\usepackage{amsmath}
\usepackage{amssymb}
\usepackage{diagbox}
\usepackage{adjustbox}
\usepackage{graphicx}
\allowdisplaybreaks
\begin{document}


\title{The 2-loop 3-point integral with 4 propagators}

\author{Tai-Fu Feng\footnote{email:fengtf@hbu.edu.cn}$^{a,b,c}$,
Yang Zhou$^{a,b,c}$, Hai-Bin Zhang$^{a,b,c}$}

\affiliation{$^a$Department of Physics, Hebei University, Baoding, 071002, China}
\affiliation{$^b$Hebei Key Laboratory of High-precision Computation and
Application of Quantum Field Theory, Baoding, 071002, China}
\affiliation{$^c$Hebei Research Center of the Basic Discipline for
Computational Physics, Baoding, 071002, China}

\begin{abstract}
Using methods from combinatorial geometry, we derive analytic representations
of the Feynman integral on each connected component of its domain of definition.
\end{abstract}


\maketitle

\section{Introduction\label{sec1}}
\indent\indent
Extracting the Higgs self-couplings and its couplings to electroweak gauge
bosons from Large Hadron Collider (LHC) data, and thereby precisely testing
the Standard Model (SM), requires the evaluation of multiloop Feynman
integrals involving multiple energy scales~\cite{Heinrich:2020ybq}. Compared
with numerical approaches, such as the differential equation method,
analytic representations of these integrals can substantially reduce
computational costs, particularly memory usage and CPU time, and improve
computational efficiency~\cite{Hidding:2021xot,Gasparotto:2023cdl,Munch2024,
Klausen:2023gui,Caloro:2024lvk,Ananthanarayan:2025nsr}.

Analytic representations of multiloop, multiscale Feynman integrals are
also essential in nonequilibrium statistical physics~\cite{Rammer2007}.
In the imaginary-time formalism, vacuum diagrams determine the logarithm
of the partition function and hence the free energy, pressure, and
effective potential. In the real-time formalism, they contribute to
loop corrections to the effective action, vacuum polarization,
and thermal masses. Furthermore, multiloop self-energy and
three-point diagrams encode higher-order scattering processes
and nonlinear interactions, respectively, and are essential
for precise calculations of collision integrals, transport
coefficients, nonlinear response, and non-Gaussian fluctuations.

Feynman integrals have long been recognized to admit representations
in terms of generalized hypergeometric functions~\cite{Kashiwara1976,
Davydychev1987,Davydychev2000,Davydychev1993NPB,Davydychev3,Davydychev1992JPA,
Davydychev2006,Davydychev1992JMP,Davydychev1991JMP,Davydychev1993,Tarasov2000,
Tarasov2003,Kalmykov2009,Bytev2010,
Kalmykov2011,Bytev2013,Bytev2015,Bytev2016,Kalmykov2012,Kalmykov2017,Davydychev1998,
Davydychev2000a,Davydychev2001a,Davydychev2017,Suzuki2002,Suzuki2003a,Suzuki2003b,
Davydychev2004,Jegerlehner2004,Blumlein2023}, whose arguments are dimensionless
ratios of squared external momenta and internal masses, and whose parameters
depend on the space-time dimension. However, most existing results are
restricted to local power series expansions, and only a limited class of
Feynman integrals can be expressed in terms of well-studied special functions,
such as the Appell and Lauricella functions~\cite{Slater1966,Bailey1964,
Loebbert:2019vcj,Klemm:2019dbm,Bonisch:2020qmm,Kalmykov:2020cqz,Bera:2022ecn,
Ananthanarayan:2021yar,Bera:2024hlq,Mishnyakov:2024rmb,Gombar:2024dlk,
Banik:2026cfo,Brunello:2026kwx}. Whether derived from GKZ hypergeometric
systems~\cite{M.Saito2000,Feng2020,Reichelt:2020vka,Ananthanarayan:2022ntm,
Feng:2022ude,Cruz2019,Klausen2019,Zhang:2023fil,Zhang:2024mxd} or Mellin-Barnes integral
representations~\cite{Dubovyk:2022obc,Banik:2024ann,Banik:2025kwa,Feng2019},
the resulting generalized hypergeometric functions remain insufficiently
understood, particularly regarding the geometric structure of their
singular loci, their local analytic behavior near singularities, and
the systematic analytic continuation of local solutions throughout
the nonsingular domain~\cite{Britto2023,Arkani-Hamed:2022cqe,Mizera:2021icv,Srednyak:2023oyq}.
In this context, GKZ hypergeometric systems, as holonomic systems
with a distinctive combinatorial-geometric structure, admit equivalent
representations as completely integrable linear Pfaffian systems away
from their singular loci~\cite{Hidding:2020ytt,Chestnov:2022alh,Munch:2022ouq,
Tellander:2021xdz,Lairez:2022zkj,Chestnov:2023kww,Caloro:2023cep,
Douglas:2022ynw,Artico:2023jrc,delaCruz:2024xit,Chestnov:2025whi,
Eden:2025frf,Vanhove:2026zrt}.

For generalized hypergeometric functions defined on the generic
stratum of a Grassmannian~\cite{Gelfand1986-1,
Gelfand1986-2,Gelfand1987,Gelfand1992,Feng:2022kgh},
generalized Gauss reciprocal transformation
relations can be systematically derived from their Mellin-Barnes
integral representations~\cite{Barnes1907}, while generalized Gauss-Kummer transformation
relations and adjacent relations can be established by exploiting
the combinatorial geometric structure of the associated matroid~\cite{Oxley2011}.
In particular, both generalized Gauss reciprocal transformations and
generalized Gauss-Kummer transformations induced by involutive
permutations possess the involution property~\cite{Feng:2024xio}, which provides an
important criterion for verifying the validity and internal
consistency of the derived transformation relations. These
three classes of relations not only reveal the underlying
symmetries of generalized hypergeometric functions and the
algebraic connections between functions with different parameter
values, but also provide a systematic mathematical framework
for establishing connection formulas between local solutions
in distinct convergence domains, performing analytic continuation,
and investigating local analytic behavior in the neighborhood of the singular locus.
The functions we usually encounter (such as the Pochhammer functions)
are exactly those obtained by reducing~\cite{Slater1966,Bailey1964}, via the
above relations, the functions on the general stratum to functions on the special
strata of the Grassmannian.

\begin{figure}[ht]
\setlength{\unitlength}{1cm}
\centering
\vspace{0.0cm}\hspace{-1.5cm}
\includegraphics[height=8cm,width=12.0cm]{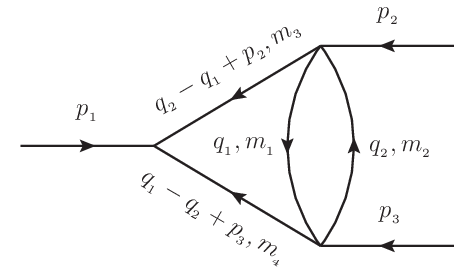}
\vspace{0cm}
\caption[]{The 2-loop 3-point diagram with 4 propagators.}
\label{fig1}
\end{figure}

In this paper, we regard the 2-loop 3-point Feynman integral with 4 propagators
in Fig.~\ref{fig1} as a function on the Grassmannian $G_{_{5,8}}$~\cite{Feng:2022kgh}.
By combining the reciprocal and Kummer relations satisfied by the hypergeometric
functions~\cite{Feng:2024xio} on this manifold with the analytic expressions of the integral
at certain regular points~\cite{Chetyrkin1980,Feng2018},
we obtain its analytic expression on each connected component of
its domain of definition.
Using an extended Griffiths-Dwork reduction, Lairez and Vanhove derived a
second-order Picard-Fuchs operator of degree nine for this integral
in two dimensions, identified its genuine and apparent singularities,
and obtained Liouvillian homogeneous solutions, suggesting a
rational surface geometry for the maximal cut~\cite{Lairez:2022zkj}.
Their analysis was restricted to a one-parameter scaling of the
external momenta. In the massless case, Ussyukina and Davydychev
reduced the 2-loop 3-point integral with 4 propagators
and arbitrary off-shell external momenta to a one-loop triangle
with a dimension-dependent propagator exponent, expressing its
divergent and finite terms in terms of logarithms and
dilogarithms~\cite{Ussyukina1994}.
Neither study provides an explicit multivariate analytic
representation of the integral with general internal masses
in arbitrary space-time dimensions.
The method employed here may also be applicable to the
analytic evaluation of certain improper integrals in
cosmology~\cite{Grimm:2024tbg,Grimm:2025zhv,Hoefnagels:2025cnt,Britto:2026qjn},
offering a new avenue for investigating their analytic structure.

This paper is organized as follows. In Section~\ref{sec2},
we employ the Schwinger parametrization to derive the parametric
representation of the Feynman integral and identify the associated
matroid on the Grassmannian $G_{5,8}$ and its exponent vector.
In Section~\ref{sec3}, we construct a fundamental system of 14 solutions,
each given by a power factor in the split coordinates multiplied
by one of 10 generalized hypergeometric functions.
Section~\ref{sec4} presents the reciprocal and Kummer
relations for these functions and illustrates their involution
properties. In Section~\ref{sec5}, we determine the hypergeometric
representation of the integral near the origin from its analytic
values at 14 regular points and extend it throughout
the nonsingular domain by means of the aforementioned
transformation relations. Conclusions and outlook are
presented in Section~\ref{sec6}.
For brevity, the reciprocal and Gauss-Kummer transformation
relations for the ten classes of generalized hypergeometric functions
are collected in the appendices.

\section{The matroid of the Grassmannian $G_{_{5,8}}$\label{sec2}}
\indent\indent
Applying a Laplace transform to all propagators and integrating over
the loop momenta, we obtain the following expression:
\begin{eqnarray}
&&A(\{p_{_i}^2\},\{m_{_j}^2\})=
{\Big(\Lambda^2\Big)^{5-D}\exp\{i\pi(1-{D\over2})\}
\Gamma(4-D)\over(4\pi)^D(-i)^{4-D}}\int_{S}\omega_{_5}(t)\Big\{t_{_1}t_{_2}+t_{_1}t_{_3}
\nonumber\\
&&\hspace{3.6cm}
+t_{_1}t_{_4}+t_{_2}t_{_3}+t_{_2}t_{_4}\Big\}^{4-3D/2}
\delta(\sum\limits_{j=1}^4t_{_j}m_{_j}^2+t_{_5}\Lambda^2)
\Big[(t_{_1}+t_{_2})t_{_3}t_{_4}p_{_1}^2
\nonumber\\
&&\hspace{3.6cm}
+t_{_1}t_{_2}t_{_3}p_{_2}^2+t_{_1}t_{_2}t_{_4}p_{_3}^2+t_{_5}[t_{_1}t_{_2}+t_{_1}t_{_3}
+t_{_1}t_{_4}+t_{_2}t_{_3}+t_{_2}t_{_4}]\Lambda^2\Big]^{D-4}\;,
\label{DUN-2-3}
\end{eqnarray}
where \(t_{_5}=-1\) defines a hyperplane in 5-dimensional affine space that does
not pass through the origin.

The integral can be realized as a function on a subvariety of the
Grassmannian \(G_{_{5,11}}\). In the corresponding matroid, the five rows
are associated with the local coordinates \(t_{_1},\ldots,t_{_5}\), while
the first five columns represent the power factors \(t_{_j}^0=1\)
\((j=1,\ldots,5)\), respectively. The eleventh column encodes the linear
form \(\sum_{j=1}^4t_jm_j^2+t_5\Lambda^2\) appearing in the argument of the
\(\delta\)-function. The sixth and seventh columns encode the factor
\([t_{_1}t_{_2}+t_{_1}t_{_3}+t_{_1}t_{_4}+t_{_2}t_{_3}+t_{_2}t_{_4}]^{4-3D/2}\),
whose homogeneous quadratic base is rewritten as follows:
\begin{eqnarray}
&&t_{_1}t_{_2}+t_{_1}t_{_3}+t_{_1}t_{_4}+t_{_2}t_{_3}+t_{_2}t_{_4}
\nonumber\\
&&\hspace{-0.5cm}=
z_{_{1,\hat{\sigma}_1(6)}}z_{_{2,\hat{\sigma}_1(7)}}t_{_1}t_{_2}
+z_{_{1,\hat{\sigma}_2(6)}}z_{_{3,\hat{\sigma}_2(7)}}t_{_1}t_{_3}
+z_{_{1,\hat{\sigma}_3(6)}}z_{_{4,\hat{\sigma}_3(7)}}t_{_1}t_{_4}
\nonumber\\
&&\hspace{0.0cm}
+z_{_{2,\hat{\sigma}_4(6)}}z_{_{3,\hat{\sigma}_4(7)}}t_{_2}t_{_3}
+z_{_{2,\hat{\sigma}_5(6)}}z_{_{4,\hat{\sigma}_5(7)}}t_{_2}t_{_4}\;,
\label{DUN-2-3a}
\end{eqnarray}
where $\hat{\sigma}_i,\;(i=1,\;\cdots,\;5)$ are elements of the permutation group
$S_1=\{\hat{\rm I},\;\widehat{(6,7)}\}$ on the column indices $6,\;7$.
By appropriately choosing elements of the permutation group, for instance,
\[\hat{\sigma}_1=\hat{\sigma}_3=\hat{\sigma}_4=\hat{I},\qquad
\hat{\sigma}_2=\hat{\sigma}_5=\widehat{(6,7)},\]
where \(\hat{\rm I}\) denotes the identity permutation and \(\widehat{(6,7)}\) denotes 
the transposition interchanging the sixth and seventh column indices, 
we obtain the following local split coordinates:
\[\begin{aligned}
&z_{_{k,6}}=z_{_{k,7}}=1,\qquad k=1,2,3,4,\
&z_{_{5,6}}=z_{_{5,7}}=0.
\end{aligned}\]
Similarly, using the geometric representation described above, 
the cubic homogeneous polynomial in the integrand can be 
encoded in the eighth, ninth, and tenth columns of the matroid representation 
of the Grassmannian \(G_{_{5,11}}\) as follows:
\begin{eqnarray}
&&(t_{_1}+t_{_2})t_{_3}t_{_4}p_{_1}^2+t_{_1}t_{_2}t_{_3}p_{_2}^2+t_{_1}t_{_2}t_{_4}p_{_3}^2
+t_{_5}[t_{_1}t_{_2}+t_{_1}t_{_3}+t_{_1}t_{_4}+t_{_2}t_{_3}+t_{_2}t_{_4}]\Lambda^2
\nonumber\\
&&\hspace{-0.5cm}=
z_{_{1,\hat{\tau}_1(8)}}z_{_{3,\hat{\tau}_1(9)}}z_{_{4,\hat{\tau}_1(10)}}t_{_1}t_{_3}t_{_4}
+z_{_{2,\hat{\tau}_2(8)}}z_{_{3,\hat{\tau}_2(9)}}z_{_{4,\hat{\tau}_2(10)}}t_{_2}t_{_3}t_{_4}
\nonumber\\
&&\hspace{0.0cm}
+z_{_{1,\hat{\tau}_3(8)}}z_{_{2,\hat{\tau}_3(9)}}z_{_{3,\hat{\tau}_3(10)}}t_{_1}t_{_2}t_{_3}
+z_{_{1,\hat{\tau}_4(8)}}z_{_{2,\hat{\tau}_4(9)}}z_{_{4,\hat{\tau}_4(10)}}t_{_1}t_{_2}t_{_4}
\nonumber\\
&&\hspace{0.0cm}
+z_{_{1,\hat{\tau}_5(8)}}z_{_{2,\hat{\tau}_5(9)}}z_{_{5,\hat{\tau}_5(10)}}t_{_1}t_{_2}t_{_5}
+z_{_{1,\hat{\tau}_6(8)}}z_{_{3,\hat{\tau}_6(9)}}z_{_{5,\hat{\tau}_6(10)}}t_{_1}t_{_3}t_{_5}
\nonumber\\
&&\hspace{0.0cm}
+z_{_{1,\hat{\tau}_7(8)}}z_{_{4,\hat{\tau}_7(9)}}z_{_{5,\hat{\tau}_7(10)}}t_{_1}t_{_4}t_{_5}
+z_{_{2,\hat{\tau}_8(8)}}z_{_{3,\hat{\tau}_8(9)}}z_{_{5,\hat{\tau}_8(10)}}t_{_2}t_{_3}t_{_5}
\nonumber\\
&&\hspace{0.0cm}
+z_{_{2,\hat{\tau}_9(8)}}z_{_{4,\hat{\tau}_9(9)}}z_{_{5,\hat{\tau}_9(10)}}t_{_2}t_{_4}t_{_5}\;,
\label{DUN-2-2d}
\end{eqnarray}
Here, \(\hat{\tau}_i\) \((i=1,\ldots,9)\) are elements of the symmetric group
\[S=\{
\hat{\rm I},\widehat{(8,9)},\widehat{(8,10)},
\widehat{(9,10)},\widehat{(8,9,10)},
\widehat{(8,10,9)}
\}\]
acting on the column indices \(\{8,9,10\}\). By choosing
\[\begin{aligned}
&\hat{\tau}_1=\widehat{(8,10)},\qquad
\hat{\tau}_2=\widehat{(8,10,9)},\
&\hat{\tau}_3=\hat{\tau}_5=\hat{\tau}_7=\hat{\tau}_8=\hat{\rm I},\
&\hat{\tau}_4=\hat{\tau}_6=\hat{\tau}_9=\widehat{(8,9)},
\end{aligned}\]
we obtain the following split coordinates:
\[\begin{aligned}
&z_{_{k,8}}=z_{_{k,9}}=1,\qquad k=1,2,3,4,\qquad z_{_{5,8}}=z_{_{5,9}}=0,\\
&z_{_{1,10}}=z_{_{2,10}}=p_{_1}^2,\qquad
z_{_{3,10}}=p_{_2}^2,\qquad z_{_{4,10}}=p_{_3}^2,\qquad z_{_{5,10}}=\Lambda^2.
\end{aligned}\]

The local split coordinates of the Grassmannian \(G_{_{5,11}}\) can thus 
be expressed as follows:
\begin{eqnarray}
&&\boldsymbol{{\xi}}^\prime=\left(\begin{array}{cc}I_{_5}\;&\Big|\;\boldsymbol{{Z}}^\prime
\end{array}\right)
\label{DUN-2-3e}
\end{eqnarray}
corresponding to the exponent vector
$\boldsymbol{{\beta}}^\prime=(0,0,0,0,0,4-3D/2,4-3D/2,D-4,D-4,D-4,-1)\in{\bf C}^{11}$,
where $I_{_5}$ denotes the identity matrix of rank 5, the $5\times6$ block
matrix $\boldsymbol{{Z}}^\prime$ is
\begin{eqnarray}
&&\boldsymbol{{Z}}^\prime=\left(\begin{array}{cccccc}
1&1&1&1&p_{_1}^2&m_{_1}^2\\1&1&1&1&p_{_1}^2&m_{_2}^2\\1&1&1&1&p_{_2}^2&m_{_3}^2\\
1&1&1&1&p_{_3}^2&m_{_4}^2\\0&0&0&0&\Lambda^2&\Lambda^2
\end{array}\right)\;.
\label{DUN-2-3f}
\end{eqnarray}
Because the sixth, the seventh, the eighth, and the ninth columns in
matroid Eq.(\ref{DUN-2-3f}) coalesce into the same point in projective space
$P^4$, the matroid $\boldsymbol{{\xi}}^{\prime}$ is reduced to the matroid
$\boldsymbol{{\xi}}$ of size $5\times 8$~\cite{Oxley2011}
\begin{eqnarray}
&&\boldsymbol{{\xi}}=\left(\begin{array}{cc}I_{_5}\;&\Big|\;\boldsymbol{{Z}}
\end{array}\right)
\label{DUN-2-3g}
\end{eqnarray}
with the exponent vector $\boldsymbol{{\beta}}=(0,0,0,0,0,-D,D-4,-1)\in{\bf C}^8$, and
\begin{eqnarray}
&&\boldsymbol{{Z}}=\left(\begin{array}{ccc}
1&p_{_1}^2&m_{_1}^2\\1&p_{_1}^2&m_{_2}^2\\1&p_{_2}^2&m_{_3}^2\\1&p_{_3}^2&m_{_4}^2\\0&\Lambda^2&\Lambda^2
\end{array}\right)\;.
\label{DUN-2-3h}
\end{eqnarray}

\section{The geometric configurations and the solution space\label{sec3}}
\indent\indent
The generic stratum of the Grassmannian \(G_{_{5,8}}\) is represented by the matroid
\begin{eqnarray}
&&\boldsymbol{{\xi}}=\left(\begin{array}{cc}I_{_5}\;&\Big|\;\boldsymbol{{Z}}
\end{array}\right)
\label{DUN-3}
\end{eqnarray}
with the exponent vector $\boldsymbol{{\beta}}=(\beta_{_1},\beta_{_2},
\beta_{_3},\beta_{_4},\beta_{_5},\beta_{_6},\beta_{_7},\beta_{_8})\in{\bf C}^8$,
$\sum\beta_{_i}=-5$. Here the $5\times3$ matrix $\boldsymbol{{Z}}$
is written as
\begin{eqnarray}
&&\boldsymbol{{Z}}=\left(\begin{array}{ccc}\xi_{_{1,6}}&\xi_{_{1,7}}&\xi_{_{1,8}}\\
\xi_{_{2,6}}&\xi_{_{2,7}}&\xi_{_{2,8}}\\\xi_{_{3,6}}&\xi_{_{3,7}}&\xi_{_{3,8}}\\
\xi_{_{4,6}}&\xi_{_{4,7}}&\xi_{_{4,8}}\\ \xi_{_{5,6}}&\xi_{_{5,7}}&\xi_{_{5,8}}
\end{array}\right)\;.
\label{DUN-3-a}
\end{eqnarray}
When the split coordinates are assigned as \(\xi_{_{i,6}}=1,\;\xi_{_{5,6}}=\zeta\rightarrow0\),
\(\xi_{_{1,7}}=\xi_{_{2,7}}=p_{_1}^2\), \(\xi_{_{3,7}}=p_{_2}^2\), \(\xi_{_{4,7}}=p_{_3}^2\),
\(\xi_{_{i,8}}=m_{_i}^2\), \((i=1,\cdots,4)\),  and \(\xi_{_{5,7}}=\xi_{_{5,8}}=\Lambda^2\),
the resulting matroid corresponds to the specific stratum of the Grassmannian
embedded by the Feynman integral we are interested in.

The matroid representing the Grassmannian can correspond to several exponential
matrices, and different exponential matrices give rise to different geometric
configurations, hence to different hypergeometric functions. The specific form of
the arguments of the hypergeometric function depends on the chosen spanning
set of the affine space.

The column indices \(a\), \(b\), \(c\), \(d\), \(e\), \(f\), \(g\), \(h\) are distinct elements
of the set \(\{1,\cdots,8\}\). The geometric configurations of the exponent matrices
of the hypergeometric functions are classified into the following types.
\begin{itemize}
\item The configuration \(\mathrm{I}\):
Every $2\times2$ minor of the $5\times3$ matrix formed by the columns
indexed by $a$, $b$, and $c$ vanishes, while every $5\times5$ minor of
the $5\times6$ matrix formed by the columns indexed by $d$, $e$, $f$,
$g$, $h$, together with one of $a$, $b$, or $c$, is nonzero.
This geometric configuration corresponds to the following generalized
hypergeometric function:
\begin{eqnarray}
&&H_{{\rm\mathrm{I}}}\left(\left.\begin{array}{c}
\boldsymbol{a}\\c\end{array}\right| \boldsymbol{x}\right)=
\sum\limits_{\boldsymbol{n}\in\boldsymbol{Z}_+^8}
{(a_{_1})_{|n|_{12}}(a_{_2})_{|n|_{34}}(a_{_3})_{|n|_{56}}
(a_{_4})_{|n|_{78}}(a_{_5})_{|n|_{1357}}(a_{_6})_{|n|_{2468}}\over
\Big[\prod\limits_{i=1}^8n_{_i}!\Big]\;(c)_{|n|}}
\;\boldsymbol{x}^{\boldsymbol{n}}\;,
\label{HF-ConfigI}
\end{eqnarray}
where the parameter vector $\boldsymbol{a}\in\mathbb{C}^6$ appears
in the numerator and the parameter $c\in\mathbb{C}$ appears in the
denominator, with $|n|=|n|_{1\cdots8}=\sum\limits_{i=1}^8n_{_i}$ and
$|n|_{i_1i_2\cdots}=n_{_{i_1}}+n_{_{i_2}}+\cdots$.
Here $(a)_n$ denotes the Pochhammer symbol, and we use the multi-variable
notation $\boldsymbol{x}^{\boldsymbol{n}}=\prod\limits_{i=1}^8x_{_i}^{n_{_i}}$.

\item The geometric configuration \(\mathrm{II}\):
Every $2\times2$ minor of the $5\times2$ matrix formed by the columns indexed
by $a$ and $b$ vanishes; every $3\times3$ minor of the $5\times3$ matrix formed
by the columns indexed by $c$, $d$, and one of $a$ or $b$ vanishes; and the
determinant of the $5\times5$ matrix formed by the columns indexed by $c$,
$e$, $f$, $g$, and $h$ vanishes. This geometric configuration corresponds
to the following generalized hypergeometric function:
\begin{eqnarray}
&&H_{{\rm\mathrm{II}}}
\left(\left.\begin{array}{c}\boldsymbol{a},b\\ \boldsymbol{c}\end{array}\right|
\boldsymbol{x}\right)=
\sum\limits_{\boldsymbol{n}\in\boldsymbol{Z}_+^8}
{(a_{_1})_{|n|_{34}}(a_{_2})_{|n|_{56}}(a_{_3})_{|n|_{78}}
(a_{_4})_{|n|_{2357}}(b)_{-n_1+|n|_{2\cdots8}}\over
\Big[\prod\limits_{i=1}^8n_{_i}!\Big]\;(c_{_1})_{-n_{1}+|n|_{3\cdots8}}
(c_{_2})_{-n_{1}+|n|_{2357}}}
\nonumber\\
&&\hspace{3.5cm}\times
(-1)^{|n|_{1357}}\boldsymbol{x}^{\boldsymbol{n}}\;,
\label{HF-ConfigII}
\end{eqnarray}
where the parameter vector $\boldsymbol{a}\in\mathbb{C}^4$ and the scalar parameter
$b\in\mathbb{C}$ appear in the numerator, and the parameter vector
$\boldsymbol{c}\in\mathbb{C}^2$ appears in the denominator.

\item The geometric configuration \(\mathrm{III}\):
Every $2\times2$ minor of the $5\times2$ matrix formed by the columns
indexed by $a$ and $b$ vanishes; every $4\times4$ minor of the
$5\times4$ matrix formed by the columns indexed by $c$, $d$, $e$,
and one of $a$ or $b$ vanishes; and every $4\times4$ minor of the
$5\times4$ matrix formed by the columns indexed by $c$, $f$, $g$,
and $h$ vanishes. The geometric configuration corresponds to the following
generalized hypergeometric function:
\begin{eqnarray}
&&H_{{\rm\mathrm{III}}}\left(\left.
\begin{array}{c}\boldsymbol{a},b\\ \boldsymbol{c}\end{array}\right|
\boldsymbol{x}\right)=\sum\limits_{\boldsymbol{n}\in\boldsymbol{Z}_+^8}
{(a_{_1})_{|n|_{23}}(a_{_2})_{|n|_{56}}(a_{_3})_{|n|_{78}}
(a_{_4})_{|n|_{2457}}(b)_{-|n|_{13}+|n|_{4\cdots8}}\over
\Big[\prod\limits_{i=1}^8n_{_i}!\Big]\;(c_{_1})_{-n_{1}+|n|_{2457}}
(c_{_2})_{-|n|_{13}+|n|_{5678}}}
\nonumber\\
&&\hspace{3.5cm}\times
(-1)^{|n|_{157}}\boldsymbol{x}^{\boldsymbol{n}}\;,
\label{HF-ConfigIII}
\end{eqnarray}
where the parameter vector $\boldsymbol{a}\in\mathbb{C}^4$ and the scalar
parameter $b\in\mathbb{C}$ appear in the numerator, and the parameter vector
$\boldsymbol{c}\in\mathbb{C}^2$ appears in the denominator.

\item The geometric configuration \(\mathrm{IV}\):
Every \(2\times2\) minor of the \(5\times2\) matrix formed by the columns
indexed by \(a\) and \(b\) vanishes; every \(3\times3\) minor of the
\(5\times3\) matrix formed by the columns indexed by \(c\), \(d\),
and \(e\) vanishes; and the determinant of the \(5\times5\) matrix
formed by the columns indexed by \(c\), \(f\), \(g\), \(h\), and one
of \(a\) or \(b\) vanishes. The geometric configuration corresponds
to the following generalized hypergeometric function:
\begin{eqnarray}
&&H_{{\rm\mathrm{IV}}}\left(\left.
\begin{array}{c}\boldsymbol{a},b\\ \boldsymbol{c}\end{array}\right|
\boldsymbol{x}\right)=\sum\limits_{\boldsymbol{n}\in\boldsymbol{Z}_+^8}
{(a_{_1})_{|n|_{23}}(a_{_2})_{|n|_{45}}(a_{_3})_{|n|_{78}}
(a_{_4})_{|n|_{2467}}(b)_{-|n|_{135}+|n|_{678}}\over
\Big[\prod\limits_{i=1}^8n_{_i}!\Big]\;(c_{_1})_{-n_{1}+|n|_{2467}}
(c_{_2})_{-|n|_{135}+|n|_{78}}}
\nonumber\\
&&\hspace{3.5cm}\times
(-1)^{|n|_{17}}\boldsymbol{x}^{\boldsymbol{n}}\;,
\label{HF-ConfigIV}
\end{eqnarray}
where the parameter vector \(\boldsymbol{a}\in\mathbb{C}^4\) and the scalar
parameter \(b\in\mathbb{C}\) appear in the numerator, and the parameter
vector \(\boldsymbol{c}\in\mathbb{C}^2\) appears in the denominator.

\item The geometric configuration \(\mathrm{V}\):
Every \(2\times2\) minor of the \(5\times2\) matrix formed by the columns
indexed by \(a\) and \(b\) vanishes; every \(4\times4\) minor of the
\(5\times4\) matrix formed by the columns indexed by \(c\), \(d\),
\(e\), and one of \(a\) or \(b\) vanishes; and every \(4\times4\)
minor of the \(5\times4\) matrix formed by the columns indexed by
\(c\), \(f\), \(g\), and \(h\) vanishes. The geometric configuration
corresponds to the following generalized hypergeometric function:
\begin{eqnarray}
&&H_{{\rm\mathrm{V}}}\left(\left.
\begin{array}{c}\boldsymbol{a},b\\ c\end{array}\right| \boldsymbol{x}\right)=
\sum\limits_{\boldsymbol{n}\in\boldsymbol{Z}_+^8}
{(a_{_1})_{|n|_{23}}(a_{_2})_{|n|_{45}}(a_{_3})_{|n|_{67}}
(a_{_4})_{|n|_{1357}}(a_{_5})_{|n|_{2468}}(b)_{-|n|_{1357}+n_{_8}}
\over\Big[\prod\limits_{i=1}^8n_{_i}!\Big]\;(c)_{-n_{1}+|n|_{2468}}}
\nonumber\\
&&\hspace{3.5cm}\times
(-1)^{|n|_{357}}\boldsymbol{x}^{\boldsymbol{n}}\;,
\label{HF-ConfigV}
\end{eqnarray}
where the parameter vector \(\boldsymbol{a}\in\mathbb{C}^4\) and
the scalar parameter \(b\in\mathbb{C}\) appear in the numerator, and
the parameter vector \(\boldsymbol{c}\in\mathbb{C}^2\) appears in the denominator.

\item The geometric configuration \(\mathrm{VI}\):
Every \(2\times2\) minor of the \(5\times2\) matrix formed by the columns
indexed by \(a\) and \(b\) vanishes; every \(3\times3\) minor of the
\(5\times3\) matrix formed by the columns indexed by \(c\), \(d\),
and one of \(a\) or \(b\) vanishes; and the determinant of the \(5\times5\)
matrix formed by the columns indexed by \(e\), \(f\), \(g\), \(h\),
and one of \(a\) or \(b\) vanishes. The geometric configuration corresponds
to the following generalized hypergeometric function:
\begin{eqnarray}
&&H_{{\rm\mathrm{VI}}}\left(\left.
\begin{array}{c}\boldsymbol{a},b\\ c\end{array}\right| \boldsymbol{x}\right)=
\sum\limits_{\boldsymbol{n}\in\boldsymbol{Z}_+^8}
{(a_{_1})_{|n|_{12}}(a_{_2})_{|n|_{34}}(a_{_3})_{|n|_{56}}(a_{_4})_{|n|_{78}}
(a_{_5})_{|n|_{1468}}(b)_{-|n|_{12}+|n|_{357}}\over
\Big[\prod\limits_{i=1}^8n_{_i}!\Big]\;(c)_{-n_{2}+|n|_{3\cdots8}}}
\nonumber\\
&&\hspace{3.5cm}\times
(-1)^{n_{1}}\boldsymbol{x}^{\boldsymbol{n}}\;,
\label{HF-ConfigVI}
\end{eqnarray}
where the parameter vector \(\boldsymbol{a}\in\mathbb{C}^5\)
and the scalar parameter \(b\in\mathbb{C}\) appear in
the numerator, and the scalar parameter \(c\in\mathbb{C}\) appears in the denominator.

\item The geometric configuration \(\mathrm{VII}\):
Every \(3\times3\) minor of the \(5\times3\) matrix formed by the columns
indexed by \(a\), \(b\), and \(c\) vanishes; every \(3\times3\) minor of
the \(5\times3\) matrix formed by the columns indexed by \(c\), \(d\),
and \(e\) vanishes; and every \(4\times4\) minor of the \(5\times4\)
matrix formed by the columns indexed by \(d\), \(f\), \(g\), and \(h\)
vanishes. The geometric configuration corresponds to the following generalized
hypergeometric function:
\begin{eqnarray}
&&H_{{\rm\mathrm{VII}}}\left(\left.
\begin{array}{c}\boldsymbol{a},\boldsymbol{b}\\
\boldsymbol{c}\end{array}\right| \boldsymbol{x}\right)=
\sum\limits_{\boldsymbol{n}\in\boldsymbol{Z}_+^8}
{(a_{_1})_{|n|_{12}}(a_{_2})_{|n|_{56}}(a_{_3})_{|n|_{78}}
(b_{_1})_{-|n|_{12}+|n|_{457}}(b_{_2})_{-|n|_{23}+|n|_{4\cdots8}}
\over\Big[\prod\limits_{i=1}^8n_{_i}!\Big]\;
(c_{_1})_{-|n|_{123}+|n|_{457}}(c_{_2})_{-|n|_{23}+|n|_{5678}}}
\nonumber\\
&&\hspace{3.5cm}\times
(-1)^{|n|_{2357}}\boldsymbol{x}^{\boldsymbol{n}}\;,
\label{HF-ConfigVII}
\end{eqnarray}
where the parameter vectors \(\boldsymbol{a}\in\mathbb{C}^3\) and
\(\boldsymbol{b}\in\mathbb{C}^2\) appear in the numerator, and the
parameter vector \(\boldsymbol{c}\in\mathbb{C}^2\) appears in the denominator.

\item The geometric configuration \(\mathrm{VIII}\):
Every \(3\times3\) minor of the \(5\times3\) matrix formed by the columns
indexed by \(a\), \(b\), and \(c\) vanishes; every \(3\times3\) minor of
the \(5\times3\) matrix formed by the columns indexed by \(d\), \(e\),
and \(f\) vanishes; and every \(4\times4\) minor of the \(5\times4\) matrix
formed by the columns indexed by \(c\), \(d\), \(g\), and \(h\) vanishes.
The geometric configuration corresponds to the following generalized
hypergeometric function:
\begin{eqnarray}
&&H_{{\rm\mathrm{VIII}}}\left(\left.
\begin{array}{c}\boldsymbol{a},\boldsymbol{b}\\
\boldsymbol{c}\end{array}\right| \boldsymbol{x}\right)=
\sum\limits_{\boldsymbol{n}\in\boldsymbol{Z}_+^8}
{(a_{_1})_{|n|_{12}}(a_{_2})_{|n|_{45}}(a_{_3})_{|n|_{78}}
(b_{_1})_{-|n|_{12}+|n|_{467}}(b_{_2})_{-|n|_{235}+|n|_{678}}
\over\Big[\prod\limits_{i=1}^8n_{_i}!\Big]\;
(c_{_1})_{-|n|_{123}+|n|_{467}}(c_{_2})_{-|n|_{235}+|n|_{78}}}
\nonumber\\
&&\hspace{3.5cm}\times
(-1)^{|n|_{237}}\boldsymbol{x}^{\boldsymbol{n}}\;,
\label{HF-ConfigVIII}
\end{eqnarray}
where the parameter vectors \(\boldsymbol{a}\in\mathbb{C}^3\) and
\(\boldsymbol{b}\in\mathbb{C}^2\) appear in the numerator, and the
parameter vector \(\boldsymbol{c}\in\mathbb{C}^2\) appears in the denominator.

\item The geometric configuration \(\mathrm{IX}\):
Every \(2\times2\) minor of the \(5\times2\) matrix formed by the columns
indexed by \(d\) and \(e\) vanishes; every \(4\times4\) minor of the
\(5\times4\) matrix formed by the columns indexed by \(a\), \(b\), \(c\),
and one of \(d\) or \(e\) vanishes; and every \(4\times4\) minor of
the \(5\times4\) matrix formed by the columns indexed by \(f\), \(g\), \(h\),
and one of \(d\) or \(e\) vanishes. The geometric configuration corresponds
to the following generalized hypergeometric function:
\begin{eqnarray}
&&H_{{\rm\mathrm{IX}}}\left(\left.
\begin{array}{c}\boldsymbol{a},b\\
c\end{array}\right| \boldsymbol{x}\right)=
\sum\limits_{\boldsymbol{n}\in\boldsymbol{Z}_+^8}
{(a_{_1})_{|n|_{12}}(a_{_2})_{|n|_{34}}(a_{_3})_{|n|_{56}}
(a_{_4})_{|n|_{78}}(a_{_5})_{|n|_{1368}}(b)_{-|n|_{1234}+|n|_{57}}
\over\Big[\prod\limits_{i=1}^8n_{_i}!\Big]\;(c)_{-|n|_{24}+|n|_{5678}}}
\nonumber\\
&&\hspace{3.5cm}\times
(-1)^{|n|_{13}}\boldsymbol{x}^{\boldsymbol{n}}\;,
\label{HF-ConfigIX}
\end{eqnarray}
where the parameter vector \(\boldsymbol{a}\in\mathbb{C}^5\) and the scalar
parameter \(b\in\mathbb{C}\) appear in the numerator, and the parameter
\(c\in\mathbb{C}\) appears in the denominator.

\item The geometric configuration \(\mathrm{X}\):
Every \(3\times3\) minor of the \(5\times3\) matrix formed by the columns
indexed by \(a\), \(b\), and \(c\) vanishes; every \(3\times3\) minor
of the \(5\times3\) matrix formed by the columns indexed by \(b\),
\(d\), and \(e\) vanishes; and every \(4\times4\) minor of the \(5\times4\)
matrix formed by the columns indexed by \(b\), \(f\), \(g\), and \(h\) vanishes.
The geometric configuration corresponds to the following generalized
hypergeometric function:
\begin{eqnarray}
&&H_{{\rm\mathrm{X}}}\left(\left.
\begin{array}{c}\boldsymbol{a},\boldsymbol{b}\\
c\end{array}\right| \boldsymbol{x}\right)=
\sum\limits_{\boldsymbol{n}\in\boldsymbol{Z}_+^8}{(a_{_1})_{|n|_{12}}(a_{_2})_{|n|_{34}}
(a_{_3})_{|n|_{56}}(a_{_4})_{|n|_{78}}(b_{_1})_{|n|_{168}-|n|_{34}}(b_{_2})_{-|n|_{12}+|n|_{357}}
\over\Big[\prod\limits_{i=1}^8n_{_i}!\Big]\;(c)_{-|n|_{24}+|n|_{5678}}}
\nonumber\\
&&\hspace{3.5cm}\times
(-1)^{|n|_{13}}\boldsymbol{x}^{\boldsymbol{n}}\;,
\label{HF-ConfigX}
\end{eqnarray}
where the parameter vectors \(\boldsymbol{a}\in\mathbb{C}^4\) and
\(\boldsymbol{b}\in\mathbb{C}^2\) appear in the numerator, and the scalar
parameter \(c\in\mathbb{C}\) appears in the denominator.
\end{itemize}

Assigning specific values to the column indices of the matroid in the
above geometric configuration yields the corresponding geometric representation.
The arguments of the hypergeometric functions considered here depend
both on the particular affine span and on the chosen geometric representation.
Fixing five points \(\{1, 2, 3, 4, 5\}\) in general position whose projective span
is \(\mathbb{P}^4\), we present 14 fundamental solutions of the GKZ system
of partial differential equations satisfied by the Feynman integral in question,
which form a basis of the solution space~\cite{Gelfand1986-1}.
\begin{itemize}
\item The expression for
$\Phi_{_{\{12345\}}}^{\rm \mathrm{I}}$ is
\begin{eqnarray}
&&\Phi_{_{\{12345\}}}^{\rm\mathrm{I}}(\{p_{_i}^2\},\{m_{_j}^2\})=
P_{_{\{12345\}}}^{\rm\mathrm{I}}
(\boldsymbol{{\beta}},\boldsymbol{{\xi}})
H_{{\rm\mathrm{I}}}\left(\left.\begin{array}{c}
(a_{_1},a_{_2},a_{_3},a_{_4},a_{_5},a_{_6})\\c\end{array}\right| \boldsymbol{x}\right)\;,
\label{DUN-3-1d}
\end{eqnarray}
where the parameters are $a_{_1}=a_{_2}=a_{_3}=a_{_4}=1$, $a_{_5}=D$,
$a_{_6}=4-D$, and $c=4$. The combined coordinates are written as
\begin{eqnarray}
&&\boldsymbol{x}=({m_{_1}^2\over m_{_2}^2},
{m_{_1}^2\over m_{_2}^2},{m_{_1}^2\over m_{_3}^2},{p_{_2}^2m_{_1}^2\over
p_{_1}^2m_{_3}^2}, {m_{_1}^2\over m_{_4}^2},{p_{_3}^2m_{_1}^2\over p_{_1}^2m_{_4}^2},
0,{m_{_1}^2\over p_{_1}^2})\;,
\label{DUN-3-1e}
\end{eqnarray}
and the power factor is
\begin{eqnarray}
&&P_{_{\{12345\}}}^{\rm\mathrm{I}}
(\boldsymbol{{\beta}},\boldsymbol{{\xi}})
=(p_{_1}^2)^{-a_{_6}}(m_{_1}^2)^{c-1}(m_{_2}^2)^{-a_{_1}}(m_{_3}^2)^{-a_{_2}}
(m_{_4}^2)^{-a_{_3}}(\Lambda^2)^{5-D-a_{_4}}\;.
\label{DUN-3-1f}
\end{eqnarray}
The energy scale $\Lambda$ here is to be interpreted as the renormalization
scale. Since \(x_{_1}= x_{_2}\), we may apply the Bailey transformation~\cite{Bailey1964} to
reduce the double sum over \(x_{_{1,2}}\) to a single sum. However,
the resulting expression is not a function on the Grassmannian, which
complicates the subsequent computation.

\item The expression for
$\Phi_{_{\{12345\}}}^{\rm \mathrm{II}}$ is
\begin{eqnarray}
&&\Phi_{_{\{12345\}}}^{\rm\mathrm{II}}(\{p_{_i}^2\},\{m_{_j}^2\})=
P_{_{\{12345\}}}^{\rm\mathrm{II}}
(\boldsymbol{{\beta}},\boldsymbol{{\xi}})
H_{{\rm\mathrm{II}}}\left(\left.\begin{array}{c}
(a_{_1},a_{_2},a_{_3},a_{_4}),b\\ (c_{_1},c_{_2})\end{array}\right| \boldsymbol{x}\right)\;,
\label{DUN-3-2d}
\end{eqnarray}
where the parameters are $a_{_1}=a_{_2}=a_{_3}=1$, $a_{_4}=c_{_2}=D$,
and $b=c_{_1}=3$.  The combined coordinates are written as
\begin{eqnarray}
&&\boldsymbol{x}=({m_{_1}^2\over m_{_2}^2},1,
{m_{_2}^2\over m_{_3}^2},{p_{_2}^2m_{_2}^2\over p_{_1}^2m_{_3}^2},
{m_{_2}^2\over m_{_4}^2},{p_{_3}^2m_{_2}^2\over p_{_1}^2m_{_4}^2},
0,{m_{_2}^2\over p_{_1}^2})\;,
\label{DUN-3-2e}
\end{eqnarray}
and the power factor is
\begin{eqnarray}
&&P_{_{\{12345\}}}^{\rm\mathrm{II}}(\boldsymbol{{\beta}},\boldsymbol{{\xi}})
=(p_{_1}^2)^{c_{_2}-b-1}(m_{_2}^2)^{c_{_1}-1}(m_{_3}^2)^{-a_{_1}}(m_{_4}^2)^{-a_{_2}}
(\Lambda^2)^{5-D-a_{_3}}\;.
\label{DUN-3-2f}
\end{eqnarray}
Since \(x_{_2} = 1\), we may use the Gauss summation formula to reduce
the number of summations in the above expression by one. However,
the resulting expression is not a function on the Grassmannian,
which complicates the subsequent computation. Actually,
\begin{eqnarray}
&&H_{{\rm\mathrm{II}}}\left(\left.\begin{array}{c}
(a_{_1},a_{_2},a_{_3},a_{_4}),b\\ (c_{_1},c_{_2})\end{array}\right|
\begin{array}{c}(x_{_1},1,x_{_3},x_{_4},\\ x_{_5},x_{_6},0,x_{_8})\end{array}\right)
\nonumber\\
&&\hspace{-0.3cm}=
{\Gamma(c_{_2})\Gamma(c_{_2}-a_{_4}-b)\over\Gamma(c_{_2}-a_{_4})\Gamma(c_{_2}-b)}
\sum\limits_{\substack{\boldsymbol{n}\in\mathbb{Z}_+^8\\ n_{_2}=n_{_7}=0}}
\boldsymbol{x}^{\boldsymbol{n}}
\nonumber\\
&&\hspace{-0.0cm}\times
{(1+a_{_4}-c_{_2})_{n_{_1}}(a_{_1})_{|n|_{34}}(a_{_2})_{|n|_{56}}(a_{_3})_{n_{_8}}
(a_{_4})_{|n|_{35}}(b)_{-n_1+|n|_{34568}}(1+b-c_{_2})_{|n|_{468}}\over
\Big[\prod\limits_{i\neq2,7}^8n_{_i}!\Big]\;(c_{_1})_{-n_{1}+|n|_{34568}}
(1+a_{_4}+b-c_{_2})_{|n|_{34568}}}\;.
\label{DUN-3-2g}
\end{eqnarray}

\item The expression for
$\Phi_{_{\{12345\}}}^{\rm \mathrm{III}}$ is
\begin{eqnarray}
&&\Phi_{_{\{12345\}}}^{\rm\mathrm{III}}(\{p_{_i}^2\},\{m_{_j}^2\})=
P_{_{\{12345\}}}^{\rm\mathrm{III}}
(\boldsymbol{{\beta}},\boldsymbol{{\xi}})
H_{{\rm\mathrm{III}}}\left(\left.\begin{array}{c}
(a_{_1},a_{_2},a_{_3},a_{_4}),b\\ (c_{_1},c_{_2})\end{array}\right| \boldsymbol{x}\right)\;,
\label{DUN-3-3d}
\end{eqnarray}
where the parameters are $a_{_1}=a_{_2}=a_{_3}=1$, $a_{_4}=c_{_1}=D$,
and $b=c_{_2}=2$.  The combined coordinates are written as
\begin{eqnarray}
&&\boldsymbol{x}=({p_{_2}^2m_{_1}^2\over p_{_1}^2m_{_3}^2},1,
{p_{_2}^2m_{_2}^2\over p_{_1}^2m_{_3}^2},{p_{_1}^2\over p_{_2}^2},
{p_{_1}^2m_{_3}^2\over p_{_2}^2m_{_4}^2},{p_{_3}^2m_{_3}^2\over p_{_2}^2m_{_4}^2},0,
{m_{_3}^2\over p_{_2}^2})\;,
\label{DUN-3-3e}
\end{eqnarray}
and the power factor is
\begin{eqnarray}
&&P_{_{\{12345\}}}^{\rm\mathrm{III}}(\boldsymbol{{\beta}},\boldsymbol{{\xi}})
=(p_{_1}^2)^{c_{_1}-a_{_1}-1}(p_{_2}^2)^{-b}(m_{_3}^2)^{c_{_2}-1}
(m_{_4}^2)^{-a_{_2}}(\Lambda^2)^{5-D-a_{_3}}\;.
\label{DUN-3-3f}
\end{eqnarray}
Since \(x_{_2} = 1\), we may use the Gauss summation formula to reduce
the number of summations in the above expression by one
\begin{eqnarray}
&&H_{{\rm\mathrm{III}}}\left(\left.\begin{array}{c}
(a_{_1},a_{_2},a_{_3},a_{_4}),b\\ (c_{_1},c_{_2})\end{array}\right|
\begin{array}{c}(x_{_1},1,x_{_3},x_{_4},\\ x_{_5},x_{_6},0,x_{_8})\end{array}\right)
\nonumber\\
&&\hspace{-0.3cm}=
{\Gamma(c_{_1})\Gamma(c_{_1}-|a|_{14})\over\Gamma(c_{_1}-a_{_1})\Gamma(c_{_1}-a_{_4})}
\sum\limits_{\substack{\boldsymbol{n}\in\mathbb{Z}_+^8\\ n_{_2}=n_{_7}=0}}
(-1)^{|n|_{135}}\boldsymbol{x}^{\boldsymbol{n}}
\nonumber\\
&&\hspace{-0.0cm}\times
{(1+a_{_4}-c_{_1})_{n_{_1}}(a_{_1})_{n_{_3}}(a_{_2})_{|n|_{56}}(a_{_3})_{n_{_8}}
(a_{_4})_{|n|_{45}}(b)_{-|n|_{13}+|n|_{4568}}\over
\Big[\prod\limits_{i\neq2,7}^8n_{_i}!\Big]\;(1+|a|_{14}-c_{_1})_{|n|_{13}}
(c_{_2})_{-|n|_{13}+|n|_{568}}(c_{_1}-a_{_1})_{-|n|_{13}+|n|_{45}}}\;.
\label{DUN-3-3g}
\end{eqnarray}

\item The expression for
$\Phi_{_{\{12345\}}}^{\rm \mathrm{IV}}$ is
\begin{eqnarray}
&&\Phi_{_{\{12345\}}}^{\rm\mathrm{IV}}(\{p_{_i}^2\},\{m_{_j}^2\})=
P_{_{\{12345\}}}^{\rm\mathrm{IV}}
(\boldsymbol{{\beta}},\boldsymbol{{\xi}})
H_{{\rm\mathrm{IV}}}\left(\left.\begin{array}{c}
(a_{_1},a_{_2},a_{_3},a_{_4}),b\\ (c_{_1},c_{_2})\end{array}\right| \boldsymbol{x}\right)\;,
\label{DUN-3-4d}
\end{eqnarray}
where the parameters are  $a_{_1}=a_{_2}=a_{_3}=1$, $a_{_4}=c_{_1}=D$,
and $b=c_{_2}=1$.  The combined coordinates are written as
\begin{eqnarray}
&&\boldsymbol{x}=({p_{_3}^2m_{_1}^2\over p_{_1}^2m_{_4}^2},1,
{p_{_3}^2m_{_2}^2\over p_{_1}^2m_{_4}^2},{p_{_1}^2\over p_{_2}^2},
{p_{_3}^2m_{_3}^2\over p_{_2}^2m_{_4}^2},{p_{_1}^2\over p_{_3}^2},
0,{m_{_4}^2\over p_{_3}^2})\;,
\label{DUN-3-4e}
\end{eqnarray}
and the power factor is
\begin{eqnarray}
&&P_{_{\{12345\}}}^{\rm\mathrm{IV}}(\boldsymbol{{\beta}},\boldsymbol{{\xi}})
=(p_{_1}^2)^{c_{_1}-a_{_1}-1}(p_{_2}^2)^{-a_{_2}}(p_{_3}^2)^{-b}
(m_{_4}^2)^{c_{_2}-1}(\Lambda^2)^{5-D-a_{_3}}\;.
\label{DUN-3-4f}
\end{eqnarray}
Since \(x_{_2} = 1\), we may use the Gauss summation formula to reduce
the number of summations in the above expression by one
\begin{eqnarray}
&&H_{{\rm\mathrm{IV}}}\left(\left.\begin{array}{c}
(a_{_1},a_{_2},a_{_3},a_{_4}),b\\ (c_{_1},c_{_2})\end{array}\right|
\begin{array}{c}(x_{_1},1,x_{_3},x_{_4},\\ x_{_5},x_{_6},0,x_{_8})\end{array}\right)
\nonumber\\
&&\hspace{-0.3cm}=
{\Gamma(c_{_1})\Gamma(c_{_1}-|a|_{14})\over\Gamma(c_{_1}-a_{_1})\Gamma(c_{_1}-a_{_4})}
\sum\limits_{\substack{\boldsymbol{n}\in\mathbb{Z}_+^8\\ n_{_2}=n_{_7}=0}}
(-1)^{|n|_{13}}\boldsymbol{x}^{\boldsymbol{n}}
\nonumber\\
&&\hspace{-0.0cm}\times
{(1+a_{_4}-c_{_1})_{n_{_1}}(a_{_1})_{n_{_3}}(a_{_3})_{|n|_{45}}(a_{_3})_{n_{_8}}
(a_{_4})_{|n|_{46}}(b)_{-|n|_{135}+|n|_{68}}\over
\Big[\prod\limits_{i\neq2,7}^8n_{_i}!\Big]\;(1+|a|_{14}-c_{_1})_{|n|_{13}}
(c_{_2})_{-|n|_{135}+n_{_8}}(c_{_1}-a_{_1})_{-|n|_{13}+|n|_{46}}}\;.
\label{DUN-3-4g}
\end{eqnarray}

\item The expression for
$\Phi_{_{\{12345\}}}^{\rm \mathrm{V}}$ is
\begin{eqnarray}
&&\Phi_{_{\{12345\}}}^{\rm\mathrm{V}}(\{p_{_i}^2\},\{m_{_j}^2\})=
P_{_{\{12345\}}}^{\rm\mathrm{V}}
(\boldsymbol{{\beta}},\boldsymbol{{\xi}})
H_{{\rm\mathrm{V}}}\left(\left.\begin{array}{c}
(a_{_1},a_{_2},a_{_3},a_{_4},a_{_5}),b\\ c\end{array}\right| \boldsymbol{x}\right)\;,
\label{DUN-3-5d}
\end{eqnarray}
where the parameters are  $a_{_1}=a_{_2}=a_{_3}=a_{_4}=1$, $a_{_5}=c=D$,
and $b=0$.  The combined coordinates are written as
\begin{eqnarray}
&&\boldsymbol{x}=({m_{_1}^2\over p_{_1}^2},1,{m_{_2}^2\over p_{_1}^2},
{p_{_1}^2\over p_{_2}^2},{m_{_3}^2\over p_{_2}^2},{p_{_1}^2\over p_{_3}^2},
{m_{_4}^2\over p_{_3}^2},0)\;,
\label{DUN-3-5e}
\end{eqnarray}
and the power factor is
\begin{eqnarray}
&&P_{_{\{12345\}}}^{\rm\mathrm{V}}(\boldsymbol{{\beta}},\boldsymbol{{\xi}})
=(p_{_1}^2)^{c-a_{_1}-1}(p_{_2}^2)^{-a_{_2}}(p_{_3}^2)^{-a_{_3}}
(\Lambda^2)^{5-D-a_{_4}-b}\;.
\label{DUN-3-5f}
\end{eqnarray}
Since \(x_{_2} = 1\), we may use the Gauss summation formula to reduce
the number of summations in the above expression by one
\begin{eqnarray}
&&H_{{\rm\mathrm{V}}}\left(\left.\begin{array}{c}
(a_{_1},a_{_2},a_{_3},a_{_4},a_{_5}),b\\ c\end{array}\right|
\begin{array}{c}(x_{_1},1,x_{_3},x_{_4},\\ x_{_5},x_{_6},x_{_7},0)\end{array}\right)
\nonumber\\
&&\hspace{-0.3cm}=
{\Gamma(c)\Gamma(c-|a|_{15})\over\Gamma(c-a_{_1})\Gamma(c-a_{_5})}
\sum\limits_{\substack{\boldsymbol{n}\in\mathbb{Z}_+^8\\ n_{_2}=n_{_8}=0}}
(-1)^{|n|_{13}}\boldsymbol{x}^{\boldsymbol{n}}
\nonumber\\
&&\hspace{-0.0cm}\times
{(1+a_{_5}-c)_{n_{_1}}(a_{_1})_{n_{_3}}(a_{_2})_{|n|_{45}}(a_{_3})_{|n|_{67}}
(a_{_4})_{|n|_{1357}}(a_{_5})_{|n|_{46}}\over
\Big[\prod\limits_{i\neq2}^7n_{_i}!\Big]\;(1-b)_{|n|_{1357}}
(1+|a|_{15}-c)_{|n|_{13}}(c_{_1}-a_{_1})_{-|n|_{13}+|n|_{46}}}\;.
\label{DUN-3-5g}
\end{eqnarray}

\item The expression for
$\Phi_{_{\{12345\}}}^{\rm \mathrm{VI}}$ is
\begin{eqnarray}
&&\Phi_{_{\{12345\}}}^{\rm\mathrm{VI}}(\{p_{_i}^2\},\{m_{_j}^2\})=
P_{_{\{12345\}}}^{\rm\mathrm{VI}}
(\boldsymbol{{\beta}},\boldsymbol{{\xi}})
H_{{\rm\mathrm{VI}}}\left(\left.\begin{array}{c}
(a_{_1},a_{_2},a_{_3},a_{_4},a_{_5}),b\\ c\end{array}\right| \boldsymbol{x}\right)\;,
\label{DUN-3-6d}
\end{eqnarray}
where the parameters are  $a_{_1}=a_{_2}=a_{_3}=a_{_4}=1$, $a_{_5}=4-D$,
$b=D-1$, and $c=3$. The combined coordinates are written as
\begin{eqnarray}
&&\boldsymbol{x}=(1,{m_{_1}^2\over m_{_2}^2},{m_{_2}^2\over m_{_3}^2},
{p_{_2}^2m_{_2}^2\over p_{_1}^2m_{_3}^2},{m_{_2}^2\over m_{_4}^2},
{p_{_3}^2m_{_2}^2\over p_{_1}^2m_{_4}^2},0,{m_{_2}^2\over p_{_1}^2})\;,
\label{DUN-3-6e}
\end{eqnarray}
and the power factor is
\begin{eqnarray}
&&P_{_{\{12345\}}}^{\rm\mathrm{VI}}(\boldsymbol{{\beta}},\boldsymbol{{\xi}})
=(p_{_1}^2)^{-a_{_5}}(m_{_2}^2)^{c-1}(m_{_3}^2)^{-a_{_2}}(m_{_4}^2)^{-a_{_3}}
(\Lambda^2)^{5-D-a_{_4}}
\label{DUN-3-6f}
\end{eqnarray}
When \(x_{_1}=1\), the Gauss summation formula can be applied to perform
one of the summations explicitly, thereby reducing the multiple
hypergeometric series by one summation index:
\begin{eqnarray}
&&H_{{\rm\mathrm{VI}}}\left(\left.\begin{array}{c}
(a_{_1},a_{_2},a_{_3},a_{_4},a_{_5}),b\\ c\end{array}\right|
\begin{array}{c}(1,x_{_2},x_{_3},x_{_4},\\ x_{_5},x_{_6},0,x_{_8})\end{array}\right)
\nonumber\\
&&\hspace{-0.3cm}=
{\Gamma(1-b)\Gamma(1-|a|_{15}-b)\over\Gamma(1-a_{_1}-b)\Gamma(1-a_{_5}-b)}
\sum\limits_{\substack{\boldsymbol{n}\in\mathbb{Z}_+^8\\ n_{_1}=n_{_7}=0}}
\boldsymbol{x}^{\boldsymbol{n}}
\nonumber\\
&&\hspace{-0.0cm}\times
{(a_{_1})_{n_{_2}}(a_{_2})_{|n|_{34}}(a_{_3})_{|n|_{56}}(a_{_4})_{n_{_8}}
(a_{_5})_{|n|_{468}}(a_{_1}+b)_{|n|_{35}}(a_{_5}+b)_{-n_{_2}+|n|_{34568}}\over
\Big[\prod\limits_{i\neq1,7}^8n_{_i}!\Big]\;(c)_{-n_{_2}+|n|_{34568}}
(|a|_{15}+b)_{|n|_{34568}}}\;.
\label{DUN-3-6g}
\end{eqnarray}

\item The expression for
$\Phi_{_{\{12345\}}}^{\rm \mathrm{VII}}$ is
\begin{eqnarray}
&&\Phi_{_{\{12345\}}}^{\rm\mathrm{VII}}(\{p_{_i}^2\},\{m_{_j}^2\})=
P_{_{\{12345\}}}^{\rm\mathrm{VII}}
(\boldsymbol{{\beta}},\boldsymbol{{\xi}})
H_{{\rm\mathrm{VII}}}\left(\left.\begin{array}{c}
(a_{_1},a_{_2},a_{_3}),(b_{_1},b_{_2})\\(c_{_1},c_{_2})\end{array}\right| \boldsymbol{x}\right)\;,
\label{DUN-3-7d}
\end{eqnarray}
where the parameters are $a_{_1}=a_{_2}=a_{_3}=1$, $b_{_1}=c_{_2}=D-1$,
and $b_{_2}=c_{_1}=2$. The combined coordinates are written as
\begin{eqnarray}
&&\boldsymbol{x}=(1,{p_{_2}^2m_{_1}^2\over p_{_1}^2m_{_3}^2},
{p_{_2}^2m_{_2}^2\over p_{_1}^2m_{_3}^2},{p_{_1}^2\over p_{_2}^2},
{p_{_1}^2m_{_3}^2\over p_{_2}^2m_{_4}^2},{p_{_3}^2m_{_3}^2\over p_{_2}^2m_{_4}^2},
0,{m_{_3}^2\over p_{_2}^2})\;,
\label{DUN-3-7e}
\end{eqnarray}
and the power factor is
\begin{eqnarray}
&&P_{_{\{12345\}}}^{\rm\mathrm{VII}}(\boldsymbol{{\beta}},\boldsymbol{{\xi}})
=(p_{_1}^2)^{c_{_2}-1}(p_{_2}^2)^{-b_{_2}}(m_{_3}^2)^{c_{_1}-1}(m_{_4}^2)^{-a_{_2}}
(\Lambda^2)^{5-D-a_{_3}}
\label{DUN-3-7f}
\end{eqnarray}
When \(x_{_1}=1\), the Gauss summation formula can be applied to perform
one of the summations explicitly, thereby reducing the multiple
hypergeometric series by one summation index:
\begin{eqnarray}
&&H_{{\rm\mathrm{VII}}}\left(\left.\begin{array}{c}
(a_{_1},a_{_2},a_{_3}),(b_{_1},b_{_2})\\ (c_{_1},c_{_2})\end{array}\right|
\begin{array}{c}(1,x_{_2},x_{_3},x_{_4},\\ x_{_5},x_{_6},0,x_{_8})\end{array}\right)
\nonumber\\
&&\hspace{-0.3cm}=
{\Gamma(1-b_{_1})\Gamma(c_{_1}-a_{_1}-b_{_1})\over\Gamma(1-a_{_1}-b_{_1})\Gamma(c_{_1}-b_{_1})}
\sum\limits_{\substack{\boldsymbol{n}\in\mathbb{Z}_+^8\\ n_{_1}=n_{_7}=0}}
(-1)^{|n|_{235}}\boldsymbol{x}^{\boldsymbol{n}}
\nonumber\\
&&\hspace{-0.0cm}\times
{(a_{_1})_{n_{_2}}(1+b_{_1}-c_{_1})_{n_{_3}}(a_{_1}+b_{_1})_{|n|_{45}}
(a_{_2})_{|n|_{56}}(a_{_3})_{n_{_8}}(b_{_2})_{-|n|_{23}+|n|_{4568}}\over
\Big[\prod\limits_{i\neq1,7}^8n_{_i}!\Big]\;(1+a_{_1}+b_{_1}-c_{_1})_{|n|_{23}}
(c_{_1})_{-|n|_{23}+|n|_{45}}(c_{_2})_{-|n|_{23}+|n|_{568}}}\;.
\label{DUN-3-7g}
\end{eqnarray}

\item The expression for
$\Phi_{_{\{12345\}}}^{\rm \mathrm{VIII}}$ is
\begin{eqnarray}
&&\Phi_{_{\{12345\}}}^{\rm\mathrm{VIII}}(\{p_{_i}^2\},\{m_{_j}^2\})=
P_{_{\{12345\}}}^{\rm\mathrm{VIII}}
(\boldsymbol{{\beta}},\boldsymbol{{\xi}})
H_{{\rm\mathrm{VIII}}}\left(\left.\begin{array}{c}
(a_{_1},a_{_2},a_{_3}),(b_{_1},b_{_2})\\(c_{_1},c_{_2})\end{array}\right| \boldsymbol{x}\right)\;,
\label{DUN-3-8d}
\end{eqnarray}
where the parameters are $a_{_1}=a_{_2}=a_{_3}=1$, $b_{_1}=c_{_1}=D-1$,
and $b_{_2}=c_{_2}=1$. The combined coordinates are written as
\begin{eqnarray}
&&\boldsymbol{x}=(1,{p_{_3}^2m_{_1}^2\over p_{_1}^2m_{_4}^2},
{p_{_3}^2m_{_2}^2\over p_{_1}^2m_{_4}^2},{p_{_1}^2\over p_{_2}^2},
{p_{_3}^2m_{_3}^2\over p_{_2}^2m_{_4}^2},{p_{_1}^2\over p_{_3}^2},0,
{m_{_4}^2\over p_{_3}^2})\;,
\label{DUN-3-8e}
\end{eqnarray}
and the power factor is
\begin{eqnarray}
&&P_{_{\{12345\}}}^{\rm\mathrm{VIII}}(\boldsymbol{{\beta}},\boldsymbol{{\xi}})
=(p_{_1}^2)^{c_{_1}-1}(p_{_2}^2)^{-a_{_2}}(p_{_3}^2)^{-b_{_2}}(m_{_4}^2)^{c_{_2}-1}
(\Lambda^2)^{5-D-a_{_3}}\;.
\label{DUN-3-8f}
\end{eqnarray}
When \(x_{_1}=1\), the Gauss summation formula can be applied to perform
one of the summations explicitly, thereby reducing the multiple
hypergeometric series by one summation index:
\begin{eqnarray}
&&H_{{\rm\mathrm{VIII}}}\left(\left.\begin{array}{c}
(a_{_1},a_{_2},a_{_3}),(b_{_1},b_{_2})\\ (c_{_1},c_{_2})\end{array}\right|
\begin{array}{c}(1,x_{_2},x_{_3},x_{_4},\\ x_{_5},x_{_6},0,x_{_8})\end{array}\right)
\nonumber\\
&&\hspace{-0.3cm}=
{\Gamma(1-b_{_1})\Gamma(c_{_1}-a_{_1}-b_{_1})\over\Gamma(1-a_{_1}-b_{_1})\Gamma(c_{_1}-b_{_1})}
\sum\limits_{\substack{\boldsymbol{n}\in\mathbb{Z}_+^8\\ n_{_1}=n_{_7}=0}}
(-1)^{|n|_{23}}\boldsymbol{x}^{\boldsymbol{n}}
\nonumber\\
&&\hspace{-0.0cm}\times
{(a_{_1})_{n_{_2}}(1+b_{_1}-c_{_1})_{n_{_3}}(a_{_2})_{|n|_{45}}
(a_{_1}+b_{_1})_{|n|_{46}}(a_{_3})_{n_{_8}}(b_{_2})_{-|n|_{235}+|n|_{68}}\over
\Big[\prod\limits_{i\neq1,7}^8n_{_i}!\Big]\;(1+a_{_1}+b_{_1}-c_{_1})_{|n|_{23}}
(c_{_1})_{-|n|_{23}+|n|_{46}}(c_{_2})_{-|n|_{235}+n_{_8}}}\;.
\label{DUN-3-8g}
\end{eqnarray}

\item The expression for
$\Phi_{_{\{12345\}}}^{\rm \mathrm{IX}}$ is
\begin{eqnarray}
&&\Phi_{_{\{12345\}}}^{\rm\mathrm{IX}}(\{p_{_i}^2\},\{m_{_j}^2\})=
P_{_{\{12345\}}}^{\rm\mathrm{IX}}
(\boldsymbol{{\beta}},\boldsymbol{{\xi}})
H_{{\rm\mathrm{IV}}}\left(\left.\begin{array}{c}
(a_{_1},a_{_2},a_{_3},a_{_4}),b\\(c_{_1},c_{_2})\end{array}\right| \boldsymbol{x}\right)\;,
\label{DUN-3-9d}
\end{eqnarray}
where the parameters are $a_{_1}=a_{_2}=a_{_3}=a_{_4}=c_{_1}=1$,
and $b_{_1}=c_{_2}=2-D$. The combined coordinates are written as
\begin{eqnarray}
&&\boldsymbol{x}=(0,{m_{_4}^2\over p_{_3}^2},{p_{_1}^2\over p_{_3}^2},
{m_{_3}^2\over p_{_2}^2},{p_{_1}^2\over p_{_2}^2},{m_{_2}^2\over p_{_1}^2},
{m_{_1}^2\over p_{_1}^2},1)\;,
\label{DUN-3-9e}
\end{eqnarray}
and the power factor is
\begin{eqnarray}
&&P_{_{\{12345\}}}^{\rm\mathrm{IX}}(\boldsymbol{{\beta}},\boldsymbol{{\xi}})
=(p_{_1}^2)^{-b}(p_{_2}^2)^{-a_{_2}}(p_{_3}^2)^{-a_{_1}}(\Lambda^2)^{4-D+c_{_1}-a_{_4}}
\label{DUN-3-9f}
\end{eqnarray}
When \(x_{_8}=1\), the Gauss summation formula can be applied to perform
one of the summations explicitly, thereby reducing the multiple
hypergeometric series by one summation index:
\begin{eqnarray}
&&H_{{\rm\mathrm{IV}}}\left(\left.\begin{array}{c}
(a_{_1},a_{_2},a_{_3},a_{_4}),b\\ (c_{_1},c_{_2})\end{array}\right|
\begin{array}{c}(0,x_{_2},x_{_3},x_{_4},\\ x_{_5},x_{_6},x_{_7},1)\end{array}\right)
\nonumber\\
&&\hspace{-0.3cm}=
{\Gamma(c_{_2})\Gamma(c_{_2}-a_{_3}-b)\over\Gamma(c_{_2}-a_{_3})\Gamma(c_{_2}-b)}
\sum\limits_{\substack{\boldsymbol{n}\in\mathbb{Z}_+^8\\ n_{_1}=n_{_8}=0}}
(-1)^{|n|_{35}}\boldsymbol{x}^{\boldsymbol{n}}
\nonumber\\
&&\hspace{-0.0cm}\times
{(a_{_1})_{|n|_{23}}(a_{_2})_{|n|_{45}}(a_{_3})_{n_{_7}}(a_{_4})_{|n|_{2467}}
(b)_{-|n|_{35}+|n|_{67}}(1+b-c_{_2})_{n_{_6}}(1+a_{_3}-c_{_2})_{|n|_{35}}\over
\Big[\prod\limits_{i=2}^7n_{_i}!\Big]\;(1+a_{_3}+b-c_{_2})_{|n|_{67}}
(c_{_1})_{|n|_{2467}}}\;.
\label{DUN-3-9g}
\end{eqnarray}

\item The expression for
$\Phi_{_{\{12345\}}}^{\rm \mathrm{X}}$ is
\begin{eqnarray}
&&\Phi_{_{\{12345\}}}^{\rm\mathrm{X}}(\{p_{_i}^2\},\{m_{_j}^2\})=
P_{_{\{12345\}}}^{\rm\mathrm{X}}
(\boldsymbol{{\beta}},\boldsymbol{{\xi}})
H_{{\rm\mathrm{IX}}}\left(\left.\begin{array}{c}
(a_{_1},a_{_2},a_{_3},a_{_4},a_{_5}),b\\ c\end{array}\right| \boldsymbol{x}\right)\;,
\label{DUN-3-10d}
\end{eqnarray}
where the parameters are $a_{_1}=a_{_2}=a_{_3}=a_{_4}=c_{_1}=1$,
and $b_{_1}=c_{_2}=2-D$. The combined coordinates are written as
\begin{eqnarray}
&&\boldsymbol{x}=({p_{_1}^2\over p_{_2}^2},{m_{_1}^2\over m_{_3}^2},
{p_{_1}^2\over p_{_2}^2},{m_{_2}^2\over m_{_3}^2},{m_{_3}^2\over m_{_4}^2},
{p_{_3}^2m_{_3}^2\over p_{_2}^2m_{_4}^2},0,{m_{_3}^2\over p_{_2}^2})\;,
\label{DUN-3-10e}
\end{eqnarray}
and the power factor is
\begin{eqnarray}
&&P_{_{\{12345\}}}^{\rm\mathrm{X}}(\boldsymbol{{\beta}},\boldsymbol{{\xi}})
=(p_{_1}^2)^{-a_{_5}}(m_{_3}^2)^{c-1}(m_{_4}^2)^{-a_{_3}}(\Lambda^2)^{5-D-a_{_4}}
\label{DUN-3-10f}
\end{eqnarray}

\item The expression for
$\Phi_{_{\{12345\}}}^{\rm \mathrm{XI}}$ is
\begin{eqnarray}
&&\Phi_{_{\{12345\}}}^{\rm\mathrm{XI}}(\{p_{_i}^2\},\{m_{_j}^2\})=
P_{_{\{12345\}}}^{\rm\mathrm{XI}}
(\boldsymbol{{\beta}},\boldsymbol{{\xi}})
H_{{\rm\mathrm{VII}}}\left(\left.\begin{array}{c}
(a_{_1},a_{_2},a_{_3}),(b_{_1},b_{_2})\\(c_{_1},c_{_2})\end{array}\right| \boldsymbol{x}\right)\;,
\label{DUN-3-11d}
\end{eqnarray}
where the parameters are  $a_{_1}=a_{_2}=a_{_3}=1$, $b_{_1}=c_{_2}=0$,
and $b_{_2}=c_{_1}=3-D$. The combined coordinates are written as
\begin{eqnarray}
&&\boldsymbol{x}=({m_{_4}^2\over p_{_3}^2},0,{p_{_2}^2\over p_{_3}^2},
{p_{_3}^2m_{_3}^2\over p_{_2}^2m_{_4}^2},{p_{_3}^2m_{_2}^2\over p_{_2}^2m_{_4}^2},
{p_{_1}^2\over p_{_2}^2},{p_{_3}^2m_{_1}^2\over p_{_2}^2m_{_4}^2},
{p_{_1}^2\over p_{_2}^2})\;,
\label{DUN-3-11e}
\end{eqnarray}
and the power factor is
\begin{eqnarray}
&&P_{_{\{12345\}}}^{\rm\mathrm{XI}}(\boldsymbol{{\beta}},\boldsymbol{{\xi}})
=(p_{_2}^2)^{-b_{_2}}(p_{_3}^2)^{c_{_2}-1}(m_{_4}^2)^{-b_{_1}}(\Lambda^2)^{5-D-a_{_1}}
\label{DUN-3-11f}
\end{eqnarray}

\item The expression for
$\Phi_{_{\{12345\}}}^{\rm \mathrm{XII}}$ is
\begin{eqnarray}
&&\Phi_{_{\{12345\}}}^{\rm\mathrm{XII}}(\{p_{_i}^2\},\{m_{_j}^2\})=
P_{_{\{12345\}}}^{\rm\mathrm{XII}}
(\boldsymbol{{\beta}},\boldsymbol{{\xi}})
H_{{\rm\mathrm{III}}}\left(\left.\begin{array}{c}
(a_{_1},a_{_2},a_{_3},a_{_4}),b\\(c_{_1},c_{_2})\end{array}\right| \boldsymbol{x}\right)\;,
\label{DUN-3-12d}
\end{eqnarray}
where the parameters are $a_{_1}=a_{_2}=a_{_3}=a_{_4}=c_{_1}=1$,
and $b=c_{_2}=3-D$. The combined coordinates are written as
\begin{eqnarray}
&&\boldsymbol{x}=(0,{m_{_4}^2\over p_{_3}^2},{p_{_2}^2\over p_{_3}^2},
{m_{_3}^2\over p_{_2}^2},{m_{_2}^2\over p_{_2}^2},{p_{_1}^2\over p_{_2}^2},
{m_{_1}^2\over p_{_2}^2},{p_{_1}^2\over p_{_2}^2})\;,
\label{DUN-3-12e}
\end{eqnarray}
and the power factor is
\begin{eqnarray}
&&P_{_{\{12345\}}}^{\rm\mathrm{XII}}(\boldsymbol{{\beta}},\boldsymbol{{\xi}})
=(p_{_2}^2)^{-b}(p_{_3}^2)^{-a_{_1}}(\Lambda^2)^{4-D+c_{_1}-a_{_4}}
\label{DUN-3-12f}
\end{eqnarray}

\item The expression for
$\Phi_{_{\{12345\}}}^{\rm \mathrm{XIII}}$ is
\begin{eqnarray}
&&\Phi_{_{\{12345\}}}^{\rm\mathrm{XIII}}(\{p_{_i}^2\},\{m_{_j}^2\})=
P_{_{\{12345\}}}^{\rm\mathrm{XIII}}
(\boldsymbol{{\beta}},\boldsymbol{{\xi}})
H_{{\rm\mathrm{VI}}}\left(\left.\begin{array}{c}
(a_{_1},a_{_2},a_{_3},a_{_4},a_{_5}),b\\c\end{array}\right| \boldsymbol{x}\right)\;,
\label{DUN-3-13d}
\end{eqnarray}
where the parameters are $a_{_1}=a_{_2}=a_{_3}=a_{_4}=1$, $a_{_5}=c=4-D$,
and $b=0$. The combined coordinates are written as
\begin{eqnarray}
&&\boldsymbol{x}=({m_{_4}^2\over p_{_3}^2},0,{m_{_3}^2\over m_{_4}^2},
{p_{_2}^2\over p_{_3}^2},{m_{_2}^2\over m_{_4}^2},{p_{_1}^2\over p_{_3}^2},
{m_{_1}^2\over m_{_4}^2},{p_{_1}^2\over p_{_3}^2})\;,
\label{DUN-3-13e}
\end{eqnarray}
and the power factor is
\begin{eqnarray}
&&P_{_{\{12345\}}}^{\rm\mathrm{XIII}}(\boldsymbol{{\beta}},\boldsymbol{{\xi}})
=(p_{_3}^2)^{-a_{_5}}(m_{_4}^2)^{-b}(\Lambda^2)^{5-D-a_{_1}}
\label{DUN-3-13f}
\end{eqnarray}

\item The expression for
$\Phi_{_{\{12345\}}}^{\rm \mathrm{XIV}}$ is
\begin{eqnarray}
&&\Phi_{_{\{12345\}}}^{\rm\mathrm{XIV}}(\{p_{_i}^2\},\{m_{_j}^2\})=
P_{_{\{12345\}}}^{\rm\mathrm{XIV}}
(\boldsymbol{{\beta}},\boldsymbol{{\xi}})
H_{{\rm\mathrm{II}}}\left(\left.\begin{array}{c}
(a_{_1},a_{_2},a_{_3},a_{_4}),b\\(c_{_1},c_{_2})\end{array}\right| \boldsymbol{x}\right)\;,
\label{DUN-3-14d}
\end{eqnarray}
where the parameters are $a_{_1}=a_{_2}=a_{_3}=a_{_4}=c_{_2}=1$,
and $b=c_{_1}=4-D$. The combined coordinates are written as
\begin{eqnarray}
&&\boldsymbol{x}=(0,{m_{_4}^2\over p_{_3}^2},{m_{_3}^2\over p_{_3}^2},
{p_{_2}^2\over p_{_3}^2},{m_{_2}^2\over p_{_3}^2},{p_{_1}^2\over p_{_3}^2},
{m_{_1}^2\over p_{_3}^2},{p_{_1}^2\over p_{_3}^2})\;,
\label{DUN-3-14e}
\end{eqnarray}
and the power factor is
\begin{eqnarray}
&&P_{_{\{12345\}}}^{\rm\mathrm{XIV}}(\boldsymbol{{\beta}},\boldsymbol{{\xi}})
=(p_{_3}^2)^{-b}(\Lambda^2)^{4-D+c_{_2}-a_{_4}}\;.
\label{DUN-3-14f}
\end{eqnarray}
\end{itemize}

The 14 solutions presented above form a basis for the solution space on
a connected component of a subdomain $|p_{_3}^2|>\max(|p_{_1}^2|,|p_{_2}^2|,
m_{_1}^2,\cdots,m_{_4}^2)$ of the domain of definition.
Within this connected component, the Feynman integral can be expressed
as a linear combination of the 14 basis solutions introduced above,
\begin{eqnarray}
&&A_{_{DU}}(\{p_{_i}^2\},\{m_{_j}^2\})=\sum\limits_{\alpha=
{\rm \mathrm{I}}}^{{\rm \mathrm{XIV}}}
C_{_\alpha}\Phi_{_{\{12345\}}}^{\alpha}(\{p_{_i}^2\},\{m_{_j}^2\})\;.
\label{FeyInte-4}
\end{eqnarray}
Evaluating the Feynman integral and the basis solutions at 14 selected
regular points yields a system of linear equations for the 14 expansion
coefficients. A necessary and sufficient condition for this system to
admit a solution is that the matrix formed by evaluating the 14
basis solutions at these 14 regular points be nonsingular.

The singular loci of Feynman integrals typically consist of a finite
union of hyperplanes and other hypersurfaces, which may partition
the real kinematic domain into distinct connected components.
The associated branch cuts may give rise to nontrivial
discontinuities between boundary values taken on opposite sides of the cuts.
To establish analytic continuation relations between the local
solutions in different connected components of the nonsingular domain,
we employ the generalized Gauss reciprocal
and Gauss-Kummer relations for the ten classes of generalized
hypergeometric functions defined in Eqs.~(\ref{HF-ConfigI})-(\ref{HF-ConfigX}).
The former are derived from their Mellin-Barnes integral representations,
while the latter follow from the equivalence of their geometric
representations under changes of spanning sets in the
projective space \(\mathbb{P}^4\).

\section{Reciprocal and Kummer relations\label{sec4}}
\indent\indent
For the multivariable generalized hypergeometric functions considered in
this work, the reciprocal transformation with respect to any individual
variable \(x_{_i}\) can be derived from the corresponding Mellin-Barnes integral
representation by applying the residue theorem. To provide
a unified description of such transformations, we introduce the reciprocal
transformation operator \(\widehat{\mathrm{Inv}}_{x_{_i}}\), which represents
the transformation of the function induced by the substitution
\(x_{_i}\mapsto x_{_i}^{-1}\). Since applying the same reciprocal transformation
twice recovers the original function, this operator satisfies the involution relation
\(\widehat{\mathrm{Inv}}_{x_{_i}}^{2}=\hat{\mathrm{I}}\),
where \(\hat{\mathrm{I}}\) denotes the identity operator.

For instance, applying the reciprocal transformation operator
\(\widehat{\mathrm{Inv}}_{x_{_3}}\) to the generalized hypergeometric function
associated with the second geometric configuration yields the following
transformation relation:
\begin{eqnarray}
&&\widehat{\mathrm{Inv}}_{x_{_3}}H_{{\rm\mathrm{II}}}
\left(\left.\begin{array}{c}(a_{_1},a_{_2},a_{_3},a_{_4}),b\\ (c_{_1},c_{_2})
\end{array}\right|\left.\begin{array}{c}
(x_{_1},x_{_2},x_{_3},x_{_4},\\x_{_5},x_{_6},x_{_7},x_{_8})\end{array}\right.\right)
\nonumber\\
&&\hspace{-0.5cm}=
{\Gamma(c_{_1})\Gamma(c_{_2})\Gamma(a_{_1}-b)\Gamma(a_{_4}-b)\over\Gamma(a_{_1})
\Gamma(a_{_4})\Gamma(c_{_1}-b)\Gamma(c_{_2}-b)}x_{_3}^{-b}
\nonumber\\
&&\hspace{0.0cm}\times
H_{{\rm\mathrm{II}}}\left(\left.\begin{array}{c}
(1-c_{_1}+b,a_{_2},a_{_3},1-c_{_2}+b),
b\\(1-a_{_1}+b,1-a_{_4}+b)\end{array}\right|\left.\begin{array}{c}
(x_{_1}x_{_3},{x_{_4}\over x_{_3}},{1\over x_{_3}},{x_{_2}\over x_{_3}},\\
{x_{_6}\over x_{_3}},{x_{_5}\over x_{_3}},{x_{_8}\over x_{_3}},
{x_{_7}\over x_{_3}})\end{array}\right.\right)
\nonumber\\
&&\hspace{0.0cm}
+{\Gamma(c_{_1})\Gamma(c_{_2})\Gamma(a_{_1}-a_{_4})\Gamma(b-a_{_4})\over
\Gamma(a_{_1})\Gamma(b)\Gamma(c_{_1}-a_{_4})\Gamma(c_{_2}-a_{_4})}x_{_3}^{-a_{_4}}
\nonumber\\
&&\hspace{0.0cm}\times
H_{{\rm\mathrm{IV}}}\left(\left.\begin{array}{c}
(a_{_2},a_{_3},1-c_{_2}+a_{_4},a_{_4}),
1-c_{_1}+a_{_4}\\(1-a_{_1}+a_{_4},1-b+a_{_4})\end{array}\right|\left.\begin{array}{c}
(x_{_4},{x_{_5}\over x_{_3}},x_{_6},{x_{_7}\over x_{_3}},\\
x_{_8},{x_{_2}\over x_{_3}},{1\over x_{_3}},x_{_1})\end{array}\right.\right)
\nonumber\\
&&\hspace{0.0cm}
+{\Gamma(c_{_1})\Gamma(c_{_2})\Gamma(a_{_4}-a_{_1})\Gamma(b-a_{_1})\over\Gamma(a_{_4})\Gamma(b)
\Gamma(c_{_1}-a_{_1})\Gamma(c_{_2}-a_{_1})}x_{_3}^{-a_{_1}}
\nonumber\\
&&\hspace{0.0cm}\times
H_{{\rm\mathrm{VII}}}\left(\left.\begin{array}{c}(a_{_1},a_{_2},a_{_3}),
(a_{_4}-a_{_1},b-a_{_1})\\(c_{_1}-a_{_1},c_{_2}-a_{_1})\end{array}\right|\left.\begin{array}{c}
({x_{_4}\over x_{_3}},{1\over x_{_3}},x_{_1},x_{_2},\\
x_{_5},x_{_6},x_{_7},x_{_8})\end{array}\right.\right)\;.
\label{HF-ConfigII-11}
\end{eqnarray}
Here, the expression on the right-hand side represents the analytic
continuation of the generalized hypergeometric function on the
left-hand side, under the action of the reciprocal transformation
operator, from the specified connected component of its domain to
the other connected components.
Building upon the above transformation relations, we further apply the
reciprocal transformation operators \(\widehat{\mathrm{Inv}}_{x_{_3}}\),
\(\widehat{\mathrm{Inv}}_{x_{_7}}\), and \(\widehat{\mathrm{Inv}}_{x_{_2}}\)
to the generalized hypergeometric functions associated with the second,
fourth, and seventh geometric configurations:
\begin{eqnarray}
&&\widehat{\mathrm{Inv}}_{x_{_7}}H_{{\rm\mathrm{IV}}}
\left(\left.\begin{array}{c}(a_{_1},a_{_2},a_{_3},a_{_4}),b\\ (c_{_1},c_{_2})
\end{array}\right|\left.\begin{array}{c}
(x_{_1},x_{_2},x_{_3},x_{_4},\\x_{_5},x_{_6},x_{_7},x_{_8})\end{array}\right.\right)
\nonumber\\
&&\hspace{-0.5cm}=
{\Gamma(a_{_4}-a_{_3})\Gamma(b-a_{_3})\Gamma(c_{_1})\Gamma(c_{_2})\over\Gamma(a_{_4})
\Gamma(b)\Gamma(c_{_1}-a_{_3})\Gamma(c_{_2}-a_{_3})}x_{_7}^{-a_{_3}}
\nonumber\\
&&\hspace{0.0cm}\times
H_{{\rm\mathrm{IV}}}\left(\left.\begin{array}{c}
(a_{_1},a_{_2},a_{_3},1-c_{_2}+a_{_3}),1-c_{_1}+a_{_3}\\
(1-b+a_{_3},1-a_{_4}+a_{_3})\end{array}\right|\left.\begin{array}{c}
(x_{_6},x_{_3},x_{_2},x_{_5},\\
x_{_4},x_{_1},{1\over x_{_7}},{x_{_8}\over x_{_7}})\end{array}\right.\right)
\nonumber\\
&&\hspace{0.0cm}
+{\Gamma(a_{_3}-a_{_4})\Gamma(b-a_{_4})\Gamma(c_{_1})\Gamma(c_{_2})\over\Gamma(a_{_3})
\Gamma(b)\Gamma(c_{_1}-a_{_4})\Gamma(c_{_2}-a_{_4})}x_{_7}^{-a_{_4}}
\nonumber\\
&&\hspace{0.0cm}\times
H_{{\rm\mathrm{II}}}\left(\left.\begin{array}{c}
(a_{_1},a_{_2},1-c_{_1}+a_{_4},a_{_4}),1-c_{_2}+a_{_4}\\
(1-b+a_{_4},1-a_{_3}+a_{_4})\end{array}\right|\left.\begin{array}{c}
(x_{_8},{x_{_6}\over x_{_7}},{x_{_2}\over x_{_7}},x_{_3},\\
{x_{_4}\over x_{_7}},x_{_5},{1\over x_{_7}},x_{_1})\end{array}\right.\right)
\nonumber\\
&&\hspace{0.0cm}
+{\Gamma(a_{_3}-b)\Gamma(a_{_4}-b)\Gamma(c_{_1})\Gamma(c_{_2})\over\Gamma(a_{_3})
\Gamma(a_{_4})\Gamma(c_{_1}-b)\Gamma(c_{_2}-b)}x_{_7}^{-b}
\nonumber\\
&&\hspace{0.0cm}\times
H_{{\rm\mathrm{VII}}}\left(\left.\begin{array}{c}
(1-c_{_2}+b,a_{_2},a_{_1}),(a_{_3}-b,a_{_4}-b)\\
(c_{_1}-b,1-b)\end{array}\right|\left.\begin{array}{c}
({x_{_6}\over x_{_7}},{1\over x_{_7}},{x_{_8}\over x_{_7}},x_{_1}x_{_7},\\
x_{_5}x_{_7},x_{_4},x_{_3}x_{_7},x_{_2})\end{array}\right.\right)\;,
\label{HF-ConfigIV-23}
\end{eqnarray}
and
\begin{eqnarray}
&&\widehat{\mathrm{Inv}}_{x_{_2}}H_{{\rm\mathrm{VII}}}
\left(\left.\begin{array}{c}(a_{_1},a_{_2},a_{_3}),(b_{_1},b_{_2})\\ (c_{_1},c_{_2})
\end{array}\right|\left.\begin{array}{c}
(x_{_1},x_{_2},x_{_3},x_{_4},\\x_{_5},x_{_6},x_{_7},x_{_8})\end{array}\right.\right)
\nonumber\\
&&\hspace{-0.5cm}=
{\Gamma(1-a_{_1}-c_{_1})\Gamma(1-a_{_1}-c_{_2})\Gamma(1-b_{_1})\Gamma(1-b_{_2})\over
\Gamma(1-a_{_1}-b_{_1})\Gamma(1-a_{_1}-b_{_2})\Gamma(1-c_{_1})\Gamma(1-c_{_2})}x_{_2}^{-a_{_1}}
\nonumber\\
&&\hspace{0.0cm}\times
H_{{\rm\mathrm{II}}}\left(\left.\begin{array}{c}
(a_{_1},a_{_2},a_{_3},a_{_1}+b_{_1}),a_{_1}+b_{_2}\\ (a_{_1}+c_{_1},a_{_1}+c_{_2})
\end{array}\right| \left.\begin{array}{c}
(x_{_3},x_{_4},{1\over x_{_2}},{x_{_1}\over x_{_2}},\\
x_{_5},x_{_6},x_{_7},x_{_8})\end{array}\right.\right)
\nonumber\\
&&\hspace{0.0cm}
+{\Gamma(-1+a_{_1}+c_{_1})\Gamma(1-b_{_1})\Gamma(1-b_{_2})\Gamma(c_{_1}-c_{_2})\over
\Gamma(a_{_1})\Gamma(c_{_1}-b_{_1})\Gamma(c_{_1}-b_{_2})\Gamma(1-c_{_2})}x_{_2}^{-1+c_{_1}}
\nonumber\\
&&\hspace{0.0cm}\times
H_{{\rm\mathrm{VII}}}\left(\left.\begin{array}{c}
(1+b_{_2}-c_{_1},a_{_2},a_{_3}),(c_{_1}-c_{_2},-1+a_{_1}+c_{_1})\\
(c_{_1},c_{_1}-b_{_1})\end{array}\right| \left.\begin{array}{c}
(x_{_4},{1\over x_{_2}},{x_{_3}\over x_{_2}},x_{_1}\\
x_{_2}x_{_6},x_{_2}x_{_5},x_{_2}x_{_8},x_{_2}x_{_7})\end{array}\right.\right)
\nonumber\\
&&\hspace{0.0cm}
+{\Gamma(-1+a_{_1}+c_{_2})\Gamma(1-b_{_1})\Gamma(1-b_{_2})\Gamma(c_{_2}-c_{_1})\over
\Gamma(a_{_1})\Gamma(c_{_2}-b_{_1})\Gamma(c_{_2}-b_{_2})\Gamma(1-c_{_1})}x_{_2}^{-1+c_{_2}}
\nonumber\\
&&\hspace{0.0cm}\times
H_{{\rm\mathrm{IV}}}\left(\left.\begin{array}{c}
(a_{_3},a_{_2},1+b_{_1}-c_{_2},1+b_{_2}-c_{_2}),1-c_{_2}\\
(1+c_{_1}-c_{_2},2-a_{_1}-c_{_2})\end{array}\right| \left.\begin{array}{c}
(x_{_2}x_{_4},x_{_8},x_{_2}x_{_7},x_{_6},\\
x_{_2}x_{_5},{x_{_1}\over x_{_2}},{1\over x_{_2}},{x_{_3}\over x_{_2}})
\end{array}\right.\right)\;.
\label{HF-ConfigVII-8}
\end{eqnarray}
By employing Euler's reflection formula for the Gamma function,
\[\Gamma(a)\Gamma(1-a)=\frac{\pi}{\sin(\pi a)},\] and performing the
necessary simplifications, we obtain the following relation:
\begin{eqnarray}
&&\widehat{\mathrm{Inv}}_{x_{_3}}^2H_{{\rm\mathrm{II}}}
\left(\left.\begin{array}{c}(a_{_1},a_{_2},a_{_3},a_{_4}),b\\ (c_{_1},c_{_2})
\end{array}\right|\left.\begin{array}{c}
(x_{_1},x_{_2},x_{_3},x_{_4},\\x_{_5},x_{_6},x_{_7},x_{_8})\end{array}\right.\right)
\nonumber\\
&&\hspace{-0.5cm}=
H_{{\rm\mathrm{II}}}
\left(\left.\begin{array}{c}(a_{_1},a_{_2},a_{_3},a_{_4}),b\\ (c_{_1},c_{_2})
\end{array}\right|\left.\begin{array}{c}
(x_{_1},x_{_2},x_{_3},x_{_4},\\x_{_5},x_{_6},x_{_7},x_{_8})
\end{array}\right.\right)\;.
\label{HF-ConfigII-11a}
\end{eqnarray}

As discussed above, each geometric configuration of the exponent matrix
corresponds to a particular class of generalized hypergeometric functions.
By assigning appropriate subsets of \({1,2,\ldots,8}\) to the column-index
sets of a given geometric configuration, one obtains a specific geometric
representation of that configuration. For example, with respect to the affine
span determined by the column vectors indexed by \({1,2,3,4,5}\), the
geometric representation associated with the second fundamental solution
$\Phi_{_{\{12345\}}}^{\rm \mathrm{II}}$
belongs to the second type of geometric configuration, with the column
indices assigned as follows:
\[\{a,b\}=\{1,6\},\quad c=2,\quad d=7,\quad
\{e,f,g,h\}=\{3,4,5,8\}.\]

In general, the action of the permutation group \(S_{_8}\) on the
Grassmannian preserves the geometric configuration type of the corresponding
generalized hypergeometric functions, but typically alters both the set
of spanning vectors defining the projective space $\mathbb{P}^4$ associated
with the matroid columns and the specific geometric representation of the
corresponding exponent matrix.

The permutation subgroup that simultaneously preserves the geometric
representation of the fundamental solution
$\Phi_{_{\{12345\}}}^{\rm \mathrm{II}}$
and the spanning subset of the projective space
$\mathbb{P}^4$ is \(G=\langle \hat{\rm I},\;\widehat{(34)},\;\widehat{(35)}\rangle\).
This therefore yields the following relations:
\begin{eqnarray}
&&H_{{\rm\mathrm{II}}}\left(\left.\begin{array}{c}(a_{_1},a_{_2},a_{_3},
a_{_4}),b,\\(c_{_1},c_{_2})\end{array}\right|\right.
\left.\left.\begin{array}{c}
(x_{_1},x_{_2},x_{_3},x_{_4},\\
x_{_5},x_{_6},x_{_7},x_{_8})\end{array}\right.\right)
\nonumber\\
&&\hspace{-0.5cm}=
H_{{\rm\mathrm{II}}}\left(\left.\begin{array}{c}(a_{_2},a_{_1},a_{_3},
a_{_4}),b,\\(c_{_1},c_{_2})\end{array}\right|\right.
\left.\left.\begin{array}{c}
(x_{_1},x_{_2},x_{_5},x_{_6},\\
x_{_3},x_{_4},x_{_7},x_{_8})\end{array}\right.\right)
\nonumber\\
&&\hspace{-0.5cm}=
H_{{\rm\mathrm{II}}}\left(\left.\begin{array}{c}(a_{_3},a_{_2},a_{_1},
a_{_4}),b,\\(c_{_1},c_{_2})\end{array}\right|\right.
\left.\left.\begin{array}{c}
(x_{_1},x_{_2},x_{_7},x_{_8},\\
x_{_5},x_{_6},x_{_3},x_{_4})\end{array}\right.\right)
\nonumber\\
&&\hspace{-0.5cm}=
H_{{\rm\mathrm{II}}}\left(\left.\begin{array}{c}(a_{_1},a_{_3},a_{_2},
a_{_4}),b,\\(c_{_1},c_{_2})\end{array}\right|\right.
\left.\left.\begin{array}{c}
(x_{_1},x_{_2},x_{_3},x_{_4},\\
x_{_7},x_{_8},x_{_5},x_{_6})\end{array}\right.\right)
\nonumber\\
&&\hspace{-0.5cm}=
H_{{\rm\mathrm{II}}}\left(\left.\begin{array}{c}(a_{_2},a_{_3},a_{_1},
a_{_4}),b,\\(c_{_1},c_{_2})\end{array}\right|\right.
\left.\left.\begin{array}{c}
(x_{_1},x_{_2},x_{_5},x_{_6},\\
x_{_7},x_{_8},x_{_3},x_{_4})\end{array}\right.\right)
\nonumber\\
&&\hspace{-0.5cm}=
H_{{\rm\mathrm{II}}}\left(\left.\begin{array}{c}(a_{_3},a_{_1},a_{_2},
a_{_4}),b,\\(c_{_1},c_{_2})\end{array}\right|\right.
\left.\left.\begin{array}{c}
(x_{_1},x_{_2},x_{_7},x_{_8},\\
x_{_3},x_{_4},x_{_5},x_{_6})\end{array}\right.\right)\;.
\label{Kummer-Config2-13}
\end{eqnarray}
It is worth noting that these relations can also be verified directly from
the definitions of the generalized hypergeometric function
$H_{{\rm\mathrm{II}}}$.

In particular, suppose that a permutation \(\hat{\sigma}\in S_{_8}\) changes
only the set of spanning vectors defining the projective space
$\mathbb{P}^4$ associated with the matroid columns, while leaving the
specific geometric representation of the exponent matrix invariant.
Then the generalized hypergeometric functions associated with the
configurations before and after the permutation are identical on
the nonempty intersection of their domains of convergence.

Such identities between generalized hypergeometric functions arising from
different choices of projective spanning vectors are referred to as
generalized Gauss-Kummer relations, and the corresponding transformations
are called Kummer transformations.

For example, although the permutation \(\widehat{(16)}\) transforms
the set of spanning vectors of the projective space \(\mathbb{P}^4\)
from \(\{1,2,3,4,5\}\) to \(\{6,2,3,4,5\}\), the specific geometric
representation of the corresponding exponent matrix associated with the
aforementioned generalized hypergeometric function
$\Phi_{_{\{12345\}}}^{\rm \mathrm{II}}$ remains invariant
under this permutation. Consequently, the permutation induces the
following generalized Gauss-Kummer relation:
\begin{eqnarray}
&&H_{{\rm\mathrm{II}}}\left(\left.\begin{array}{c}
(a_{_1},a_{_2},a_{_3},a_{_4}),b,\\(c_{_1},c_{_2})\end{array}\right|\right.
\left.\left.\begin{array}{c}
(x_{_1},x_{_2},x_{_3},x_{_4},\\
x_{_5},x_{_6},x_{_7},x_{_8})\end{array}\right.\right)
\nonumber\\
&&\hspace{-0.5cm}=
(1-x_{_2})^{-b}(1-x_{_1}x_{_2})^{c_{_1}-1}(1-x_{_1}x_{_3})^{-a_{_1}}
(1-x_{_1}x_{_5})^{-a_{_2}}(1-x_{_1}x_{_7})^{-a_{_3}}
\nonumber\\
&&\hspace{0.0cm}\times
H_{{\rm\mathrm{II}}}\left(\left.\begin{array}{c}
(a_{_1},a_{_2},a_{_3},c_{_2}-a_{_4}),b,\\(c_{_1},c_{_2})\end{array}\right|\right.
\nonumber\\
&&\hspace{0.0cm}
\left.\left.\begin{array}{c}
({x_{_1}(1-x_{_2})\over1-x_{_1}x_{_2}},-{x_{_2}\over1-x_{_2}},
-{(1-x_{_1}x_{_2})x_{_3}\over(1-x_{_2})(1-x_{_1}x_{_3})},
-{(1-x_{_1}x_{_2})(x_{_3}-x_{_4})\over(1-x_{_2})(1-x_{_1}x_{_3})},\\
-{(1-x_{_1}x_{_2})x_{_5}\over(1-x_{_2})(1-x_{_1}x_{_5})},
-{(1-x_{_1}x_{_2})(x_{_5}-x_{_6})\over(1-x_{_2})(1-x_{_1}x_{_5})},
-{(1-x_{_1}x_{_2})x_{_7}\over(1-x_{_2})(1-x_{_1}x_{_7})},
-{(1-x_{_1}x_{_2})(x_{_7}-x_{_8})\over(1-x_{_2})(1-x_{_1}x_{_7})}
)\end{array}\right.\right)\;.
\label{Kummer-Config3-11-2a}
\end{eqnarray}
Furthermore, although the permutations \(\hat{(38)}\), \(\hat{(48)}\), and
\(\hat{(58)}\) change the spanning sets of vectors for the projective space
\(\mathbb{P}^4\), the geometric representation of the function
$\Phi_{_{\{12345\}}}^{\rm \mathrm{II}}$
remains invariant under these permutations.
Consequently, the following generalized Gauss-Kummer transformation relations
can be established:
\begin{eqnarray}
&&H_{{\rm\mathrm{II}}}\left(\left.\begin{array}{c}
(a_{_1},a_{_2},a_{_3},a_{_4}),b,\\(c_{_1},c_{_2})\end{array}\right|\right.
\left.\left.\begin{array}{c}
(x_{_1},x_{_2},x_{_3},x_{_4},\\
x_{_5},x_{_6},x_{_7},x_{_8})\end{array}\right.\right)
\nonumber\\
&&\hspace{-0.5cm}=
(1-x_{_1}x_{_3})^{-a_{_4}}(1-x_{_4})^{-b}(1-x_{_1}x_{_4})^{c_{_2}-1}
H_{{\rm\mathrm{II}}}\left(\left.\begin{array}
{c}(c_{_1}-\sum\limits_{i=1}^3a_{_i},a_{_2},
a_{_3},a_{_4}),b,\\(c_{_1},c_{_2})\end{array}\right|\right.
\nonumber\\
&&\hspace{0.0cm}
\left.\left.\begin{array}{c}
({x_{_1}(1-x_{_4})\over1-x_{_1}x_{_4}},
{(1-x_{_1}x_{_4})(x_{_2}-x_{_3})\over(1-x_{_4})(1-x_{_1}x_{_3})},
-{(1-x_{_1}x_{_4})x_{_3}\over(1-x_{_4})(1-x_{_1}x_{_3})},-{x_{_4}\over1-x_{_4}},\\
-{(1-x_{_1}x_{_4})(x_{_3}-x_{_5})\over(1-x_{_4})(1-x_{_1}x_{_3})},
{x_{_6}-x_{_4}\over1-x_{_4}},
-{(1-x_{_1}x_{_4})(x_{_3}-x_{_7})\over(1-x_{_4})(1-x_{_1}x_{_3})},
{x_{_8}-x_{_4}\over1-x_{_4}})\end{array}\right.\right)
\nonumber\\
&&\hspace{-0.5cm}=
(1-x_{_1}x_{_5})^{-a_{_4}}(1-x_{_6})^{-b}(1-x_{_1}x_{_6})^{c_{_2}-1}
H_{{\rm\mathrm{II}}}\left(\left.\begin{array}{c}
(a_{_1},c_{_1}-\sum\limits_{i=1}^3a_{_i},
a_{_3},a_{_4}),b,\\(c_{_1},c_{_2})\end{array}\right|\right.
\nonumber\\
&&\hspace{0.0cm}
\left.\left.\begin{array}{c}
({x_{_1}(1-x_{_6})\over1-x_{_1}x_{_6}},
{(1-x_{_1}x_{_6})(x_{_2}-x_{_5})\over(1-x_{_6})(1-x_{_1}x_{_5})},
{(1-x_{_1}x_{_6})(x_{_3}-x_{_5})\over(1-x_{_6})(1-x_{_1}x_{_5})},
{x_{_4}-x_{_6}\over1-x_{_6}},\\
-{(1-x_{_1}x_{_6})x_{_5}\over(1-x_{_6})(1-x_{_1}x_{_5})},-{x_{_6}\over1-x_{_6}},
-{(1-x_{_1}x_{_6})(x_{_5}-x_{_7})\over(1-x_{_6})(1-x_{_1}x_{_5})},
{x_{_8}-x_{_6}\over1-x_{_6}})\end{array}\right.\right)
\nonumber\\
&&\hspace{-0.5cm}=
(1-x_{_1}x_{_7})^{-a_{_4}}(1-x_{_8})^{-b}(1-x_{_1}x_{_8})^{c_{_2}-1}
H_{{\rm\mathrm{II}}}\left(\left.\begin{array}{c}(a_{_1},a_{_2},
c_{_1}-\sum\limits_{i=1}^3a_{_i},a_{_4}),b,\\(c_{_1},c_{_2})\end{array}\right|\right.
\nonumber\\
&&\hspace{0.0cm}
\left.\left.\begin{array}{c}
({x_{_1}(1-x_{_8})\over1-x_{_1}x_{_8}},
{(1-x_{_1}x_{_8})(x_{_2}-x_{_7})\over(1-x_{_8})(1-x_{_1}x_{_7})},
{(1-x_{_1}x_{_8})(x_{_3}-x_{_7})\over(1-x_{_8})(1-x_{_1}x_{_7})},
{x_{_4}-x_{_8}\over1-x_{_8}},\\
{(1-x_{_1}x_{_8})(x_{_5}-x_{_7})\over(1-x_{_8})(1-x_{_1}x_{_7})},
{x_{_6}-x_{_8}\over1-x_{_8}},
-{(1-x_{_1}x_{_8})x_{_7}\over(1-x_{_8})(1-x_{_1}x_{_7})},
-{x_{_8}\over1-x_{_8}})\end{array}\right.\right)
\label{Kummer-Config3-11-2b}
\end{eqnarray}
The equality here is understood as an identity between the generalized
hypergeometric functions on both sides of the equation over the nonempty
intersection of their respective domains of convergence. Since the
geometric representation of the function
$\Phi_{_{\{12345\}}}^{\rm \mathrm{II}}$ is invariant
under the action of the subgroup
\[G=\langle I,\widehat{(16)},\widehat{(38)},\widehat{(48)},\widehat{(58)}\rangle\]
of the permutation group \(S_8\), and the nonidentity generators satisfy
\[\widehat{(16)}^2=\widehat{(38)}^2=\widehat{(48)}^2=\widehat{(58)}^2=I,\]
the generalized Gauss-Kummer transformations induced by these generators
are involutive. In other words, applying any of these transformations
twice in succession recovers the original function.

For example, introducing the change of variables
\[y_{_1}={x_{_1}(1-x_{_2})\over1-x_{_1}x_{_2}},\;y_{_2}=-{x_{_2}\over1-x_{_2}},\]
\[y_{_3}=-{(1-x_{_1}x_{_2})x_{_3}\over(1-x_{_2})(1-x_{_1}x_{_3})},\;
y_{_4}=-{(1-x_{_1}x_{_2})(x_{_3}-x_{_4})\over(1-x_{_2})(1-x_{_1}x_{_3})},\]
\[y_{_5}=-{(1-x_{_1}x_{_2})x_{_5}\over(1-x_{_2})(1-x_{_1}x_{_5})},\;
y_{_6}=-{(1-x_{_1}x_{_2})(x_{_5}-x_{_6})\over(1-x_{_2})(1-x_{_1}x_{_5})},\]
\[y_{_7}=-{(1-x_{_1}x_{_2})x_{_7}\over(1-x_{_2})(1-x_{_1}x_{_7})},\;
y_{_8}=-{(1-x_{_1}x_{_2})(x_{_7}-x_{_8})\over(1-x_{_2})(1-x_{_1}x_{_7})}\]
in Eq. (\ref{Kummer-Config3-11-2a}), one can readily verify the following
identities by direct calculation:
\[x_{_1}={y_{_1}(1-y_{_2})\over1-y_{_1}y_{_2}},\;x_{_2}=-{y_{_2}\over1-y_{_2}},\]
\[x_{_3}=-{(1-y_{_1}y_{_2})y_{_3}\over(1-y_{_2})(1-y_{_1}y_{_3})},\;
x_{_4}=-{(1-y_{_1}y_{_2})(y_{_3}-y_{_4})\over(1-y_{_2})(1-y_{_1}y_{_3})},\]
\[x_{_5}=-{(1-y_{_1}y_{_2})y_{_5}\over(1-y_{_2})(1-y_{_1}y_{_5})},\;
x_{_6}=-{(1-y_{_1}y_{_2})(y_{_5}-y_{_6})\over(1-y_{_2})(1-y_{_1}y_{_5})},\]
\[x_{_7}=-{(1-y_{_1}y_{_2})y_{_7}\over(1-y_{_2})(1-y_{_1}y_{_7})},\;
x_{_8}=-{(1-y_{_1}y_{_2})(y_{_7}-y_{_8})\over(1-y_{_2})(1-y_{_1}y_{_7})},\]
and
\[\begin{aligned}\;&(1-y_{_2})^{-b}(1-y_{_1}y_{_2})^{c_{_1}-1}(1-y_{_1}y_{_3})^{-a_{_1}}
(1-y_{_1}y_{_5})^{-a_{_2}}(1-y_{_1}y_{_7})^{-a_{_3}}\\
=&(1-x_{_2})^{b}(1-x_{_1}x_{_2})^{1-c_{_1}}(1-x_{_1}x_{_3})^{a_{_1}}
(1-x_{_1}x_{_5})^{a_{_2}}(1-x_{_1}x_{_7})^{a_{_3}}.\end{aligned}\]
The Kummer relations induced by the other elements of the permutation
subgroup that preserves the geometric representation of the function
$\Phi_{_{\{12345\}}}^{\rm \mathrm{II}}$
can all be derived through compositions of the four basic Kummer
transformation relations given in Eqs.~(\ref{Kummer-Config3-11-2a}) and
(\ref{Kummer-Config3-11-2b}).

The reciprocal and Gauss-Kummer transformation relations for the remaining
generalized hypergeometric functions can be derived in an analogous manner.
To maintain the brevity and coherence of the main text, we collect these
transformation relations in the Appendices.

The involutive properties of the reciprocal and Gauss-Kummer transformations
of generalized hypergeometric functions serve three principal purposes.
First, they provide an important criterion for verifying
the correctness and internal consistency of the intermediate results
obtained in the derivation. Second, they offer an effective
analytical tool for investigating the local analytic behavior of Feynman
integrals in the neighborhoods of their singular loci.
Third, by applying the permutation groups \(S_5\) and \(S_3\)
to the columns indexed by \(\{1,2,3,4,5\}\) and the columns indexed by
\(\{6,7,8\}\), respectively, one can construct new solutions from the
original fundamental system \(\Phi_{\{12345\}}^{(i)},\;(i=1,\cdots,14)\).
The involutive properties further facilitate the analysis of the analytic
continuation and convergence domains of these solutions, allowing one to verify that
they admit a common domain of convergence and continue to form a fundamental
system of solutions on an appropriate connected component of the domain.

\section{Boundary Conditions and the Determination of Expansion Coefficients\label{sec5}}
\indent\indent
To determine the expansion coefficients \(C_\alpha\) in Eq.~(\ref{FeyInte-4}),
one needs the analytic expressions of both the Feynman integral and the 14 fundamental
solutions at a suitable set of regular points.

The analytic expressions of this Feynman integral at certain special regular
points can be derived by exploiting the orthogonality relations of Gegenbauer
polynomials~\cite{Chetyrkin1980,Feng2018}.
At the point $p_{_1}=0$, $m_{_1}=m_{_2}=m_{_4}=0$, and $p_{_2}^2=p_{_3}^2=m_{_3}^2$,
this Feynman integral admits the following analytic expression:
\begin{eqnarray}
&&A(\{p_{_{2,3}}\},\{m_{_3}\})=
4\Big({\Lambda^2\over m_{_3}^2}\Big)^{4-D}
{\Gamma^2({D\over2}-1)
\Gamma(2-{D\over2})\Gamma(3-D)\Gamma(2D-6)\over(4\pi)^{D}
(3D-8)\Gamma(D-3)\Gamma({3\over2}D-4)}\;.
\label{boundary-17-1}
\end{eqnarray}
At this kinematic point, the Feynman integral exhibits infrared (IR) divergence.
To regularize this divergence, we introduce an infrared mass regulator
\(m_{\mathrm{IR}}\), thereby disentangling the IR divergence from the
ultraviolet (UV) divergence, which is parametrized by the dimensional
regulator \(1/\varepsilon\).

\begin{table}[htbp]
\begin{tabular}{|l|c|}
\hline
regular points & Analytic expressions  \\
\hline
{\tiny \(\begin{aligned}&p_{_3}=0\\&m_{_i}=0,\;i=1,2,3,4\\
&p_{_1}^2=p_{_2}^2=\Lambda^2\end{aligned} \)} &
\(\begin{aligned}&{2\over(4\pi)^{D}}
{\Gamma^3({D\over2}-1)\Gamma(4-D)
\over(D-3)(D-4)\Gamma({3\over2}D-4)}\end{aligned}\)\\
\hline
{\tiny \(\begin{aligned}&p_{_2}=0\\&m_{_i}=0,i=1,2,3,4\\
&p_{_1}^2=p_{_3}^2=\Lambda^2\end{aligned} \)} &
\(\begin{aligned}&{2\over(4\pi)^{D}}
{\Gamma^3({D\over2}-1)\Gamma(4-D)
\over(D-3)(D-4)\Gamma({3\over2}D-4)}
\end{aligned}\)\\
\hline
{\tiny \(\begin{aligned}&p_{_1}=0\\&m_{_i}=0,i=1,2,3,4\\
&p_{_2}^2=p_{_3}^2=\Lambda^2\end{aligned} \)} &
\(\begin{aligned}&{\Gamma^2({D\over2}-1)\over(4\pi)^{D}}
\Big[{\Gamma({D\over2}-2)\Gamma(4-D)\over\Gamma({3\over2}D-4)}\\
&+\Big({m_{_{\rm IR}}^2\over \Lambda^2}\Big)^{D/2-2}{\Gamma^2(2-{D\over2})
\over\Gamma(D-2)}\Big]
\end{aligned}\)\\
\hline
{\tiny\(\begin{aligned}&p_{_1}=p_{_2}=p_{_3}=0\\&m_{_i}=0,i=2,3,4\\
&m_{_1}^2=\Lambda^2\end{aligned} \)} &
\(\begin{aligned}&-{\Gamma({D\over2}-1)\Gamma(3-{D\over2})\over
(4\pi)^{D}\Gamma({D\over2})}\\
&\times
\Big[\Gamma(4-D)\Gamma({D\over2}-2)+{2\Gamma(2-{D\over2})\over4-D}
\Big({m_{_{\rm IR}}^2\over\Lambda^2}\Big)^{D/2-2}\Big]
\end{aligned}\)\\
\hline
{\tiny\(\begin{aligned}&p_{_1}=p_{_2}=p_{_3}=0\\&m_{_i}=0,i=1,3,4\\
&m_{_2}^2=\Lambda^2\end{aligned} \)} &
\(\begin{aligned}&-{\Gamma({D\over2}-1)\Gamma(3-{D\over2})\over
(4\pi)^{D}\Gamma({D\over2})}\\
&\times
\Big[\Gamma(4-D)\Gamma({D\over2}-2)+{2\Gamma(2-{D\over2})\over4-D}
\Big({m_{_{\rm IR}}^2\over\Lambda^2}\Big)^{D/2-2}\Big]
\end{aligned}\)\\
\hline
{\tiny\(\begin{aligned}&p_{_1}=p_{_2}=p_{_3}=0\\&m_{_i}=0,i=1,2,4\\
&m_{_3}^2=\Lambda^2\end{aligned} \)} &
\(\begin{aligned}&-{\Gamma^2({D\over2}-1)\Gamma(2-{D\over2})
\Gamma(4-D)\over(4\pi)^{D}(D-3)\Gamma({D\over2})}
\end{aligned}\)\\
\hline
{\tiny\(\begin{aligned}&p_{_1}=p_{_2}=p_{_3}=0\\&m_{_i}=0,i=1,2,3\\
&m_{_4}^2=\Lambda^2\end{aligned} \)} &
\(\begin{aligned}&-{\Gamma^2({D\over2}-1)\Gamma(2-{D\over2})
\Gamma(4-D)\over(4\pi)^{D}(D-3)\Gamma({D\over2})}
\end{aligned}\)\\
\hline
\end{tabular}
\centering
\caption{Analytic expressions of the Feynman integral at selected regular points.}
\label{tab:boundary1}
\end{table}

\begin{table}[htbp]
\begin{tabular}{|l|c|}
\hline
regular points & Analytic expressions  \\
\hline
{\tiny\(\begin{aligned}&p_{_3}=0\\&m_{_i}=0,i=2,3,4\\
&p_{_1}^2=p_{_2}^2=m_{_1}^2=\Lambda^2\end{aligned} \)} &
\(\begin{aligned}&-{2\Gamma^2({D\over2}-1)\Gamma(2-{D\over2})
\Gamma(2-D)\over(4\pi)^{D}}\\
&\times
\Big\{\Big[(-1)^{2-D/2}-1\Big]{\Gamma(2D-6)\over
\Gamma(D-3)\Gamma({3\over2}D-4)}
-{(-1)^{2-D/2}\over\Gamma({D\over2}-1)}\Big\}
\end{aligned}\)\\
\hline
{\tiny\(\begin{aligned}&p_{_3}=0\\&m_{_i}=0,i=1,3,4\\
&p_{_1}^2=p_{_2}^2=m_{_2}^2=\Lambda^2\end{aligned} \)} &
\(\begin{aligned}&-{2\Gamma^2({D\over2}-1)\Gamma(2-{D\over2})
\Gamma(2-D)\over(4\pi)^{D}}\\
&\times
\Big\{\Big[(-1)^{2-D/2}-1\Big]{\Gamma(2D-6)\over
\Gamma(D-3)\Gamma({3\over2}D-4)}
-{(-1)^{2-D/2}\over\Gamma({D\over2}-1)}\Big\}
\end{aligned}\)\\
\hline
{\tiny\(\begin{aligned}&p_{_3}=0\\&m_{_i}=0,i=1,2,4\\
&p_{_1}^2=p_{_2}^2=m_{_3}^2=\Lambda^2\end{aligned} \)} &
\(\begin{aligned}&-{4\Gamma^2({D\over2}-1)\Gamma(3-{D\over2})
\Gamma(3-D)\Gamma(2D-8)\over(4\pi)^{D}\Gamma(D-4)\Gamma({3\over2}D-4)}
\end{aligned}\)\\
\hline
\end{tabular}
\centering
\caption{Analytic expressions of the Feynman integral at selected regular points.}
\label{tab:boundary2}
\end{table}

\begin{table}[htbp]
\begin{tabular}{|l|c|}
\hline
regular points & Analytic expressions  \\
\hline
{\tiny\(\begin{aligned}&p_{_2}=0\\&m_{_i}=0,i=2,3,4\\
&p_{_1}^2=p_{_3}^2=m_{_1}^2=\Lambda^2\end{aligned} \)} &
\(\begin{aligned}&-{2\Gamma^2({D\over2}-1)\Gamma(2-{D\over2})
\Gamma(2-D)\over(4\pi)^{D}}\\
&\times
\Big\{\Big[(-1)^{2-D/2}-1\Big]{\Gamma(2D-6)\over
\Gamma(D-3)\Gamma({3\over2}D-4)}
-{(-1)^{2-D/2}\over\Gamma({D\over2}-1)}\Big\}
\end{aligned}\)\\
\hline
{\tiny \(\begin{aligned}&p_{_2}=0\\&m_{_i}=0,i=1,3,4\\
&p_{_1}^2=p_{_3}^2=m_{_2}^2=\Lambda^2\end{aligned} \)} &
\(\begin{aligned}&-{2\Gamma^2({D\over2}-1)\Gamma(2-{D\over2})
\Gamma(2-D)\over(4\pi)^{D}}\\
&\times
\Big\{\Big[(-1)^{2-D/2}-1\Big]{\Gamma(2D-6)\over
\Gamma(D-3)\Gamma({3\over2}D-4)}
-{(-1)^{2-D/2}\over\Gamma({D\over2}-1)}\Big\}
\end{aligned}\)\\
\hline
{\tiny\(\begin{aligned}&p_{_2}=0\\&m_{_i}=0,i=1,2,3\\
&p_{_1}^2=p_{_3}^2=m_{_4}^2=\Lambda^2\end{aligned} \)} &
\(\begin{aligned}&-{4\Gamma^2({D\over2}-1)\Gamma(3-{D\over2})
\Gamma(3-D)\Gamma(2D-8)\over(4\pi)^{D}\Gamma(D-4)\Gamma({3\over2}D-4)}
\end{aligned}\)\\
\hline
{\tiny\(\begin{aligned}&p_{_1}=0\\&m_{_i}=0,i=1,2,4\\
&p_{_2}^2=p_{_3}^2=m_{_3}^2=\Lambda^2\end{aligned} \)} &
\(\begin{aligned}&{4\Gamma^2({D\over2}-1)
\Gamma(2-{D\over2})\Gamma(3-D)\Gamma(2D-6)\over(4\pi)^{D}
(3D-8)\Gamma(D-3)\Gamma({3\over2}D-4)}
\end{aligned}\)\\
\hline
\end{tabular}
\centering
\caption{Analytic expressions of the Feynman integral at selected regular points.}
\label{tab:boundary3}
\end{table}

By performing a Wick rotation, the scalar propagator in Minkowski spacetime can
be analytically continued to Euclidean space, thereby yielding the corresponding
Euclidean scalar propagator:
\[{1\over q^2-m^2}\rightarrow{-1\over q^2+m^2}.\]
Correspondingly the Feynman integral is transformed into an integral on Euclidean space
\begin{eqnarray}
&&A(\{p_{_i}^2\},\{m_{_j}^2\})=
-\Big(\Lambda^2\Big)^{4-D}
\int{d^Dq_{_1}\over(2\pi)^D}{d^Dq_{_2}\over(2\pi)^D}
{1\over [q_{_1}^2+m_{_1}^2][q_{_2}^2+m_{_2}^2]}
\nonumber\\
&&\hspace{3.0cm}\times
{1\over[(q_{_2}-q_{_1}+p_{_2})^2+m_{_3}^2][(q_{_1}-q_{_2}+p_{_3})^2+m_{_4}^2]}\;,
\label{boundary1}
\end{eqnarray}
where $\Lambda$ is the renormalization energy scale.
At the special kinematic point \(p_{_1}=0,\;m_{_1}=m_{_2}=m_{_4}=0\) in parameter space,
the Feynman integral exhibits only ultraviolet divergence which is
manifested as \(1/\varepsilon\) poles in dimensional regularization.
That is, the integral can be recast in the following form:
\begin{eqnarray}
&&A(p_{_2}=-p_{_3},m_{_3}\neq0)
\nonumber\\
&&\hspace{-0.5cm}=
-\Big(\Lambda^2\Big)^{4-D}
\int{d^Dq_{_1}\over(2\pi)^D}{d^Dq_{_2}\over(2\pi)^D}
{1\over q_{_1}^2q_{_2}^2(q_{_1}-q_{_2}+p_{_3})^2
[(q_{_1}-q_{_2}+p_{_3})^2+m_{_3}^2]^2}
\label{boundary2}
\end{eqnarray}
By employing the following formula,
\[{1\over (q^{2})^\alpha}={\Gamma({D\over2}-\alpha)\over(4\pi)^{D/2}\Gamma(\alpha)}
\int\Big({x\over2}\Big)^{2\alpha-D}\exp\{iq\cdot x\}d^Dx,\]
\[{1\over (q^{2}+m^2)^\alpha}={2(m^2)^{D/2-\alpha}\over(4\pi)^{D/2}\Gamma(\alpha)}
\int k_{_{D/2-\alpha}}(mx)\exp\{iq\cdot x\}d^Dx,\]
and \[\exp\{ip\cdot x\}=\Gamma({D\over2}-1)\sum\limits_{n=0}^\infty
i^n({D\over2}-1+n)C_{_n}^{D/2-1}(\hat{p}\cdot\hat{x})
\Big({p\;x\over2}\Big)^nj_{_{D/2-1+n}}(p\;x),\]
the Feynman integral can be further rewritten in the following form:
\begin{eqnarray}
&&A(p_{_2}=-p_{_3},m_{_3}\neq0)=
-{2^{2D-2}({D\over2}-1)\Gamma^4({D\over2}-1)\over(4\pi)^{2D}}
\Big({\Lambda^2\over m_{_3}^2}\Big)^{4-D}
\sum\limits_{n=0}^\infty{\Big(-{p_{_3}^2\over m_{_3}^2}\Big)^{n}
\over n!\Gamma({D\over2}+n)}
\nonumber\\
&&\hspace{3.0cm}\times
\Big[-\Gamma(3-{D\over2}+n)\Gamma(3-D+n)
+\Gamma(2-{D\over2}+n)\Gamma(4-D+n)\Big]\;.
\label{boundary3}
\end{eqnarray}
Here, \(C_{_n}^{D/2-1}\) denotes a Gegenbauer polynomial, which is the
natural \(D\)-dimensional generalization of the Legendre polynomial
describing the angular dependence of axisymmetric spherical
harmonics in three-dimensional Euclidean space.
Furthermore, \(j_{_\mu}\) denotes the modified spherical Bessel function
of the first kind:
\[j_{_\mu}(x)=\sum\limits_{n=0}^\infty{(-1)^n\over n!\Gamma(1+\mu+n)}
\Big({x\over2}\Big)^{2n},\]
and \(k_{_\mu}\) denotes the modified spherical Bessel function
of the second kind:
\[k_{_\mu}(x)={\Gamma(\mu)\Gamma(1-\mu)\over2}\sum\limits_{n=0}^\infty
{1\over n!}\Big[{1\over\Gamma(1-\mu+n)}\Big({x\over2}\Big)^{2(n-\mu)}
-{1\over\Gamma(1+\mu+n)}\Big({x\over2}\Big)^{2n}\Big].\]
In Eq.~(\ref{boundary3}), the squared external momentum \(p_{_3}^2\) is
defined in Euclidean space. To obtain the corresponding result in Minkowski
spacetime, we perform a Wick analytic continuation, which amounts to the replacement
\[p_{_3}^2\longrightarrow -p_{_3}^2.\]
Consequently, we obtain:
\begin{eqnarray}
&&A(\{p_{_{2,3}}\},\{m_{_3}\})=
{\Gamma^3({D\over2}-1)\over(4\pi)^{D}\Gamma({D\over2})}
\Big({\Lambda^2\over m_{_3}^2}\Big)^{4-D}
\nonumber\\
&&\hspace{3.0cm}\times
\Big[-{\Gamma(3-{D\over2})\Gamma(3-D)\over\Gamma({D\over2})}
\;_{_2}F_{_1}\left(\left.\begin{array}{c}
3-{D\over2},3-D\\{D\over2}\end{array}\right|\right.
\left.\left.\begin{array}{c}{p_{_3}^2\over m_{_3}^2}
\end{array}\right.\right)
\nonumber\\
&&\hspace{3.0cm}
+{\Gamma(2-{D\over2})\Gamma(4-D)\over\Gamma({D\over2})}
\;_{_2}F_{_1}\left(\left.\begin{array}{c}
2-{D\over2},4-D\\{D\over2}\end{array}\right|\right.
\left.\left.\begin{array}{c}{p_{_3}^2\over m_{_3}^2}
\end{array}\right.\right)\Big]\;.
\label{boundary4}
\end{eqnarray}
As $m_{_1}^2=p_{_3}^2$, we finally derive the result presented in
Eq.~(\ref{boundary-17-1}) through Gauss's summation theorem.
It is worth noting that the Feynman integral exhibits infrared (IR)
divergences when the external momentum satisfies \(p_1=0\) and the
internal masses satisfy \(m_{_3}=m_{_4}=0\). To disentangle the IR
divergences from the ultraviolet (UV) divergences regulated by
dimensional regularization, we introduce an auxiliary mass
parameter \(m_{\mathrm{IR}}\) as an infrared regulator by setting
\(m_{_3}=m_{_4}=m_{\mathrm{IR}}\). The corresponding IR-divergent
contributions can then be extracted by analyzing the asymptotic
behavior of the integral in the limit \(m_{\mathrm{IR}}\to 0\).
Similarly, the remaining results presented in Table~\ref{tab:boundary1},
Table~\ref{tab:boundary2}, and Table~\ref{tab:boundary3}
can be derived using the same method.

\begin{table}[htbp]
\begin{tabular}{|c|c|c|c|c|c|c|c|}
\hline
\diagbox[width=3.0cm,height=2.0cm]{\tiny regular\\ \tiny points}
{\tiny fundamental\\ \tiny solutions}&
$\Phi_{_{\{12345\}}}^{\rm \mathrm{I}}$ &
$\Phi_{_{\{12345\}}}^{\rm \mathrm{II}}$ &
$\Phi_{_{\{12345\}}}^{\rm \mathrm{III}}$&
$\Phi_{_{\{12345\}}}^{\rm \mathrm{IV}}$&
$\Phi_{_{\{12345\}}}^{\rm \mathrm{V}}$&
$\Phi_{_{\{12345\}}}^{\rm \mathrm{VI}}$&
$\Phi_{_{\{12345\}}}^{\rm \mathrm{VII}}$ \\
\hline
{\tiny \(\begin{aligned}&p_{_3}=0\\&m_{_i}=0,i=1,2,3,4\\
&p_{_1}^2=p_{_2}^2=\Lambda^2\end{aligned}\)}
&0&0&0&0&\(-{(D-2)(D-3)\over2}\)&0&0\\
\hline
{\tiny \(\begin{aligned}&p_{_2}=0\\&m_{_i}=0,i=1,2,3,4\\
&p_{_1}^2=p_{_3}^2=\Lambda^2\end{aligned}\)}
&0&0&0&0&\(-{(D-2)(D-3)\over2}\)&0&0\\
\hline
{\tiny \(\begin{aligned}&p_{_1}=0\\&m_{_i}=0,i=1,2,3,4\\
&p_{_2}^2=p_{_3}^2=\Lambda^2\end{aligned}\)}
&0&0&0&0&0&0&0\\
\hline
{\tiny \(\begin{aligned}&p_{_1}=p_{_2}=p_{_3}=0\\&m_{_i}=0,i=2,3,4\\
&m_{_1}^2=\Lambda^2\end{aligned}\)}
&\({6(-1)^{1+D}\over(D-1)(D-2)(D-3)}\)&\((-1)^{1+D}\)&\((-1)^{D}\)&\((-1)^{1+D}\)&
\((-1)^{1+D}\)&0&0\\
\hline
{\tiny \(\begin{aligned}&p_{_1}=p_{_2}=p_{_3}=0\\&m_{_i}=0,i=1,3,4\\
&m_{_2}^2=\Lambda^2\end{aligned}\)}
&0&0&0&0&0&\({2(-1)^D\over(D-2)(D-3)}\)&\((-1)^{1+D}\)\\
\hline
{\tiny \(\begin{aligned}&p_{_1}=p_{_2}=p_{_3}=0\\&m_{_i}=0,i=1,2,4\\
&m_{_3}^2=\Lambda^2\end{aligned}\)} &0&0&0&0&0&0&0\\
\hline
{\tiny \(\begin{aligned}&p_{_1}=p_{_2}=p_{_3}=0\\&m_{_i}=0,i=1,2,3\\
&m_{_4}^2=\Lambda^2\end{aligned}\)}&0&0&0&0&0&0&0\\
\hline
\end{tabular}
\centering
\caption{Analytic expressions of the fundamental solutions at selected regular points.}
\label{tab:evaluation1}
\end{table}

In addition to obtaining the analytic expressions of the Feynman integral
at the selected set of regular points, it is also necessary to derive the
analytic expressions of the 14 fundamental solutions at these points in
order to determine the combination coefficients in Eq.~(\ref{FeyInte-4}).
As discussed above, the Feynman integral can be regarded as a function
defined on the codimension 3 Grassmannian \(G_{5,8}\). Therefore, to
obtain the analytic expressions of the 14 fundamental solutions at the
selected set of regular points, we require not only the adjacent relations for
the Gauss hypergeometric function \({}_2F_1\) available in the
textbook~\cite{Slater1966}, but also the following adjacent relations
for the Pochhammer hypergeometric function \({}_3F_2\):
\begin{eqnarray}
&&a\;_{_3}F_{_2}\left(\left.\begin{array}{c}
a+1,b,c\\d,e\end{array}\right|\right.
\left.\left.\begin{array}{c}z\end{array}\right.\right)
-(d-1)\;_{_3}F_{_2}\left(\left.\begin{array}{c}
a,b,c\\d-1,e\end{array}\right|\right.
\left.\left.\begin{array}{c}z\end{array}\right.\right)
\nonumber\\
&&\hspace{0.0cm}
+(d-a-1)\;_{_3}F_{_2}\left(\left.\begin{array}{c}
a,b,c\\d,e\end{array}\right|\right.
\left.\left.\begin{array}{c}z\end{array}\right.\right)=0
\;,\nonumber\\
&&a\;_{_3}F_{_2}\left(\left.\begin{array}{c}
a+1,b,c\\d+1,e\end{array}\right|\right.
\left.\left.\begin{array}{c}z\end{array}\right.\right)
+(d-a)\;_{_3}F_{_2}\left(\left.\begin{array}{c}
a,b,c\\d+1,e\end{array}\right|\right.
\left.\left.\begin{array}{c}z\end{array}\right.\right)
\nonumber\\
&&\hspace{0.0cm}
-d\;_{_3}F_{_2}\left(\left.\begin{array}{c}
a,b,c\\d,e\end{array}\right|\right.
\left.\left.\begin{array}{c}z\end{array}\right.\right)=0\;.
\label{HFII-8-6}
\end{eqnarray}
The two expressions above can still be understood from the perspective
of combinatorial geometry. In general, for \(p\geq 2\), the Pochhammer
hypergeometric function \({}_{p+1}F_p\) cannot be directly regarded as
a function defined on the generic stratum of the Grassmannian \(G_{p,2p}\).
However, once a spanning set of the Grassmannian is specified, such
functions can be interpreted as functions defined on a certain special
stratum of \(G_{p,2p}\).

For example, by choosing the vectors in the first, second, and third columns
as the spanning set of the Grassmannian \(G_{3,6}\), the Gauss-Pochhammer
hypergeometric function \({}_3F_2\) can be regarded as a function defined
on a special stratum characterized by the following split coordinates:
\begin{eqnarray}
\left(\begin{array}{cccccc}
1&0&0&0&1&-x\\ 0&1&0&1&0&1\\ 0&0&1&1&1&0\end{array}\right)\;.
\label{G36-1}
\end{eqnarray}
The exponents associated with the column vectors of the above matroid
define an exponent vector \(\boldsymbol{\beta}^\prime\in\mathbb{C}^{6}\),
which lies on the five-dimensional complex affine hyperplane specified
by the constraint
\[|\boldsymbol{\beta}^\prime|\equiv\sum_{i=1}^{6}\beta_{_i}^\prime=3.\]
The matroid in Eq.~(\ref{G36-1}) corresponds to a special stratum of
the Grassmannian \(G_{3,6}\), whose combinatorial structure admits
only the following two integer lattices:
\[e_{_1}=\left(\begin{array}{ccc}0&-1&1\\1&0&-1\\-1&1&0\end{array}\right),\;
e_{_2}=\left(\begin{array}{ccc}0&1&-1\\-1&0&1\\1&-1&0\end{array}\right).\]
Based on the integer lattice \(e_{_1}\), we can construct three linearly
independent local solutions in a neighborhood of the origin, which take
the following forms:
\begin{eqnarray}
&&\Phi_{_1}(\boldsymbol{\beta}^\prime,x)=A_{_1}(\boldsymbol{\beta}^\prime)
\;_{_3}F_{_2}\left(\left.\begin{array}{c}
\beta_{_1}^\prime,1-\beta_{_6}^\prime,2-|\beta^\prime|_{246}\\
2-|\beta^\prime|_{26},|\beta^\prime|_{15}\end{array}\right|\right.
\left.\left.\begin{array}{c}x\end{array}\right.\right)
\;,\nonumber\\
&&\Phi_{_2}(\boldsymbol{\beta}^\prime,x)=A_{_2}(\boldsymbol{\beta}^\prime)
(-x)^{1-|\beta^\prime|_{15}}\;_{_3}F_{_2}\left(\left.\begin{array}{c}
\beta_{_3}^\prime,1-\beta_{_5}^\prime,2-|\beta^\prime|_{156}\\
2-|\beta^\prime|_{15},|\beta^\prime|_{34}\end{array}\right|\right.
\left.\left.\begin{array}{c}x\end{array}\right.\right)
\;,\nonumber\\
&&\Phi_{_3}(\boldsymbol{\beta}^\prime,x)=A_{_3}(\boldsymbol{\beta}^\prime)
(-x)^{|\beta^\prime|_{26}-1}\;_{_3}F_{_2}\left(\left.\begin{array}{c}
\beta_{_2}^\prime,1-\beta_{_4}^\prime,2-|\beta^\prime|_{345}\\
2-|\beta^\prime|_{34},|\beta^\prime|_{26}\end{array}\right|\right.
\left.\left.\begin{array}{c}x\end{array}\right.\right)\;,
\label{G36-2}
\end{eqnarray}
where
\begin{eqnarray}
&&A_{_1}(\boldsymbol{\beta}^\prime)={\Gamma(\beta_{_4}^\prime)\Gamma(\beta_{_5}^\prime)
\over\Gamma(1-\beta_{_1}^\prime)\Gamma(2-|\beta^\prime|_{26})\Gamma(|\beta^\prime|_{15})
\Gamma(|\beta^\prime|_{246}-1)}
\;,\nonumber\\
&&A_{_2}(\boldsymbol{\beta}^\prime)={\Gamma(\beta_{_4}^\prime)\Gamma(\beta_{_6}^\prime)
\over\Gamma(1-\beta_{_3}^\prime)\Gamma(2-|\beta^\prime|_{15})\Gamma(|\beta^\prime|_{34})
\Gamma(|\beta^\prime|_{156}-1)}
\;,\nonumber\\
&&A_{_3}(\boldsymbol{\beta}^\prime)={\Gamma(\beta_{_5}^\prime)\Gamma(\beta_{_6}^\prime)
\over\Gamma(1-\beta_{_2}^\prime)\Gamma(2-|\beta^\prime|_{34})\Gamma(|\beta^\prime|_{26})
\Gamma(|\beta^\prime|_{345}-1)}\;.
\label{G36-3}
\end{eqnarray}
The adjacent relations for the above hypergeometric functions are
determined by the three-dimensional linear subspace \(\xi\subset\mathbb{C}^6\)
spanned by the row vectors of the matroid in Eq.~(\ref{G36-1}), together with
its orthogonal complement \(\xi^\perp\):
\[\xi^\perp=\left(\begin{array}{cccccc}
0&-1&-1&1&0&0\\ -1&0&-1&0&1&0\\ x&-1&0&0&0&1\end{array}\right).\]
Substituting the hypergeometric functions constructed in Eqs.~(\ref{G36-2})
and (\ref{G36-3}) into Eqs.~(25) and (26) of Sec. IV of Ref.~\cite{Feng:2024xio},
we obtain the following five independent adjacent relations for
the generalized hypergeometric function \({}_3F_2\):
\begin{eqnarray}
&&b\;_{_3}F_{_2}\left(\left.\begin{array}{c}
a,b+1,c\\d+1,e\end{array}\right|\right.
\left.\left.\begin{array}{c}x\end{array}\right.\right)
-d\;_{_3}F_{_2}\left(\left.\begin{array}{c}
a,b,c\\d,e\end{array}\right|\right.
\left.\left.\begin{array}{c}x\end{array}\right.\right)
\nonumber\\
&&\hspace{0.0cm}
+(d-b)\;_{_3}F_{_2}\left(\left.\begin{array}{c}
a,b+1,c\\d+1,e\end{array}\right|\right.
\left.\left.\begin{array}{c}x\end{array}\right.\right)=0
\;,\nonumber\\
&&(e-c)\;_{_3}F_{_2}\left(\left.\begin{array}{c}
a,b,c\\d,e+1\end{array}\right|\right.
\left.\left.\begin{array}{c}x\end{array}\right.\right)
+c\;_{_3}F_{_2}\left(\left.\begin{array}{c}
a,b,c+1\\d,e+1\end{array}\right|\right.
\left.\left.\begin{array}{c}x\end{array}\right.\right)
\nonumber\\
&&\hspace{0.0cm}
-e\;_{_3}F_{_2}\left(\left.\begin{array}{c}
a+1,b,c\\d,e\end{array}\right|\right.
\left.\left.\begin{array}{c}x\end{array}\right.\right)=0
\;,\nonumber\\
&&(1-d)\;_{_3}F_{_2}\left(\left.\begin{array}{c}
a,b,c-1\\d-1,e\end{array}\right|\right.
\left.\left.\begin{array}{c}x\end{array}\right.\right)
+(c-1)\;_{_3}F_{_2}\left(\left.\begin{array}{c}
a,b,c\\d,e\end{array}\right|\right.
\left.\left.\begin{array}{c}x\end{array}\right.\right)
\nonumber\\
&&\hspace{0.0cm}
+(d-c)\;_{_3}F_{_2}\left(\left.\begin{array}{c}
a,b,c-1\\d,e\end{array}\right|\right.
\left.\left.\begin{array}{c}x\end{array}\right.\right)=0
\;,\nonumber\\
&&a\;_{_3}F_{_2}\left(\left.\begin{array}{c}
a+1,b,c\\d+1,e\end{array}\right|\right.
\left.\left.\begin{array}{c}x\end{array}\right.\right)
+(d-a)\;_{_3}F_{_2}\left(\left.\begin{array}{c}
a,b,c\\d+1,e\end{array}\right|\right.
\left.\left.\begin{array}{c}x\end{array}\right.\right)
\nonumber\\
&&\hspace{0.0cm}
-d\;_{_3}F_{_2}\left(\left.\begin{array}{c}
a,b,c\\d,e\end{array}\right|\right.
\left.\left.\begin{array}{c}x\end{array}\right.\right)=0
\;,\nonumber\\
&&(a-1)(c-1)x\;_{_3}F_{_2}\left(\left.\begin{array}{c}
a,b,c\\d,e\end{array}\right|\right.
\left.\left.\begin{array}{c}x\end{array}\right.\right)
-(d-1)(e-1)\;_{_3}F_{_2}\left(\left.\begin{array}{c}
a-1,b,c-1\\d-1,e-1\end{array}\right|\right.
\left.\left.\begin{array}{c}x\end{array}\right.\right)
\nonumber\\
&&\hspace{0.0cm}
+(d-1)(e-1)\;_{_3}F_{_2}\left(\left.\begin{array}{c}
a-1,b-1,c-1\\d-1,e-1\end{array}\right|\right.
\left.\left.\begin{array}{c}x\end{array}\right.\right)=0.
\label{Adjacent-3F2}
\end{eqnarray}
Among these, the first and fourth adjacent relations were employed in
our calculations and are explicitly presented in Eq.~(\ref{HFII-8-6}).

\begin{table}[htbp]
\begin{tabular}{|c|c|c|c|c|c|c|c|}
\hline
\diagbox[width=3.0cm,height=2.0cm]{\tiny regular\\ \tiny points}
{\tiny fundamental\\ \tiny solutions}&
$\Phi_{_{\{12345\}}}^{\rm \mathrm{VIII}}$ &
$\Phi_{_{\{12345\}}}^{\rm \mathrm{IX}}$ &
$\Phi_{_{\{12345\}}}^{\rm \mathrm{X}}$&
$\Phi_{_{\{12345\}}}^{\rm \mathrm{XI}}$&
$\Phi_{_{\{12345\}}}^{\rm \mathrm{XII}}$&
$\Phi_{_{\{12345\}}}^{\rm \mathrm{XIII}}$&
$\Phi_{_{\{12345\}}}^{\rm \mathrm{XIV}}$ \\
\hline
{\tiny \(\begin{aligned}&p_{_3}=0\\&m_{_i}=0,i=1,2,3,4\\
&p_{_1}^2=p_{_2}^2=\Lambda^2\end{aligned}\)}
&0&\({(D-2)(D-3)\over2}\)&0&0&\(-{(D-2)(D-3)\over2}\)&0&0\\
\hline
{\tiny \(\begin{aligned}&p_{_2}=0\\&m_{_i}=0,i=1,2,3,4\\
&p_{_1}^2=p_{_3}^2=\Lambda^2\end{aligned}\)}
&0&\({(D-2)(D-3)\over2}\)&0&0&0&0&\({(D-2)(D-3)\over2}\)\\
\hline
{\tiny \(\begin{aligned}&p_{_1}=0\\&m_{_i}=0,i=1,2,3,4\\
&p_{_2}^2=p_{_3}^2=\Lambda^2\end{aligned}\)}
&0&0&0&0&\(3-D\)&0&\(D-3\)\\
\hline
{\tiny \(\begin{aligned}&p_{_1}=p_{_2}=p_{_3}=0\\&m_{_i}=0,i=2,3,4\\
&m_{_1}^2=\Lambda^2\end{aligned}\)}
&0&0&0&0&0&0&0\\
\hline
{\tiny \(\begin{aligned}&p_{_1}=p_{_2}=p_{_3}=0\\&m_{_i}=0,i=1,3,4\\
&m_{_2}^2=\Lambda^2\end{aligned}\)}
&0&\((-1)^D\)&0&0&0&0&0\\
\hline
{\tiny \(\begin{aligned}&p_{_1}=p_{_2}=p_{_3}=0\\&m_{_i}=0,i=1,2,4\\
&m_{_3}^2=\Lambda^2\end{aligned}\)} &0&0&\({(-1)^{1+D}\over D-3}\)&
\((-1)^{1+D}\)&\((-1)^{1+D}\)&0&0\\
\hline
{\tiny \(\begin{aligned}&p_{_1}=p_{_2}=p_{_3}=0\\&m_{_i}=0,i=1,2,3\\
&m_{_4}^2=\Lambda^2\end{aligned}\)}&0&0&0&0&0&\((-1)^{D}\)&\((-1)^{D}\)\\
\hline
\end{tabular}
\centering
\caption{Analytic expressions of the fundamental solutions at selected regular points.}
\label{tab:evaluation2}
\end{table}

Similarly, starting from the integer lattice \(e_2\), we can construct
three linearly independent local solutions in a neighborhood of infinity
and, by employing Eqs. (25) and (26) of Sec. IV of Ref.\cite{Feng:2024xio},
derive a set of adjacent relations equivalent to those given in
Eq.~(\ref{Adjacent-3F2}).

\begin{table}[htbp]
\begin{tabular}{|c|c|c|c|c|c|c|c|}
\hline
\diagbox[width=2.6cm,height=2.0cm]{\tiny regular\\ \tiny points}
{\tiny fundamental\\ \tiny solutions}&
$\Phi_{_{\{12345\}}}^{\rm \mathrm{I}}$ &
$\Phi_{_{\{12345\}}}^{\rm \mathrm{II}}$ &
$\Phi_{_{\{12345\}}}^{\rm \mathrm{III}}$&
$\Phi_{_{\{12345\}}}^{\rm \mathrm{IV}}$&
$\Phi_{_{\{12345\}}}^{\rm \mathrm{V}}$&
$\Phi_{_{\{12345\}}}^{\rm \mathrm{VI}}$&
$\Phi_{_{\{12345\}}}^{\rm \mathrm{VII}}$ \\
\hline
{\tiny \(\begin{aligned}&p_{_3}=0\\&m_{_i}=0,i=2,3,4\\
&p_{_1}^2=p_{_2}^2=m_{_1}^2=\Lambda^2\end{aligned}\)}
&\({-18\over(D-1)(D-2)}\)&\(3-D\)&0&\(3-D\)&\(3-D\)&\({2\over D-2}\)&\(3-D\)\\
\hline
{\tiny \(\begin{aligned}&p_{_3}=0\\&m_{_i}=0,i=1,3,4\\
&p_{_1}^2=p_{_2}^2=m_{_2}^2=\Lambda^2\end{aligned}\)}
&0&\(3-D\)&0&\(3-D\)&\(3-D\)&\({4\over D-2}\)&0\\
\hline
{\tiny \(\begin{aligned}&p_{_3}=0\\&m_{_i}=0,i=1,2,4\\
&p_{_1}^2=p_{_2}^2=m_{_3}^2=\Lambda^2\end{aligned}\)}
&0&0&\(D-3\)&\(3-D\)&\(3-D\)&0&\(3-D\)\\
\hline
{\tiny \(\begin{aligned}&p_{_2}=0\\&m_{_i}=0,i=2,3,4\\
&p_{_1}^2=p_{_3}^2=m_{_1}^2=\Lambda^2\end{aligned}\)}
&\({-18\over(D-1)(D-2)}\)&\(3-D\)&0&0&
\(-{2D^2-8D+7\over8}\)&\({2\over D-2}\)&0\\
\hline
{\tiny \(\begin{aligned}&p_{_2}=0\\&m_{_i}=0,i=1,2,4\\
&p_{_1}^2=p_{_3}^2=m_{_2}^2=\Lambda^2\end{aligned}\)}
&0&\(3-D\)&0&\(3-D\)&\(3-D\)&\({4\over D-2}\)&\(6-2D\)\\
\hline
{\tiny \(\begin{aligned}&p_{_2}=0\\&m_{_i}=0,i=1,2,3\\
&p_{_1}^2=p_{_3}^2=m_{_4}^2=\Lambda^2\end{aligned}\)}
&0&0&0&\(3-D\)&\(3-D\)&0&0\\
\hline
{\tiny \(\begin{aligned}&p_{_1}=0\\&m_{_i}=0,i=1,2,4\\
&p_{_2}^2=p_{_3}^2=m_{_3}^2=\Lambda^2\end{aligned}\)}
&0&0&0&0&0&0&0\\
\hline
{\tiny \(\begin{aligned}&p_{_1}=0\\&m_{_i}=0,i=1,2,3\\
&p_{_2}^2=p_{_3}^2=m_{_4}^2=\Lambda^2\end{aligned}\)}
&0&0&0&0&0&0&0\\
\hline
\end{tabular}
\centering
\caption{Analytic expressions of the fundamental solutions at selected regular points.}
\label{tab:evaluation3}
\end{table}

Using the adjacent relations established above for the Gauss hypergeometric
function \({}_2F_1\) and the generalized hypergeometric function
\({}_3F_2\), we derive the analytic expressions for the 14 fundamental
solutions evaluated at the selected regular kinematic points.
The resulting expressions are summarized in Table~\ref{tab:evaluation1},
Table~\ref{tab:evaluation2}, Table~\ref{tab:evaluation3},
and Table~\ref{tab:evaluation4}.

\begin{table}[htbp]
\begin{tabular}{|c|c|c|c|c|c|c|c|}
\hline
\diagbox[width=2.6cm,height=2.0cm]{\tiny regular\\ \tiny points}
{\tiny fundamental\\ \tiny solutions}&
$\Phi_{_{\{12345\}}}^{\rm \mathrm{VIII}}$ &
$\Phi_{_{\{12345\}}}^{\rm \mathrm{IX}}$ &
$\Phi_{_{\{12345\}}}^{\rm \mathrm{X}}$&
$\Phi_{_{\{12345\}}}^{\rm \mathrm{XI}}$&
$\Phi_{_{\{12345\}}}^{\rm \mathrm{XII}}$&
$\Phi_{_{\{12345\}}}^{\rm \mathrm{XIII}}$&
$\Phi_{_{\{12345\}}}^{\rm \mathrm{XIV}}$ \\
\hline
{\tiny \(\begin{aligned}&p_{_3}=0\\&m_{_i}=0,i=2,3,4\\
&p_{_1}^2=p_{_2}^2=m_{_1}^2=\Lambda^2\end{aligned}\)}
&0&\(D-3\)&\(-1\)&\(3-D\)&\(6-2D\)&0&0\\
\hline
{\tiny \(\begin{aligned}&p_{_3}=0\\&m_{_i}=0,i=1,3,4\\
&p_{_1}^2=p_{_2}^2=m_{_2}^2=\Lambda^2\end{aligned}\)}
&\(D-3\)&\(D-3\)&0&\(3-D\)&\(3-D\)&\(0\)&0\\
\hline
{\tiny \(\begin{aligned}&p_{_3}=0\\&m_{_i}=0,i=1,2,4\\
&p_{_1}^2=p_{_2}^2=m_{_3}^2=\Lambda^2\end{aligned}\)}
&\(D-3\)&\(D-3\)&\(-1\)&\(3-D\)&\(3-D\)&0&0\\
\hline
{\tiny \(\begin{aligned}&p_{_2}=0\\&m_{_i}=0,i=2,3,4\\
&p_{_1}^2=p_{_3}^2=m_{_1}^2=\Lambda^2\end{aligned}\)}
&0&\(D-3\)&0&0&0&\(D-3\)&\(D-3\)\\
\hline
{\tiny \(\begin{aligned}&p_{_2}=0\\&m_{_i}=0,i=1,2,4\\
&p_{_1}^2=p_{_3}^2=m_{_2}^2=\Lambda^2\end{aligned}\)}
&0&\(D-3\)&0&0&0&\(D-3\)&\(D-3\)\\
\hline
{\tiny \(\begin{aligned}&p_{_2}=0\\&m_{_i}=0,i=1,2,3\\
&p_{_1}^2=p_{_3}^2=m_{_4}^2=\Lambda^2\end{aligned}\)}
&\(D-3\)&\(D-3\)&0&0&0&\(D-3\)&\(D-3\)\\
\hline
{\tiny \(\begin{aligned}&p_{_1}=0\\&m_{_i}=0,i=1,2,4\\
&p_{_2}^2=p_{_3}^2=m_{_3}^2=\Lambda^2\end{aligned}\)}
&0&0&\({2\over3-D}\)&0&-1&1&1\\
\hline
{\tiny \(\begin{aligned}&p_{_1}=0\\&m_{_i}=0,i=1,2,3\\
&p_{_2}^2=p_{_3}^2=m_{_4}^2=\Lambda^2\end{aligned}\)}
&0&0&0&-1&-1&1&1\\
\hline
\end{tabular}
\centering
\caption{Analytic expressions of the fundamental solutions at selected regular points.}
\label{tab:evaluation4}
\end{table}
Using the analytical results obtained above, we can determine the coefficients
of the linear combination in Eq.~(\ref{FeyInte-4}), whose explicit expressions
are given by
\begin{eqnarray}
&&C_{_{\rm\mathrm{I}}}=
{(D-1)\Gamma^2({D\over2}-1)\over(4\pi)^{D}
(6D^2-32D+45)}\Big\{(2D^2-8D+7)
{\mathfrak{b}_{_1}\over3}
\nonumber\\
&&\hspace{1.0cm}
-(D-2)(D-3)\Big[\mathfrak{b}_{_2}+{4\over3}\mathfrak{b}_{_5}
+{4\over3}\mathfrak{b}_{_6}\Big]
\nonumber\\
&&\hspace{1.0cm}
+{(-1)^D\over6}(D-2)(2D^3-38D^2+175D-237)\mathfrak{b}_{_3}
\nonumber\\
&&\hspace{1.0cm}
+(D-2)(D-3)^2\Big[2(-1)^D\mathfrak{b}_{_4}
+{2\over3}\mathfrak{b}_{_7}\Big]\Big\}
\;,\nonumber\\
&&C_{_{\rm\mathrm{II}}}=
{\Gamma^2({D\over2}-1)\over(4\pi)^{D}
(6D^2-32D+45)}\Big\{-{4(2D^2-8D+7)\over(D-2)(D-3)}
\mathfrak{b}_{_1}
\nonumber\\
&&\hspace{1.0cm}
+{6D^2-16D+99\over4(D-3)}\mathfrak{b}_{_2}
+2(-1)^D(10D^2-32D+11)\mathfrak{b}_{_3}
\nonumber\\
&&\hspace{1.0cm}
+(6D^2-16D-3)\Big[-{3\over2}(-1)^D\mathfrak{b}_{_4}
+{\mathfrak{b}_{_5}+\mathfrak{b}_{_6}\over D-3}
+{\mathfrak{b}_{_7}\over2}\Big]\Big\}
\;,\nonumber\\
&&C_{_{\rm\mathrm{III}}}=
{\Gamma^2({D\over2}-1)\over(4\pi)^{D}
(6D^2-32D+45)}\Big\{{4(2D^2-8D+7)\over(D-2)(D-3)}
\mathfrak{b}_{_1}
\nonumber\\
&&\hspace{1.0cm}
-{6D^2-8D-27\over2(D-3)}\mathfrak{b}_{_2}
-8(-1)^D(2D^2-16D+31)\mathfrak{b}_{_3}
\nonumber\\
&&\hspace{1.0cm}
-(-1)^D(6D^2-56D+117)\mathfrak{b}_{_4}
+{6D^2-48D+93\over D-3}\mathfrak{b}_{_5}
\nonumber\\
&&\hspace{1.0cm}
-16\mathfrak{b}_{_6}+8(D-3)\mathfrak{b}_{_7}\Big\}
\;,\nonumber\\
&&C_{_{\rm\mathrm{IV}}}=
{\Gamma^2({D\over2}-1)\over(4\pi)^{D}
(6D^2-32D+45)}\Big\{-{2(2D^2-17)\over(D-2)(D-3)}
\mathfrak{b}_{_1}
\nonumber\\
&&\hspace{1.0cm}
+{6D^2+64D-243\over4(D-3)}\mathfrak{b}_{_2}
+16(-1)^D(2D^2-16D+31)\mathfrak{b}_{_3}
\nonumber\\
&&\hspace{1.0cm}
+(-1)^D(15D^2-128D+{513\over2})\mathfrak{b}_{_4}
-{6(2D^2-16D+31)\over D-3}\mathfrak{b}_{_5}
\nonumber\\
&&\hspace{1.0cm}
+{6D^2-64D+141\over2(D-3)}\Big[-2\mathfrak{b}_{_6}
+\mathfrak{b}_{_7}\Big]\Big\}
\;,\nonumber\\
&&C_{_{\rm\mathrm{V}}}=
{\Gamma^2({D\over2}-1)\over(4\pi)^{D}
(6D^2-32D+45)\Gamma({3D\over2}-4)}\Big\{{8\over D-2}
\mathfrak{b}_{_1}-9\mathfrak{b}_{_2}
\nonumber\\
&&\hspace{1.0cm}
+2(D-3)\Big[16(-1)^D\mathfrak{b}_{_3}
+9(-1)^D\mathfrak{b}_{_4}+3\mathfrak{b}_{_7}\Big]
-12\Big[\mathfrak{b}_{_5}+\mathfrak{b}_{_6}\Big]\Big\}
\;,\nonumber\\
&&C_{_{\rm\mathrm{VI}}}=
{\Gamma^2({D\over2}-1)\over(4\pi)^{D}
(6D^2-32D+45)}\Big\{-(2D^2-8D+7)
\mathfrak{b}_{_1}
\nonumber\\
&&\hspace{1.0cm}
-(-1)^D(5D^4-41D^3+{231\over2}D^2-{247\over2}D+33)\mathfrak{b}_{_3}
\nonumber\\
&&\hspace{1.0cm}
+(3D^3-18D^2+{69\over2}D-21)\mathfrak{b}_{_5}
+(D-2)(D-3)\Big[3\mathfrak{b}_{_2}
\nonumber\\
&&\hspace{1.0cm}
-(-1)^D(3D^2-10D+{9\over2})\mathfrak{b}_{_4}
+4\mathfrak{b}_{_6}-2(D-3)\mathfrak{b}_{_7}\Big]\Big\}
\;,\nonumber\\
&&C_{_{\rm\mathrm{VII}}}=
C_{_{\rm\mathrm{III}}}
\;,\nonumber\\
&&C_{_{\rm\mathrm{VIII}}}=
{\Gamma^2({D\over2}-1)\over(4\pi)^{D}
(6D^2-32D+45)}\Big\{-{8(2D^2-8D+7)\over(D-2)(D-3)}
\mathfrak{b}_{_1}
\nonumber\\
&&\hspace{1.0cm}
+{9(2D^2-17)\over4(D-3)}\mathfrak{b}_{_2}
+(2D^2-16D+31)\Big[16(-1)^D\mathfrak{b}_{_3}-{6\over D-3}\mathfrak{b}_{_5}\Big]
\nonumber\\
&&\hspace{1.0cm}
+(3D^2-32D+{141\over2})\Big[3(-1)^D\mathfrak{b}_{_4}
+\mathfrak{b}_{_7}\Big]+32\mathfrak{b}_{_6}\Big\}
\;,\nonumber\\
&&C_{_{\rm\mathrm{IX}}}=
{\Gamma^2({D\over2}-1)\over(4\pi)^{D}
(6D^2-32D+45)}\Big\{{6(2D^2-8D+7)\over(D-2)(D-3)}
\mathfrak{b}_{_1}
\nonumber\\
&&\hspace{1.0cm}
-{6D^2+4D-63\over2(D-3)}\mathfrak{b}_{_2}
+4(D-3)\Big[16(-1)^D\mathfrak{b}_{_3}+9(-1)^D\mathfrak{b}_{_4}
+3\mathfrak{b}_{_7}\Big]
\nonumber\\
&&\hspace{1.0cm}
-24\Big[\mathfrak{b}_{_5}+\mathfrak{b}_{_6}\Big]\Big\}
\;,\nonumber\\
&&C_{_{\rm\mathrm{X}}}=
{\Gamma^2({D\over2}-1)\over(4\pi)^{D}}\Big\{{1\over4}\mathfrak{b}_{_2}
+{D-3\over2}\Big[(-1)^D\mathfrak{b}_{_4}-\mathfrak{b}_{_7}\Big]\Big\}
\;,\nonumber\\
&&C_{_{\rm\mathrm{XI}}}=
{\Gamma^2({D\over2}-1)\over(4\pi)^{D}}\Big\{{1\over4(D-3)}\mathfrak{b}_{_2}
-{3\over2}(-1)^D\mathfrak{b}_{_4}+{1\over2}\mathfrak{b}_{_7}\Big\}
\;,\nonumber\\
&&C_{_{\rm\mathrm{XII}}}=
{\Gamma^2({D\over2}-1)\over2(4\pi)^{D}
(D-3)}\mathfrak{b}_{_2}
\;,\nonumber\\
&&C_{_{\rm\mathrm{XIII}}}=
{\Gamma^2({D\over2}-1)\over(4\pi)^{D}}\Big\{{1\over2(D-3)}\mathfrak{b}_{_2}
+(-1)^D\mathfrak{b}_{_4}\Big\}
\;,\nonumber\\
&&C_{_{\rm\mathrm{XIV}}}=
C_{_{\rm\mathrm{XII}}}\;.
\label{combinatorial-coefficients}
\end{eqnarray}
Where
\begin{eqnarray}
&&\mathfrak{b}_{_1}={2\Gamma({D\over2}-1)\Gamma(4-D)\over(D-3)(D-4)
\Gamma({3D\over2}-4)}
\;,\nonumber\\
&&\mathfrak{b}_{_2}={\Gamma({D\over2}-2)\Gamma(4-D)\over\Gamma({3D\over2}-4)}
+\Big({m_{_{\rm IR}}^2\over\Lambda^2}\Big)^{D/2-2}
{\Gamma^2(2-{D\over2})\over\Gamma(D-2)}
\;,\nonumber\\
&&\mathfrak{b}_{_3}={\Gamma(2-{D\over2})\over\Gamma({D\over2})}
\Big[\Gamma(4-D)-\Big({m_{_{\rm IR}}^2\over\Lambda^2}\Big)^{D/2-2}
{\Gamma(3-{D\over2})\over\Gamma({D\over2}-1)}\Big]
\;,\nonumber\\
&&\mathfrak{b}_{_4}={\Gamma(2-{D\over2})\Gamma(3-D)\over\Gamma({D\over2})}
\;,\nonumber\\
&&\mathfrak{b}_{_5}=\Big[\Big(1-(-1)^{2-D/2}\Big){\Gamma(1-{D\over2})\Gamma(3-D)
\Gamma(2D-6)\over\Gamma(D-3)\Gamma({3D\over2}-4)}
\nonumber\\
&&\hspace{1.0cm}
+(-1)^{2-D/2}{\Gamma(2-{D\over2})\Gamma(3-D)\over\Gamma({D\over2})}\Big]
\;,\nonumber\\
&&\mathfrak{b}_{_6}=-{4\Gamma(3-{D\over2})
\Gamma(3-D)\Gamma(2D-8)\over\Gamma(D-4)\Gamma({3D\over2}-4)}
\;,\nonumber\\
&&\mathfrak{b}_{_7}={4\Gamma(2-{D\over2})
\Gamma(3-D)\Gamma(2D-6)\over(3D-8)\Gamma(D-3)\Gamma({3D\over2}-4)}\;.
\label{boundary-values}
\end{eqnarray}

The above fundamental system of solutions is constructed from
the GKZ hypergeometric system of partial differential equations
on the generic stratum of the Grassmannian \(G_{_{5,8}}\).
Upon restricting the GKZ system to the special stratum defined
by Eq.~(\ref{DUN-2-3g}), the dimension of the corresponding solution space
decreases. Consequently, the fundamental hypergeometric solutions,
which are linearly independent on the generic stratum, become
linearly dependent upon restriction to the special stratum.
Consequently, the linear combination
coefficients are no longer unique, and different choices of regular
kinematic points may yield superficially different analytic
representations of the same Feynman integral. Nevertheless, these
representations can be rigorously shown to be equivalent on the
same connected components through the generalized Gauss reciprocal
and Gauss-Kummer relations presented in the Appendices, together with
the aforementioned adjacent relations. This equivalence reflects
the intrinsic algebraic structure of the hypergeometric solution
space on the special stratum and provides an important consistency
check on our analytic calculations.

\section{Summary and Prospects\label{sec6}}
\indent\indent
Building on our previous work~\cite{Feng:2022kgh,Feng:2024xio},
we establish a systematic framework for investigating the analytic
structure of multiloop Feynman integrals through combinatorial
geometry and generalized hypergeometric functions. For the 2-loop 3-point
diagram with 4 propagators, we embed the integral in the specific stratum of
the Grassmannian \(G_{_{5,8}}\) and express it as a linear combination of
14 fundamental hypergeometric solutions on a given connected component.
The expansion coefficients are determined by the integral
values at 14 suitably chosen regular points, provided the corresponding
evaluation matrix is nonsingular. This framework reduces the analytic
evaluation of the integral to determining its values at finitely
many regular points and exploiting the transformation
properties of the fundamental solutions.

The generalized Gauss reciprocal and Gauss-Kummer relations
establish explicit connections between local representations
in distinct convergence domains, enabling systematic analytic
continuation throughout the nonsingular domain. These relations
also provide powerful tools for investigating the local analytic
behavior of the integral near its singular locus and
relating boundary values on opposite sides of it.

The applicability of this framework extends beyond the topology
considered here. For instance, the Feynman integrals for 2-loop 4-point diagrams
with 5 or 6 propagators can be embedded on some strata of the Grassmannian
\(G_{_{7,10}}\) through suitable parametrizations. By constructing
the corresponding fundamental solution systems, determining
their combinatorial coefficients at regular kinematic points, and
establishing the associated transformation relations, this
approach offers a promising route toward the analytic evaluation
of more complicated multiloop integrals. More broadly,
the framework establishes a systematic connection between Feynman integrals
and combinatorial geometry, laying the foundation for a unified
understanding of their singular loci, analytic continuation,
and global analytic structure.

\begin{acknowledgments}
\indent\indent
The work has been supported partly by the National Natural Science Foundation
of China (NNSFC) with Grant Nos. 12675001 and 12235008.
\end{acknowledgments}

\appendix
\section{The reciprocal relations\label{app1}}
\indent\indent
In our calculations, we encounter ten generalized hypergeometric
functions, each depending on eight independent variables.
Their multiple power-series representations in a neighborhood
of the origin are provided in the text. As discussed therein,
the expression on the right-hand side of each reciprocal
transformation relation should be understood as the analytic
continuation of the generalized hypergeometric function
on the left-hand side, under the action of the corresponding
reciprocal transformation operator, from one connected
component of its domain of definition to other connected components.

Furthermore, all the reciprocal transformation relations derived
in this work satisfy the involution property, namely,
the successive application of the corresponding reciprocal
transformation operator twice yields the identity transformation.
This property not only reflects the underlying algebraic
structure of the reciprocal transformations but also provides
an important consistency check on both the intermediate results
obtained during the derivations and the final transformation relations.

\subsection{The reciprocal relations for
$H_{{\rm\mathrm{I}}}$\label{app1-1}}
\indent\indent
\begin{eqnarray}
&&\widehat{\mathrm{Inv}}_{x_{_1}}H_{{\rm\mathrm{I}}}
\left(\left.
\begin{array}{c}(a_{_1},\cdots,a_{_6})\\c
\end{array}\right| (x_{_1},\cdots,x_{_8})\right)
\nonumber\\
&&\hspace{-0.5cm}=
{\Gamma(c)\Gamma(a_{_1}-a_{_5})\over\Gamma(a_{_1})\Gamma(c-a_{_5})}
(-x_{_1})^{-a_{_5}}
\nonumber\\
&&\hspace{0.0cm}\times
H_{{\rm\mathrm{V}}}\left(\left.\begin{array}{c}
(a_{_2},a_{_3},a_{_4},a_{_5},a_{_6}),
a_{_1}-a_{_5}\\c-a_{_5}\end{array}\right|\left.\begin{array}{c}
({1\over x_{_1}},x_{_4},{x_{_3}\over x_{_1}},x_{_6},\\
{x_{_5}\over x_{_1}},x_{_8},{x_{_7}\over x_{_1}},x_{_2})
\end{array}\right.\right)
\nonumber\\
&&\hspace{0.0cm}
+{\Gamma(c)\Gamma(a_{_5}-a_{_1})\over\Gamma(a_{_5})\Gamma(c-a_{_1})}
(-x_{_1})^{-a_{_1}}
\nonumber\\
&&\hspace{0.0cm}\times
H_{{\rm\mathrm{VI}}}\left(\left.\begin{array}{c}
(a_{_1},a_{_2},a_{_3},a_{_4},a_{_6}),
a_{_5}-a_{_1}\\c-a_{_1}\end{array}\right|\left.\begin{array}{c}
({x_{_2}\over x_{_1}},{1\over x_{_1}},
x_{_3},x_{_4},\\ x_{_5},x_{_6},x_{_7},x_{_8})\end{array}\right.\right)\;.
\label{HF-ConfigI-4}
\end{eqnarray}

\begin{eqnarray}
&&\widehat{\mathrm{Inv}}_{x_{_2}}H_{{\rm\mathrm{I}}}
\left(\left.\begin{array}{c}(a_{_1},\cdots,a_{_6})\\c
\end{array}\right| (x_{_1},\cdots,x_{_8})\right)
\nonumber\\
&&\hspace{-0.5cm}=
{\Gamma(c)\Gamma(a_{_1}-a_{_6})\over\Gamma(a_{_1})\Gamma(c-a_{_6})}
(-x_{_2})^{-a_{_6}}
\nonumber\\
&&\hspace{0.0cm}\times
H_{{\rm\mathrm{V}}}\left(\left.\begin{array}{c}
(a_{_2},a_{_3},a_{_4},a_{_6},a_{_5}),
a_{_1}-a_{_6}\\c-a_{_6}\end{array}\right|\left.\begin{array}{c}
({1\over x_{_2}},x_{_3},{x_{_4}\over x_{_2}},x_{_5},\\
{x_{_6}\over x_{_2}},x_{_7},{x_{_8}\over x_{_2}},x_{_1})
\end{array}\right.\right)
\nonumber\\
&&\hspace{0.0cm}
+{\Gamma(c)\Gamma(a_{_6}-a_{_1})\over\Gamma(a_{_6})\Gamma(c-a_{_1})}
(-x_{_2})^{-a_{_1}}
\nonumber\\
&&\hspace{0.0cm}\times
H_{{\rm\mathrm{VI}}}\left(\left.\begin{array}{c}
(a_{_1},a_{_2},a_{_3},a_{_4},a_{_5}),
a_{_6}-a_{_1}\\c-a_{_1}\end{array}\right|\left.\begin{array}{c}
({x_{_1}\over x_{_2}},{1\over x_{_2}},
x_{_4},x_{_3},\\ x_{_6},x_{_5},x_{_8},x_{_7})
\end{array}\right.\right)\;.
\label{HF-ConfigI-7}
\end{eqnarray}

\begin{eqnarray}
&&\widehat{\mathrm{Inv}}_{x_{_3}}H_{{\rm\mathrm{I}}}
\left(\left.\begin{array}{c}(a_{_1},\cdots,a_{_6})\\c
\end{array}\right| (x_{_1},\cdots,x_{_8})\right)
\nonumber\\
&&\hspace{-0.5cm}=
{\Gamma(c)\Gamma(a_{_2}-a_{_5})\over\Gamma(a_{_2})\Gamma(c-a_{_5})}
(-x_{_3})^{-a_{_5}}
\nonumber\\
&&\hspace{0.0cm}\times
H_{{\rm\mathrm{V}}}\left(\left.\begin{array}{c}
(a_{_1},a_{_3},a_{_4},a_{_5},a_{_6}),
a_{_2}-a_{_5}\\c-a_{_5}\end{array}\right|\left.\begin{array}{c}
({1\over x_{_3}},x_{_2},{x_{_1}\over x_{_3}},x_{_6},\\
{x_{_5}\over x_{_3}},x_{_8},{x_{_7}\over x_{_3}},x_{_4})
\end{array}\right.\right)
\nonumber\\
&&\hspace{0.0cm}
+{\Gamma(c)\Gamma(a_{_5}-a_{_2})\over\Gamma(a_{_5})\Gamma(c-a_{_2})}
(-x_{_3})^{-a_{_2}}
\nonumber\\
&&\hspace{0.0cm}\times
H_{{\rm\mathrm{VI}}}\left(\left.\begin{array}{c}
(a_{_2},a_{_1},a_{_3},a_{_4},a_{_6}),
a_{_5}-a_{_2}\\c-a_{_2}\end{array}\right|\left.\begin{array}{c}
({x_{_4}\over x_{_3}},{1\over x_{_3}},x_{_1},x_{_2},\\
x_{_5},x_{_6},x_{_7},x_{_8})\end{array}\right.\right)\;.
\label{HF-ConfigI-10}
\end{eqnarray}

\begin{eqnarray}
&&\widehat{\mathrm{Inv}}_{x_{_4}}H_{{\rm\mathrm{I}}}
\left(\left.\begin{array}{c}(a_{_1},\cdots,a_{_6})\\c
\end{array}\right| (x_{_1},\cdots,x_{_8})\right)
\nonumber\\
&&\hspace{-0.5cm}=
{\Gamma(c)\Gamma(a_{_2}-a_{_6})\over\Gamma(a_{_2})\Gamma(c-a_{_6})}
(-x_{_4})^{-a_{_6}}
\nonumber\\
&&\hspace{0.0cm}\times
H_{{\rm\mathrm{V}}}\left(\left.\begin{array}{c}
(a_{_4},a_{_1},a_{_3},a_{_6},a_{_5}),
a_{_2}-a_{_6}\\c-a_{_6}\end{array}\right|\left.\begin{array}{c}
({1\over x_{_4}},x_{_7},{x_{_8}\over x_{_4}},x_{_1},\\
{x_{_2}\over x_{_4}},x_{_5},{x_{_6}\over x_{_4}},x_{_3})
\end{array}\right.\right)
\nonumber\\
&&\hspace{0.0cm}
+{\Gamma(c)\Gamma(a_{_6}-a_{_2})\over\Gamma(a_{_6})\Gamma(c-a_{_2})}
(-x_{_4})^{-a_{_2}}
\nonumber\\
&&\hspace{0.0cm}\times
H_{{\rm\mathrm{VI}}}\left(\left.\begin{array}{c}
(a_{_2},a_{_1},a_{_3},a_{_4},a_{_5}),
a_{_6}-a_{_2}\\c-a_{_2}\end{array}\right|\left.\begin{array}{c}
({x_{_3}\over x_{_4}},{1\over x_{_4}},x_{_2},x_{_1},\\
x_{_6},x_{_5},x_{_8},x_{_7})\end{array}\right.\right)\;.
\label{HF-ConfigI-13}
\end{eqnarray}

\begin{eqnarray}
&&\widehat{\mathrm{Inv}}_{x_{_5}}H_{{\rm\mathrm{I}}}
\left(\left.\begin{array}{c}(a_{_1},\cdots,a_{_6})\\c
\end{array}\right| (x_{_1},\cdots,x_{_8})\right)
\nonumber\\
&&\hspace{-0.5cm}=
{\Gamma(c)\Gamma(a_{_3}-a_{_5})\over\Gamma(a_{_3})\Gamma(c-a_{_5})}
(-x_{_5})^{-a_{_5}}
\nonumber\\
&&\hspace{0.0cm}\times
H_{{\rm\mathrm{V}}}\left(\left.\begin{array}{c}
(a_{_1},a_{_2},a_{_4},a_{_5},a_{_6})
,a_{_3}-a_{_5}\\c-a_{_5}\end{array}\right|\left.\begin{array}{c}
({1\over x_{_5}},x_{_2},{x_{_1}\over x_{_5}},x_{_4},\\
{x_{_3}\over x_{_5}},x_{_8},{x_{_7}\over x_{_5}},x_{_6})
\end{array}\right.\right)
\nonumber\\
&&\hspace{0.0cm}
+{\Gamma(c)\Gamma(a_{_5}-a_{_3})\over\Gamma(a_{_5})\Gamma(c-a_{_3})}
(-x_{_3})^{-a_{_3}}
\nonumber\\
&&\hspace{0.0cm}\times
H_{{\rm\mathrm{VI}}}\left(\left.\begin{array}{c}
(a_{_3},a_{_2},a_{_1},a_{_4},a_{_6}),
a_{_5}-a_{_3}\\c-a_{_3}\end{array}\right|\left.\begin{array}{c}
({x_{_6}\over x_{_5}},{1\over x_{_5}},x_{_3},x_{_4},\\
x_{_1},x_{_2},x_{_7},x_{_8})\end{array}\right.\right)\;.
\label{HF-ConfigI-16}
\end{eqnarray}

\begin{eqnarray}
&&\widehat{\mathrm{Inv}}_{x_{_6}}H_{{\rm\mathrm{I}}}
\left(\left.\begin{array}{c}(a_{_1},\cdots,a_{_6})\\c
\end{array}\right| (x_{_1},\cdots,x_{_8})\right)
\nonumber\\
&&\hspace{-0.5cm}=
{\Gamma(c)\Gamma(a_{_3}-a_{_6})\over\Gamma(a_{_3})\Gamma(c-a_{_6})}
(-x_{_6})^{-a_{_6}}
\nonumber\\
&&\hspace{0.0cm}\times
H_{{\rm\mathrm{V}}}\left(\left.\begin{array}{c}
(a_{_2},a_{_4},a_{_1},a_{_6},a_{_5})
,a_{_3}-a_{_6}\\c-a_{_6}\end{array}\right|\left.\begin{array}{c}
({1\over x_{_6}},x_{_3},{x_{_4}\over x_{_6}},x_{_7},\\
{x_{_8}\over x_{_6}},x_{_1},{x_{_2}\over x_{_6}},x_{_5})\end{array}\right.\right)
\nonumber\\
&&\hspace{0.0cm}
+{\Gamma(c)\Gamma(a_{_6}-a_{_3})\over\Gamma(a_{_6})\Gamma(c-a_{_3})}
(-x_{_6})^{-a_{_3}}
\nonumber\\
&&\hspace{0.0cm}\times
H_{{\rm\mathrm{VI}}}\left(\left.\begin{array}{c}
(a_{_3},a_{_2},a_{_1},a_{_4},a_{_5}),
a_{_6}-a_{_3}\\c-a_{_3}\end{array}\right|\left.\begin{array}{c}
({x_{_5}\over x_{_6}},{1\over x_{_6}},x_{_4},x_{_3},\\
x_{_2},x_{_1},x_{_8},x_{_7})\end{array}\right.\right)\;.
\label{HF-ConfigI-19}
\end{eqnarray}

\begin{eqnarray}
&&\widehat{\mathrm{Inv}}_{x_{_7}}H_{{\rm\mathrm{I}}}
\left(\left.\begin{array}{c}(a_{_1},\cdots,a_{_6})\\c
\end{array}\right| (x_{_1},\cdots,x_{_8})\right)
\nonumber\\
&&\hspace{-0.5cm}=
{\Gamma(c)\Gamma(a_{_4}-a_{_5})\over\Gamma(a_{_4})\Gamma(c-a_{_5})}
(-x_{_7})^{-a_{_5}}
\nonumber\\
&&\hspace{0.0cm}\times
H_{{\rm\mathrm{V}}}\left(\left.\begin{array}{c}
(a_{_2},a_{_1},a_{_3},a_{_5},a_{_6}),
a_{_4}-a_{_5}\\c-a_{_5}\end{array}\right|\left.\begin{array}{c}
({1\over x_{_7}},x_{_4},{x_{_3}\over x_{_7}},x_{_2},\\
{x_{_1}\over x_{_7}},x_{_6},{x_{_5}\over x_{_7}},x_{_8})
\end{array}\right.\right)
\nonumber\\
&&\hspace{0.0cm}
+{\Gamma(c)\Gamma(a_{_5}-a_{_4})\over\Gamma(a_{_5})\Gamma(c-a_{_4})}
(-x_{_7})^{-a_{_4}}
\nonumber\\
&&\hspace{0.0cm}\times
H_{{\rm\mathrm{VI}}}\left(\left.\begin{array}{c}
(a_{_4},a_{_2},a_{_3},a_{_1},a_{_6}),
a_{_5}-a_{_4}\\c-a_{_4}\end{array}\right|\left.\begin{array}{c}
({x_{_8}\over x_{_7}},{1\over x_{_7}},x_{_3},x_{_4},\\
x_{_5},x_{_6},x_{_1},x_{_2})\end{array}\right.\right)\;.
\label{HF-ConfigI-22}
\end{eqnarray}

\begin{eqnarray}
&&\widehat{\mathrm{Inv}}_{x_{_8}}H_{{\rm\mathrm{I}}}
\left(\left.\begin{array}{c}(a_{_1},\cdots,a_{_6})\\c
\end{array}\right| (x_{_1},\cdots,x_{_8})\right)
\nonumber\\
&&\hspace{-0.5cm}=
{\Gamma(c)\Gamma(a_{_4}-a_{_6})\over\Gamma(a_{_4})\Gamma(c-a_{_6})}
(-x_{_8})^{-a_{_6}}
\nonumber\\
&&\hspace{0.0cm}\times
H_{{\rm\mathrm{V}}}\left(\left.\begin{array}{c}
(a_{_1},a_{_2},a_{_3},a_{_6},a_{_5}),
a_{_4}-a_{_6}\\c-a_{_6}\end{array}\right|\left.\begin{array}{c}
({1\over x_{_8}},x_{_1},{x_{_2}\over x_{_8}},x_{_3},\\
{x_{_4}\over x_{_8}},x_{_5},{x_{_6}\over x_{_8}},x_{_7})\end{array}\right.\right)
\nonumber\\
&&\hspace{0.0cm}
+{\Gamma(c)\Gamma(a_{_6}-a_{_4})\over\Gamma(a_{_6})\Gamma(c-a_{_4})}
(-x_{_8})^{-a_{_4}}
\nonumber\\
&&\hspace{0.0cm}\times
H_{{\rm\mathrm{VI}}}\left(\left.\begin{array}{c}
(a_{_4},a_{_2},a_{_3},a_{_1},a_{_5}),
a_{_6}-a_{_4}\\c-a_{_4}\end{array}\right|\left.\begin{array}{c}
({x_{_7}\over x_{_8}},{1\over x_{_8}},x_{_4},x_{_3},\\
x_{_6},x_{_5},x_{_2},x_{_1})\end{array}\right.\right)\;.
\label{HF-ConfigI-25}
\end{eqnarray}

\subsection{The reciprocal relations for
$H_{{\rm\mathrm{II}}}$\label{app1-2}}
\indent\indent
\begin{eqnarray}
&&\widehat{\mathrm{Inv}}_{x_{_1}}H_{{\rm\mathrm{II}}}
\left(\left.\begin{array}{c}(a_{_1},a_{_2},a_{_3},a_{_4}),b\\ (c_{_1},c_{_2})
\end{array}\right| (x_{_1},\cdots,x_{_8})\right)
\nonumber\\
&&\hspace{-0.5cm}=
{\Gamma(1-b)\Gamma(c_{_2}-c_{_1})\over\Gamma(1-c_{_1})\Gamma(c_{_2}-b)}
(-x_{_1})^{-1+c_{_2}}
\nonumber\\
&&\hspace{0.0cm}\times
H_{{\rm\mathrm{V}}}\left(\left.\begin{array}{c}
(a_{_3},a_{_1},a_{_2},a_{_4},1+b-c_{_2}),
1-c_{_2}\\1+c_{_1}-c_{_2}\end{array}\right|\left.\begin{array}{c}
(x_{_1}x_{_2},x_{_8},x_{_1}x_{_7},x_{_4},\\
x_{_1}x_{_3},x_{_6},x_{_1}x_{_5},{1\over x_{_1}})
\end{array}\right.\right)
\nonumber\\
&&\hspace{0.0cm}
+{\Gamma(c_{_1}-c_{_2})\Gamma(1-b)\over\Gamma(c_{_1}-b)\Gamma(1-c_{_2})}
(-x_{_1})^{-1+c_{_1}}
\nonumber\\
&&\hspace{0.0cm}\times
H_{{\rm\mathrm{VI}}}\left(\left.\begin{array}{c}
(1+b-c_{_1},a_{_1},a_{_2},a_{_3},a_{_4}),
c_{_1}-c_{_2}\\c_{_1}\end{array}\right|\left.\begin{array}{c}
(x_{_2},{1\over x_{_1}},x_{_1}x_{_4},x_{_1}x_{_3},\\
x_{_1}x_{_6},x_{_1}x_{_5},x_{_1}x_{_8},x_{_1}x_{_7})
\end{array}\right.\right)\;.
\label{HF-ConfigII-4}
\end{eqnarray}

\begin{eqnarray}
&&\widehat{\mathrm{Inv}}_{x_{_2}}H_{{\rm\mathrm{II}}}
\left(\left.\begin{array}{c}(a_{_1},a_{_2},a_{_3},a_{_4}),b\\ (c_{_1},c_{_2})
\end{array}\right| (x_{_1},\cdots,x_{_8})\right)
\nonumber\\
&&\hspace{-0.5cm}=
{\Gamma(a_{_4}-b)\Gamma(c_{_2})\over\Gamma(a_{_4})\Gamma(c_{_2}-b)}
(-x_{_2})^{-b}
\nonumber\\
&&\hspace{0.0cm}\times
H_{{\rm\mathrm{II}}}\left(\left.\begin{array}{c}
(a_{_1},a_{_2},a_{_3},1+b-c_{_2}),
b\\(c_{_1},1-a_{_4}+b)\end{array}\right|\left.\begin{array}{c}
(x_{_1}x_{_2},{1\over x_{_2}},{x_{_4}\over x_{_2}},{x_{_3}\over x_{_2}},\\
{x_{_6}\over x_{_2}},{x_{_5}\over x_{_2}},{x_{_8}\over x_{_2}},
{x_{_7}\over x_{_2}})\end{array}\right.\right)
\nonumber\\
&&\hspace{0.0cm}
+{\Gamma(b-a_{_4})\Gamma(c_{_2})\over\Gamma(b)\Gamma(c_{_2}-a_{_4})}
(-x_{_2})^{-a_{_4}}
\nonumber\\
&&\hspace{0.0cm}\times
H_{{\rm\mathrm{VI}}}\left(\left.\begin{array}{c}
(1+a_{_4}-c_{_2},a_{_1},a_{_2},a_{_3},a_{_4}),
b-a_{_4}\\c_{_1}\end{array}\right|\left.\begin{array}{c}
({1\over x_{_2}},x_{_1},x_{_4},{x_{_3}\over x_{_2}},\\
x_{_6},{x_{_5}\over x_{_2}},x_{_8},{x_{_7}\over x_{_2}})
\end{array}\right.\right)\;.
\label{HF-ConfigII-7}
\end{eqnarray}

\begin{eqnarray}
&&\widehat{\mathrm{Inv}}_{x_{_3}}H_{{\rm\mathrm{II}}}
\left(\left.\begin{array}{c}(a_{_1},a_{_2},a_{_3},a_{_4}),b\\ (c_{_1},c_{_2})
\end{array}\right| (x_{_1},\cdots,x_{_8})\right)
\nonumber\\
&&\hspace{-0.5cm}=
{\Gamma(c_{_1})\Gamma(c_{_2})\Gamma(a_{_1}-b)\Gamma(a_{_4}-b)\over
\Gamma(a_{_1})\Gamma(a_{_4})\Gamma(c_{_1}-b)\Gamma(c_{_2}-b)}x_{_3}^{-b}
\nonumber\\
&&\hspace{0.0cm}\times
H_{{\rm\mathrm{II}}}\left(\left.\begin{array}{c}
(1-c_{_1}+b,a_{_2},a_{_3},1-c_{_2}+b),
b\\(1-a_{_1}+b,1-a_{_4}+b)\end{array}\right|\left.\begin{array}{c}
(x_{_1}x_{_3},{x_{_4}\over x_{_3}},{1\over x_{_3}},{x_{_2}\over x_{_3}},\\
{x_{_6}\over x_{_3}},{x_{_5}\over x_{_3}},{x_{_8}\over x_{_3}},
{x_{_7}\over x_{_3}})\end{array}\right.\right)
\nonumber\\
&&\hspace{0.0cm}
+{\Gamma(c_{_1})\Gamma(c_{_2})\Gamma(a_{_1}-a_{_4})
\Gamma(b-a_{_4})\over\Gamma(a_{_1})\Gamma(b)
\Gamma(c_{_1}-a_{_4})\Gamma(c_{_2}-a_{_4})}x_{_3}^{-a_{_4}}
\nonumber\\
&&\hspace{0.0cm}\times
H_{{\rm\mathrm{IV}}}\left(\left.\begin{array}{c}
(a_{_2},a_{_3},1-c_{_2}+a_{_4},a_{_4}),
1-c_{_1}+a_{_4}\\(1-a_{_1}+a_{_4},1-b+a_{_4})
\end{array}\right|\left.\begin{array}{c}
(x_{_4},{x_{_5}\over x_{_3}},x_{_6},{x_{_7}\over x_{_3}},\\
x_{_8},{x_{_2}\over x_{_3}},{1\over x_{_3}},x_{_1})\end{array}\right.\right)
\nonumber\\
&&\hspace{0.0cm}
+{\Gamma(c_{_1})\Gamma(c_{_2})\Gamma(a_{_4}-a_{_1})\Gamma(b-a_{_1})
\over\Gamma(a_{_4})\Gamma(b)\Gamma(c_{_1}-a_{_1})\Gamma(c_{_2}-a_{_1})}
x_{_3}^{-a_{_1}}
\nonumber\\
&&\hspace{0.0cm}\times
H_{{\rm\mathrm{VII}}}\left(\left.\begin{array}{c}
(a_{_1},a_{_2},a_{_3}),(a_{_4}-a_{_1},b-a_{_1})\\(c_{_1}-a_{_1},c_{_2}-a_{_1})
\end{array}\right|\left.\begin{array}{c}
({x_{_4}\over x_{_3}},{1\over x_{_3}},x_{_1},x_{_2},\\
x_{_5},x_{_6},x_{_7},x_{_8})\end{array}\right.\right)\;.
\label{HF-ConfigII-11-1}
\end{eqnarray}

\begin{eqnarray}
&&\widehat{\mathrm{Inv}}_{x_{_4}}H_{{\rm\mathrm{II}}}
\left(\left.\begin{array}{c}(a_{_1},a_{_2},a_{_3},a_{_4}),b\\ (c_{_1},c_{_2})
\end{array}\right| (x_{_1},\cdots,x_{_8})\right)
\nonumber\\
&&\hspace{-0.5cm}=
{\Gamma(c_{_1})\Gamma(a_{_1}-b)\over\Gamma(a_{_1})\Gamma(c_{_1}-b)}
(-x_{_4})^{-b}
\nonumber\\
&&\hspace{0.0cm}\times
H_{{\rm\mathrm{II}}}\left(\left.\begin{array}{c}
(1-c_{_1}+b,a_{_2},a_{_3},a_{_4}),
b\\(1-a_{_1}+b,c_{_2})\end{array}\right|\left.\begin{array}{c}
(x_{_1}x_{_4},{x_{_3}\over x_{_4}},{x_{_2}\over x_{_4}},{1\over x_{_4}},\\
{x_{_5}\over x_{_4}},{x_{_6}\over x_{_4}},{x_{_7}\over x_{_4}},
{x_{_8}\over x_{_4}})\end{array}\right.\right)
\nonumber\\
&&\hspace{0.0cm}
+{\Gamma(c_{_1})\Gamma(b-a_{_1})\over\Gamma(b)\Gamma(c_{_1}-a_{_1})}
(-x_{_4})^{-a_{_1}}
\nonumber\\
&&\hspace{0.0cm}\times
H_{{\rm\mathrm{III}}}\left(\left.\begin{array}{c}
(a_{_1},a_{_2},a_{_3},a_{_4}),
b-a_{_1}\\(c_{_2},c_{_1}-a_{_1})\end{array}\right|\left.\begin{array}{c}
(x_{_1},{x_{_3}\over x_{_4}},{1\over x_{_4}},x_{_2},\\
x_{_5},x_{_6},x_{_7},x_{_8})\end{array}\right.\right)\;.
\label{HF-ConfigII-14}
\end{eqnarray}

\begin{eqnarray}
&&\widehat{\mathrm{Inv}}_{x_{_5}}H_{{\rm\mathrm{II}}}
\left(\left.\begin{array}{c}(a_{_1},a_{_2},a_{_3},a_{_4}),b\\ (c_{_1},c_{_2})
\end{array}\right| (x_{_1},\cdots,x_{_8})\right)
\nonumber\\
&&\hspace{-0.5cm}=
{\Gamma(c_{_1})\Gamma(c_{_2})\Gamma(a_{_2}-b)\Gamma(a_{_4}-b)\over
\Gamma(a_{_2})\Gamma(a_{_4})\Gamma(c_{_1}-b)\Gamma(c_{_2}-b)}x_{_5}^{-b}
\nonumber\\
&&\hspace{0.0cm}\times
H_{{\rm\mathrm{II}}}\left(\left.\begin{array}{c}
(a_{_1},1-c_{_1}+b,a_{_3},1-c_{_2}+b),
b\\(1-a_{_2}+b,1-a_{_4}+b)\end{array}\right|\left.\begin{array}{c}
(x_{_1}x_{_5},{x_{_6}\over x_{_5}},{x_{_4}\over x_{_5}},{x_{_3}\over x_{_5}},\\
{1\over x_{_5}},{x_{_2}\over x_{_5}},{x_{_8}\over x_{_5}},
{x_{_7}\over x_{_5}})\end{array}\right.\right)
\nonumber\\
&&\hspace{0.0cm}
+{\Gamma(c_{_1})\Gamma(c_{_2})\Gamma(a_{_2}-a_{_4})\Gamma(b-a_{_4})
\over\Gamma(a_{_2})\Gamma(b)\Gamma(c_{_1}-a_{_4})\Gamma(c_{_2}-a_{_4})}
x_{_5}^{-a_{_4}}
\nonumber\\
&&\hspace{0.0cm}\times
H_{{\rm\mathrm{IV}}}\left(\left.\begin{array}{c}
(a_{_1},a_{_3},1-c_{_2}+a_{_4},a_{_4}),
1-c_{_1}+a_{_4}\\(1-a_{_2}+a_{_4},1-b+a_{_4})
\end{array}\right|\left.\begin{array}{c}
(x_{_6},{x_{_3}\over x_{_5}},x_{_4},{x_{_7}\over x_{_5}},\\
x_{_8},{x_{_2}\over x_{_5}},{1\over x_{_5}},x_{_1})
\end{array}\right.\right)
\nonumber\\
&&\hspace{0.0cm}
+{\Gamma(c_{_1})\Gamma(c_{_2})\Gamma(a_{_4}-a_{_2})
\Gamma(b-a_{_2})\over\Gamma(a_{_4})\Gamma(b)
\Gamma(c_{_1}-a_{_2})\Gamma(c_{_2}-a_{_2})}x_{_5}^{-a_{_2}}
\nonumber\\
&&\hspace{0.0cm}\times
H_{{\rm\mathrm{VII}}}\left(\left.\begin{array}{c}
(a_{_2},a_{_1},a_{_3}),
(a_{_4}-a_{_2},b-a_{_2})\\(c_{_1}-a_{_2},c_{_2}-a_{_2})
\end{array}\right|\left.\begin{array}{c}
({x_{_6}\over x_{_5}},{1\over x_{_5}},x_{_1},x_{_2},\\
x_{_3},x_{_4},x_{_7},x_{_8})\end{array}\right.\right)\;.
\label{HF-ConfigII-18}
\end{eqnarray}

\begin{eqnarray}
&&\widehat{\mathrm{Inv}}_{x_{_6}}H_{{\rm\mathrm{II}}}
\left(\left.\begin{array}{c}(a_{_1},a_{_2},a_{_3},a_{_4}),b\\ (c_{_1},c_{_2})
\end{array}\right| (x_{_1},\cdots,x_{_8})\right)
\nonumber\\
&&\hspace{-0.5cm}=
{\Gamma(c_{_1})\Gamma(a_{_2}-b)\over\Gamma(a_{_2})\Gamma(c_{_1}-b)}
(-x_{_6})^{-b}
\nonumber\\
&&\hspace{0.0cm}\times
H_{{\rm\mathrm{II}}}\left(\left.\begin{array}{c}
(a_{_1},1-c_{_1}+b,a_{_3},a_{_4}),
b\\(1-a_{_2}+b,c_{_2})\end{array}\right|\left.\begin{array}{c}
(x_{_1}x_{_6},{x_{_5}\over x_{_6}},{x_{_3}\over x_{_6}},{x_{_4}\over x_{_6}},\\
{x_{_2}\over x_{_6}},{1\over x_{_6}},{x_{_7}\over x_{_6}},
{x_{_8}\over x_{_6}})\end{array}\right.\right)
\nonumber\\
&&\hspace{0.0cm}
+{\Gamma(c_{_1})\Gamma(b-a_{_2})\over\Gamma(b)\Gamma(c_{_1}-a_{_2})}
(-x_{_6})^{-a_{_2}}
\nonumber\\
&&\hspace{0.0cm}\times
H_{{\rm\mathrm{III}}}\left(\left.\begin{array}{c}
(a_{_2},a_{_1},a_{_3},a_{_4}),
b-a_{_2}\\(c_{_2},c_{_1}-a_{_2})\end{array}\right|\left.\begin{array}{c}
(x_{_1},{x_{_5}\over x_{_6}},{1\over x_{_6}},x_{_2},\\
x_{_3},x_{_4},x_{_7},x_{_8})\end{array}\right.\right)\;.
\label{HF-ConfigII-21}
\end{eqnarray}

\begin{eqnarray}
&&\widehat{\mathrm{Inv}}_{x_{_7}}H_{{\rm\mathrm{II}}}
\left(\left.\begin{array}{c}(a_{_1},a_{_2},a_{_3},a_{_4}),b\\ (c_{_1},c_{_2})
\end{array}\right| (x_{_1},\cdots,x_{_8})\right)
\nonumber\\
&&\hspace{-0.5cm}=
{\Gamma(c_{_1})\Gamma(c_{_2})\Gamma(a_{_3}-b)\Gamma(a_{_4}-b)\over
\Gamma(a_{_3})\Gamma(a_{_4})\Gamma(c_{_1}-b)\Gamma(c_{_2}-b)}x_{_7}^{-b}
\nonumber\\
&&\hspace{0.0cm}\times
H_{{\rm\mathrm{II}}}\left(\left.\begin{array}{c}
(a_{_1},a_{_2},1-c_{_1}+b,1-c_{_2}+b),
b\\(1-a_{_3}+b,1-a_{_4}+b)\end{array}\right|\left.\begin{array}{c}
(x_{_1}x_{_7},{x_{_8}\over x_{_7}},{x_{_4}\over x_{_7}},{x_{_3}\over x_{_7}},\\
{x_{_6}\over x_{_7}},{x_{_5}\over x_{_7}},{1\over x_{_7}},
{x_{_2}\over x_{_7}})\end{array}\right.\right)
\nonumber\\
&&\hspace{0.0cm}
+{\Gamma(c_{_1})\Gamma(c_{_2})\Gamma(a_{_3}-a_{_4})\Gamma(b-a_{_4})
\over\Gamma(a_{_3})\Gamma(b)\Gamma(c_{_1}-a_{_4})\Gamma(c_{_2}-a_{_4})}
x_{_7}^{-a_{_4}}
\nonumber\\
&&\hspace{0.0cm}\times
H_{{\rm\mathrm{IV}}}\left(\left.\begin{array}{c}
(a_{_2},a_{_1},1-c_{_2}+a_{_4},a_{_4}),
1-c_{_1}+a_{_4}\\(1-a_{_3}+a_{_4},1-b+a_{_4})
\end{array}\right|\left.\begin{array}{c}
(x_{_8},{x_{_5}\over x_{_7}},x_{_6},{x_{_3}\over x_{_7}},\\
x_{_4},{x_{_2}\over x_{_7}},{1\over x_{_7}},x_{_1})
\end{array}\right.\right)
\nonumber\\
&&\hspace{0.0cm}
+{\Gamma(c_{_1})\Gamma(c_{_2})\Gamma(a_{_4}-a_{_3})\Gamma(b-a_{_3})\over
\Gamma(a_{_4})\Gamma(b)\Gamma(c_{_1}-a_{_3})\Gamma(c_{_2}-a_{_3})}
x_{_7}^{-a_{_3}}
\nonumber\\
&&\hspace{0.0cm}\times
H_{{\rm\mathrm{VII}}}\left(\left.\begin{array}{c}
(a_{_3},a_{_2},a_{_1}),(a_{_4}-a_{_3},b-a_{_3})\\(c_{_1}-a_{_3},c_{_2}-a_{_3})
\end{array}\right|\left.\begin{array}{c}
({x_{_8}\over x_{_7}},{1\over x_{_7}},x_{_1},x_{_2},\\
x_{_5},x_{_6},x_{_3},x_{_4})\end{array}\right.\right)\;.
\label{HF-ConfigII-25}
\end{eqnarray}

\begin{eqnarray}
&&\widehat{\mathrm{Inv}}_{x_{_8}}H_{{\rm\mathrm{II}}}
\left(\left.\begin{array}{c}(a_{_1},a_{_2},a_{_3},a_{_4}),b\\ (c_{_1},c_{_2})
\end{array}\right| (x_{_1},\cdots,x_{_8})\right)
\nonumber\\
&&\hspace{-0.5cm}=
{\Gamma(c_{_1})\Gamma(a_{_3}-b)\over\Gamma(a_{_3})\Gamma(c_{_1}-b)}
(-x_{_8})^{-b}
\nonumber\\
&&\hspace{0.0cm}\times
H_{{\rm\mathrm{II}}}\left(\left.
\begin{array}{c}(a_{_1},a_{_2},1-c_{_1}+b,a_{_4}),
b\\(1-a_{_3}+b,c_{_2})\end{array}\right|\left.\begin{array}{c}
(x_{_1}x_{_8},{x_{_7}\over x_{_8}},{x_{_3}\over x_{_8}},{x_{_4}\over x_{_8}},\\
{x_{_5}\over x_{_8}},{x_{_6}\over x_{_8}},{x_{_2}\over x_{_8}},
{1\over x_{_8}})\end{array}\right.\right)
\nonumber\\
&&\hspace{0.0cm}
+{\Gamma(c_{_1})\Gamma(b-a_{_3})\over\Gamma(b)\Gamma(c_{_1}-a_{_3})}
(-x_{_8})^{-a_{_3}}
\nonumber\\
&&\hspace{0.0cm}\times
H_{{\rm\mathrm{III}}}\left(\left.\begin{array}{c}
(a_{_3},a_{_2},a_{_1},a_{_4}),
b-a_{_3}\\(c_{_2},c_{_1}-a_{_3})\end{array}\right|\left.\begin{array}{c}
(x_{_1},{x_{_7}\over x_{_8}},{1\over x_{_8}},x_{_2},\\
x_{_5},x_{_6},x_{_3},x_{_4})\end{array}\right.\right)\;.
\label{HF-ConfigII-28}
\end{eqnarray}

\subsection{The reciprocal relations for
$H_{{\rm\mathrm{III}}}$\label{app1-3}}
\indent\indent
\begin{eqnarray}
&&\widehat{\mathrm{Inv}}_{x_{_1}}H_{{\rm\mathrm{III}}}
\left(\left.\begin{array}{c}(a_{_1},a_{_2},a_{_3},a_{_4}),b\\ (c_{_1},c_{_2})
\end{array}\right| (x_{_1},\cdots,x_{_8})\right)
\nonumber\\
&&\hspace{-0.5cm}=
{\Gamma(c_{_1}-c_{_2})\Gamma(1-b)\over
\Gamma(c_{_1}-b)\Gamma(1-c_{_2})}(-x_{_1})^{-1+c_{_1}}
\nonumber\\
&&\hspace{0.0cm}\times
H_{{\rm\mathrm{IV}}}\left(\left.\begin{array}{c}
(a_{_3},a_{_2},a_{_1},a_{_4}),
c_{_1}-c_{_2}\\(c_{_1},c_{_1}-b)\end{array}\right|\left.\begin{array}{c}
({1\over x_{_1}},x_{_1}x_{_7},x_{_8},x_{_1}x_{_5},\\
x_{_6},x_{_1}x_{_4},x_{_1}x_{_2},x_{_3})\end{array}\right.\right)
\nonumber\\
&&\hspace{0.0cm}
+{\Gamma(1-b)\Gamma(c_{_2}-c_{_1})\over\Gamma(1-c_{_1})\Gamma(c_{_2}-b)}
(-x_{_1})^{-1+c_{_2}}
\nonumber\\
&&\hspace{0.0cm}\times
H_{{\rm\mathrm{IX}}}\left(\left.\begin{array}{c}
(1+b-c_{_2},a_{_1},a_{_2},a_{_3},a_{_4}),c_{_2}-c_{_1},\\c_{_2}
\end{array}\right|\left.\begin{array}{c}
(x_{_4},{1\over x_{_1}},x_{_2},{x_{_3}\over x_{_1}},\\
x_{_1}x_{_6},x_{_1}x_{_5},x_{_1}x_{_8},x_{_1}x_{_7})
\end{array}\right.\right)\;.
\label{HF-ConfigIII-4}
\end{eqnarray}

\begin{eqnarray}
&&\widehat{\mathrm{Inv}}_{x_{_2}}H_{{\rm\mathrm{III}}}
\left(\left.\begin{array}{c}(a_{_1},a_{_2},a_{_3},a_{_4}),b\\ (c_{_1},c_{_2})
\end{array}\right| (x_{_1},\cdots,x_{_8})\right)
\nonumber\\
&&\hspace{-0.5cm}=
{\Gamma(c_{_1})\Gamma(a_{_4}-a_{_1})\over
\Gamma(c_{_1}-a_{_1})\Gamma(a_{_4})}(-x_{_2})^{-a_{_1}}
\nonumber\\
&&\hspace{0.0cm}\times
H_{{\rm\mathrm{VII}}}\left(\left.\begin{array}{c}
(a_{_1},a_{_2},a_{_3}),(a_{_4}-a_{_1},b)\\ (c_{_2},c_{_1}-a_{_1})
\end{array}\right|\left.\begin{array}{c}
({1\over x_{_2}},{x_{_3}\over x_{_2}},x_{_1},x_{_4},\\
x_{_5},x_{_6},x_{_7},x_{_8})\end{array}\right.\right)
\nonumber\\
&&\hspace{0.0cm}
+{\Gamma(c_{_1})\Gamma(a_{_1}-a_{_4})\over
\Gamma(c_{_1}-a_{_4})\Gamma(a_{_1})}(-x_{_2})^{-a_{_4}}
\nonumber\\
&&\hspace{0.0cm}\times
H_{{\rm\mathrm{III}}}\left(\left.\begin{array}{c}
(1-c_{_1}+a_{_4},a_{_2},a_{_3},a_{_4}),b\\(1-a_{_1}+a_{_4},c_{_2})
\end{array}\right|\left.\begin{array}{c}
(x_{_3},{1\over x_{_2}},x_{_1},{x_{_4}\over x_{_2}},\\
{x_{_5}\over x_{_2}},x_{_6},{x_{_7}\over x_{_2}},x_{_8})
\end{array}\right.\right)\;.
\label{HF-ConfigIII-7}
\end{eqnarray}

\begin{eqnarray}
&&\widehat{\mathrm{Inv}}_{x_{_3}}H_{{\rm\mathrm{III}}}
\left(\left.\begin{array}{c}(a_{_1},a_{_2},a_{_3},a_{_4}),b\\ (c_{_1},c_{_2})
\end{array}\right| (x_{_1},\cdots,x_{_8})\right)
\nonumber\\
&&\hspace{-0.5cm}=
{\Gamma(1-b)\Gamma(1-c_{_2}-a_{_1})\over
\Gamma(1-b-a_{_1})\Gamma(1-c_{_2})}(-x_{_3})^{-a_{_1}}
\nonumber\\
&&\hspace{0.0cm}\times
H_{{\rm\mathrm{II}}}\left(\left.\begin{array}{c}
(a_{_1},a_{_2},a_{_3},a_{_4}),b+a_{_1}\\(c_{_2}+a_{_1},c_{_1})
\end{array}\right|\left.\begin{array}{c}
(x_{_1},x_{_4},{x_{_2}\over x_{_3}},{1\over x_{_3}},\\
x_{_5},x_{_6},x_{_7},x_{_8})\end{array}\right.\right)
\nonumber\\
&&\hspace{0.0cm}
+{\Gamma(c_{_2}+a_{_1}-1)\Gamma(1-b)\over
\Gamma(a_{_1})\Gamma(c_{_2}-b)}(-x_{_3})^{-1+c_{_2}}
\nonumber\\
&&\hspace{0.0cm}\times
H_{{\rm\mathrm{III}}}\left(\left.\begin{array}{c}
(1+b-c_{_2},a_{_2},a_{_3},a_{_4}),a_{_1}+c_{_2}-1\\(c_{_1},c_{_2})
\end{array}\right|\left.\begin{array}{c}
({x_{_1}\over x_{_3}},x_{_4},{1\over x_{_3}},x_{_2},\\
x_{_3}x_{_5},x_{_3}x_{_6},x_{_3}x_{_7},x_{_3}x_{_8})
\end{array}\right.\right)\;.
\label{HF-ConfigIII-10}
\end{eqnarray}

\begin{eqnarray}
&&\widehat{\mathrm{Inv}}_{x_{_4}}H_{{\rm\mathrm{III}}}
\left(\left.\begin{array}{c}(a_{_1},a_{_2},a_{_3},a_{_4}),b\\ (c_{_1},c_{_2})
\end{array}\right| (x_{_1},\cdots,x_{_8})\right)
\nonumber\\
&&\hspace{-0.5cm}=
{\Gamma(b-a_{_4})\Gamma(c_{_1})\over
\Gamma(b)\Gamma(c_{_1}-a_{_4})}(-x_{_4})^{-a_{_4}}
\nonumber\\
&&\hspace{0.0cm}\times
H_{{\rm\mathrm{IX}}}\left(\left.\begin{array}{c}
(1+a_{_4}-c_{_1},a_{_1},a_{_2},a_{_3},a_{_4}),
b-a_{_4}\\c_{_2}\end{array}\right|\left.\begin{array}{c}
({1\over x_{_4}},x_{_1},{x_{_2}\over x_{_4}},x_{_3},\\
x_{_6},{x_{_5}\over x_{_4}},x_{_8},{x_{_7}\over x_{_4}})
\end{array}\right.\right)
\nonumber\\
&&\hspace{0.0cm}
+{\Gamma(a_{_4}-b)\Gamma(c_{_1})\over
\Gamma(a_{_4})\Gamma(c_{_1}-b)}(-x_{_4})^{-b}
\nonumber\\
&&\hspace{0.0cm}\times
H_{{\rm\mathrm{VII}}}\left(\left.\begin{array}{c}
(a_{_1},a_{_2},a_{_3}),(1-c_{_1}+b,b)\\(c_{_2},1-a_{_4}+b)
\end{array}\right|\left.\begin{array}{c}
(x_{_2},x_{_3}x_{_4},x_{_1}x_{_4},{1\over x_{_4}},\\
{x_{_6}\over x_{_4}},{x_{_5}\over x_{_4}},{x_{_8}\over x_{_4}},
{x_{_7}\over x_{_4}})\end{array}\right.\right)\;.
\label{HF-ConfigIII-13}
\end{eqnarray}

\begin{eqnarray}
&&\widehat{\mathrm{Inv}}_{x_{_5}}H_{{\rm\mathrm{III}}}
\left(\left.\begin{array}{c}(a_{_1},a_{_2},a_{_3},a_{_4}),b\\ (c_{_1},c_{_2})
\end{array}\right| (x_{_1},\cdots,x_{_8})\right)
\nonumber\\
&&\hspace{-0.5cm}=
{\Gamma(c_{_1})\Gamma(c_{_2})\Gamma(a_{_4}-a_{_2})\Gamma(b-a_{_2})\over
\Gamma(a_{_4})\Gamma(b)\Gamma(c_{_1}-a_{_2})\Gamma(c_{_2}-a_{_2})}
x_{_5}^{-a_{_2}}
\nonumber\\
&&\hspace{0.0cm}\times
H_{{\rm\mathrm{VIII}}}\left(\left.\begin{array}{c}
(a_{_2},a_{_1},a_{_3}),(a_{_4}-a_{_2},b-a_{_2})\\(c_{_1}-a_{_2},c_{_2}-a_{_2})
\end{array}\right|\left.\begin{array}{c}
({x_{_6}\over x_{_5}},{1\over x_{_5}},x_{_1},x_{_2},\\
x_{_3},x_{_4},x_{_7},x_{_8})\end{array}\right.\right)
\nonumber\\
&&\hspace{0.0cm}
+{\Gamma(c_{_1})\Gamma(c_{_2})\Gamma(a_{_2}-a_{_4})\Gamma(b-a_{_4})\over
\Gamma(a_{_2})\Gamma(b)\Gamma(c_{_1}-a_{_4})\Gamma(c_{_2}-a_{_4})}
x_{_5}^{-a_{_4}}
\nonumber\\
&&\hspace{0.0cm}\times
H_{{\rm\mathrm{III}}}\left(\left.\begin{array}{c}
(a_{_3},1-c_{_1}+a_{_4},a_{_1},a_{_4}),
1-c_{_2}+a_{_4}\\(1-a_{_2}+a_{_4},1-b+a_{_4})
\end{array}\right|\left.\begin{array}{c}
(x_{_6},{x_{_7}\over x_{_5}},x_{_8},{x_{_4}\over x_{_5}},\\
{1\over x_{_5}},x_{_1},{x_{_2}\over x_{_5}},x_{_3})
\end{array}\right.\right)
\nonumber\\
&&\hspace{0.0cm}
+{\Gamma(c_{_1})\Gamma(c_{_2})\Gamma(a_{_2}-b)\Gamma(a_{_4}-b)\over
\Gamma(a_{_2})\Gamma(a_{_4})\Gamma(c_{_1}-b)\Gamma(c_{_2}-b)}x_{_5}^{-b}
\nonumber\\
&&\hspace{0.0cm}\times
H_{{\rm\mathrm{VII}}}\left(\left.\begin{array}{c}
(a_{_1},1-c_{_2}+b,a_{_3}),(1-c_{_1}+b,b)\\(1-a_{_2}+b,1-a_{_4}+b)
\end{array}\right|\left.\begin{array}{c}
(x_{_2},x_{_3}x_{_5},x_{_1}x_{_5},{x_{_6}\over x_{_5}},\\
{1\over x_{_5}},{x_{_4}\over x_{_5}},{x_{_8}\over x_{_5}},
{x_{_7}\over x_{_5}})\end{array}\right.\right)\;.
\label{HF-ConfigIII-17}
\end{eqnarray}

\begin{eqnarray}
&&\widehat{\mathrm{Inv}}_{x_{_6}}H_{{\rm\mathrm{III}}}
\left(\left.\begin{array}{c}(a_{_1},a_{_2},a_{_3},a_{_4}),b\\ (c_{_1},c_{_2})
\end{array}\right| (x_{_1},\cdots,x_{_8})\right)
\nonumber\\
&&\hspace{-0.5cm}=
{\Gamma(b-a_{_2})\Gamma(c_{_2})\over
\Gamma(b)\Gamma(c_{_2}-a_{_2})}(-x_{_6})^{-a_{_2}}
\nonumber\\
&&\hspace{0.0cm}\times
H_{{\rm\mathrm{IV}}}\left(\left.\begin{array}{c}
(a_{_1},a_{_2},a_{_3},a_{_4}),b-a_{_2}\\(c_{_1},c_{_2}-a_{_2})
\end{array}\right|\left.\begin{array}{c}
(x_{_1},x_{_2},x_{_3},{x_{_5}\over x_{_6}},\\
{1\over x_{_6}},x_{_4},x_{_7},x_{_8})\end{array}\right.\right)
\nonumber\\
&&\hspace{0.0cm}
+{\Gamma(a_{_2}-b)\Gamma(c_{_2})\over
\Gamma(a_{_2})\Gamma(c_{_2}-b)}(-x_{_6})^{-b}
\nonumber\\
&&\hspace{0.0cm}\times
H_{{\rm\mathrm{III}}}\left(\left.\begin{array}{c}
(a_{_1},1-c_{_2}+b,a_{_3},a_{_4}),b\\(c_{_1},1-a_{_2}+b)
\end{array}\right|\left.\begin{array}{c}
(x_{_1}x_{_6},x_{_2},x_{_3}x_{_6},{x_{_5}\over x_{_6}},\\
{x_{_4}\over x_{_6}},{1\over x_{_6}},{x_{_7}\over x_{_6}},
{x_{_8}\over x_{_6}})\end{array}\right.\right)\;.
\label{HF-ConfigIII-20}
\end{eqnarray}

\begin{eqnarray}
&&\widehat{\mathrm{Inv}}_{x_{_7}}H_{{\rm\mathrm{III}}}
\left(\left.\begin{array}{c}(a_{_1},a_{_2},a_{_3},a_{_4}),b\\ (c_{_1},c_{_2})
\end{array}\right| (x_{_1},\cdots,x_{_8})\right)
\nonumber\\
&&\hspace{-0.5cm}=
{\Gamma(c_{_1})\Gamma(c_{_2})\Gamma(a_{_4}-a_{_3})\Gamma(b-a_{_3})\over
\Gamma(a_{_4})\Gamma(b)\Gamma(c_{_1}-a_{_3})\Gamma(c_{_2}-a_{_3})}
x_{_7}^{-a_{_3}}
\nonumber\\
&&\hspace{0.0cm}\times
H_{{\rm\mathrm{VIII}}}\left(\left.\begin{array}{c}
(a_{_3},a_{_1},a_{_2}),(a_{_4}-a_{_3},b-a_{_3})\\(c_{_1}-a_{_3},c_{_2}-a_{_3})
\end{array}\right|\left.\begin{array}{c}
({x_{_8}\over x_{_7}},{1\over x_{_7}},x_{_1},x_{_2},\\
x_{_3},x_{_4},x_{_5},x_{_6})\end{array}\right.\right)
\nonumber\\
&&\hspace{0.0cm}
+{\Gamma(c_{_1})\Gamma(c_{_2})\Gamma(a_{_3}-a_{_4})\Gamma(b-a_{_4})\over
\Gamma(a_{_3})\Gamma(b)\Gamma(c_{_1}-a_{_4})\Gamma(c_{_2}-a_{_4})}
x_{_7}^{-a_{_4}}
\nonumber\\
&&\hspace{0.0cm}\times
H_{{\rm\mathrm{III}}}\left(\left.\begin{array}{c}
(a_{_2},a_{_1},1-c_{_1}+a_{_4},a_{_4}),1-c_{_2}+a_{_4}\\
(1-a_{_3}+a_{_4},1-b+a_{_4})\end{array}\right|\left.\begin{array}{c}
(x_{_8},{x_{_5}\over x_{_7}},x_{_6},{x_{_4}\over x_{_7}},\\
{x_{_2}\over x_{_7}},x_{_3},{1\over x_{_7}},x_{_1})
\end{array}\right.\right)
\nonumber\\
&&\hspace{0.0cm}
+{\Gamma(c_{_1})\Gamma(c_{_2})\Gamma(a_{_3}-b)\Gamma(a_{_4}-b)\over
\Gamma(a_{_3})\Gamma(a_{_4})\Gamma(c_{_1}-b)\Gamma(c_{_2}-b)}x_{_7}^{-b}
\nonumber\\
&&\hspace{0.0cm}\times
H_{{\rm\mathrm{VII}}}\left(\left.\begin{array}{c}
(a_{_1},a_{_2},1-c_{_2}+b),(1-c_{_1}+b,b)\\(1-a_{_3}+b,1-a_{_4}+b)
\end{array}\right|\left.\begin{array}{c}
(x_{_2},x_{_3}x_{_7},x_{_1}x_{_7},{x_{_8}\over x_{_7}},\\
{x_{_6}\over x_{_7}},{x_{_5}\over x_{_7}},{1\over x_{_7}},
{x_{_4}\over x_{_7}})\end{array}\right.\right)\;.
\label{HF-ConfigIII-24}
\end{eqnarray}

\begin{eqnarray}
&&\widehat{\mathrm{Inv}}_{x_{_8}}H_{{\rm\mathrm{III}}}
\left(\left.\begin{array}{c}(a_{_1},a_{_2},a_{_3},a_{_4}),b\\ (c_{_1},c_{_2})
\end{array}\right| (x_{_1},\cdots,x_{_8})\right)
\nonumber\\
&&\hspace{-0.5cm}=
{\Gamma(b-a_{_3})\Gamma(c_{_2})\over\Gamma(b)\Gamma(c_{_2}-a_{_3})}
(-x_{_8})^{-a_{_3}}
\nonumber\\
&&\hspace{0.0cm}\times
H_{{\rm\mathrm{IV}}}\left(\left.\begin{array}{c}
(a_{_1},a_{_3},a_{_2},a_{_4}),b-a_{_3}\\(c_{_1},c_{_2}-a_{_3})
\end{array}\right|\left.\begin{array}{c}
(x_{_1},x_{_2},x_{_3},{x_{_7}\over x_{_8}},\\
{1\over x_{_8}},x_{_4},x_{_5},x_{_6})\end{array}\right.\right)
\nonumber\\
&&\hspace{0.0cm}
+{\Gamma(a_{_3}-b)\Gamma(c_{_2})\over\Gamma(a_{_3})\Gamma(c_{_2}-b)}
(-x_{_8})^{-b}
\nonumber\\
&&\hspace{0.0cm}\times
H_{{\rm\mathrm{III}}}\left(\left.\begin{array}{c}
(a_{_1},a_{_2},1-c_{_2}+b,a_{_4}),b\\(c_{_1},1-a_{_3}+b)
\end{array}\right|\left.\begin{array}{c}
(x_{_1}x_{_8},x_{_2},x_{_3}x_{_8},{x_{_7}\over x_{_8}},\\
{x_{_5}\over x_{_8}},{x_{_6}\over x_{_8}},{x_{_4}\over x_{_8}},
{1\over x_{_8}})\end{array}\right.\right)\;.
\label{HF-ConfigIII-27}
\end{eqnarray}

\subsection{The reciprocal relations for
$H_{{\rm\mathrm{IV}}}$\label{app1-4}}
\indent\indent
\begin{eqnarray}
&&\widehat{\mathrm{Inv}}_{x_{_1}}H_{{\rm\mathrm{IV}}}
\left(\left.\begin{array}{c}(a_{_1},a_{_2},a_{_3},a_{_4}),b\\ (c_{_1},c_{_2})
\end{array}\right| (x_{_1},\cdots,x_{_8})\right)
\nonumber\\
&&\hspace{-0.5cm}=
{\Gamma(1-b)\Gamma(c_{_1}-c_{_2})\over\Gamma(1-c_{_2})\Gamma(c_{_1}-b)}
(-x_{_1})^{-1+c_{_1}}
\nonumber\\
&&\hspace{0.0cm}\times
H_{{\rm\mathrm{III}}}\left(\left.\begin{array}{c}
(a_{_3},a_{_2},a_{_1},a_{_4}),c_{_1}-c_{_2}\\
(c_{_1},c_{_1}-b)\end{array}\right|\left.\begin{array}{c}
({1\over x_{_1}},x_{_1}x_{_7},x_{_8},x_{_1}x_{_6},\\
x_{_1}x_{_4},x_{_5},x_{_1}x_{_2},x_{_3})\end{array}\right.\right)
\nonumber\\
&&\hspace{0.0cm}
+{\Gamma(1-b)\Gamma(c_{_2}-c_{_1})\over\Gamma(1-c_{_1})\Gamma(c_{_2}-b)}
(-x_{_1})^{-1+c_{_2}}
\nonumber\\
&&\hspace{0.0cm}\times
H_{{\rm\mathrm{VI}}}\left(\left.\begin{array}{c}
(a_{_3},a_{_1},a_{_2},1+b-c_{_2},a_{_4}),1-c_{_2}\\
1+c_{_1}-c_{_2}\end{array}\right|\left.\begin{array}{c}
(x_{_1}x_{_7},x_{_1}x_{_8},{x_{_3}\over x_{_1}},x_{_2},\\
{x_{_5}\over x_{_1}},x_{_4},{1\over x_{_1}},x_{_6})
\end{array}\right.\right)\;.
\label{HF-ConfigIV-4}
\end{eqnarray}

\begin{eqnarray}
&&\widehat{\mathrm{Inv}}_{x_{_2}}H_{{\rm\mathrm{IV}}}
\left(\left.\begin{array}{c}(a_{_1},a_{_2},a_{_3},a_{_4}),b\\ (c_{_1},c_{_2})
\end{array}\right| (x_{_1},\cdots,x_{_8})\right)
\nonumber\\
&&\hspace{-0.5cm}=
{\Gamma(a_{_4}-a_{_1})\Gamma(c_{_1})\over\Gamma(a_{_4})\Gamma(c_{_1}-a_{_1})}
(-x_{_2})^{-a_{_1}}
\nonumber\\
&&\hspace{0.0cm}\times
H_{{\rm\mathrm{VIII}}}\left(\left.\begin{array}{c}
(a_{_1},a_{_2},a_{_3}),(a_{_4}-a_{_1},b)\\
(c_{_1}-a_{_1},c_{_2})\end{array}\right|\left.\begin{array}{c}
({1\over x_{_2}},{x_{_3}\over x_{_2}},x_{_1},x_{_4},\\
x_{_5},x_{_6},x_{_7},x_{_8})\end{array}\right.\right)
\nonumber\\
&&\hspace{0.0cm}
+{\Gamma(a_{_1}-a_{_4})\Gamma(c_{_1})\over\Gamma(a_{_1})
\Gamma(c_{_1}-a_{_4})}(-x_{_2})^{-a_{_4}}
\nonumber\\
&&\hspace{0.0cm}\times
H_{{\rm\mathrm{IV}}}\left(\left.\begin{array}{c}
(1-c_{_1}+a_{_4},a_{_2},a_{_3},a_{_4}),b\\
(1-a_{_1}+a_{_4},c_{_2})\end{array}\right|\left.\begin{array}{c}
(x_{_3},{1\over x_{_2}},x_{_1},{x_{_4}\over x_{_2}},\\
x_{_5},{x_{_6}\over x_{_2}},{x_{_7}\over x_{_2}},x_{_8})
\end{array}\right.\right)\;.
\label{HF-ConfigIV-7}
\end{eqnarray}

\begin{eqnarray}
&&\widehat{\mathrm{Inv}}_{x_{_3}}H_{{\rm\mathrm{IV}}}
\left(\left.\begin{array}{c}(a_{_1},a_{_2},a_{_3},a_{_4}),b\\ (c_{_1},c_{_2})
\end{array}\right| (x_{_1},\cdots,x_{_8})\right)
\nonumber\\
&&\hspace{-0.5cm}=
{\Gamma(1-b)\Gamma(1-a_{_1}-c_{_2})\over\Gamma(1-c_{_2})\Gamma(1-a_{_1}-b)}
(-x_{_3})^{-a_{_1}}
\nonumber\\
&&\hspace{0.0cm}\times
H_{{\rm\mathrm{III}}}\left(\left.\begin{array}{c}
(a_{_2},a_{_1},a_{_3},a_{_4}),a_{_1}+b\\
(c_{_1},a_{_1}+c_{_2})\end{array}\right|\left.\begin{array}{c}
(x_{_1},x_{_4},x_{_5},x_{_6},\\{x_{_2}\over x_{_3}},{1\over x_{_3}},
x_{_7},x_{_8})\end{array}\right.\right)
\nonumber\\
&&\hspace{0.0cm}
+{\Gamma(1-b)\Gamma(-1+a_{_1}+c_{_2})\over\Gamma(a_{_1})\Gamma(c_{_2}-b)}
(-x_{_3})^{-1+c_{_2}}
\nonumber\\
&&\hspace{0.0cm}\times
H_{{\rm\mathrm{IV}}}\left(\left.\begin{array}{c}
(1+b-c_{_2},a_{_2},a_{_3},a_{_4}),-1+a_{_1}+c_{_2}\\
(c_{_1},c_{_2})\end{array}\right|\left.\begin{array}{c}
({x_{_1}\over x_{_3}},x_{_6},{1\over x_{_3}},x_{_4},\\
{x_{_5}\over x_{_3}},x_{_2},x_{_3}x_{_7},x_{_3}x_{_8})
\end{array}\right.\right)\;.
\label{HF-ConfigIV-10}
\end{eqnarray}

\begin{eqnarray}
&&\widehat{\mathrm{Inv}}_{x_{_4}}H_{{\rm\mathrm{IV}}}
\left(\left.\begin{array}{c}(a_{_1},a_{_2},a_{_3},a_{_4}),b\\ (c_{_1},c_{_2})
\end{array}\right| (x_{_1},\cdots,x_{_8})\right)
\nonumber\\
&&\hspace{-0.5cm}=
{\Gamma(a_{_4}-a_{_2})\Gamma(c_{_1})\over\Gamma(a_{_4})\Gamma(c_{_1}-a_{_2})}
(-x_{_4})^{-a_{_2}}
\nonumber\\
&&\hspace{0.0cm}\times
H_{{\rm\mathrm{VIII}}}\left(\left.\begin{array}{c}
(a_{_2},a_{_1},a_{_3}),(a_{_4}-a_{_2},b)\\
(c_{_1}-a_{_2},c_{_2})\end{array}\right|\left.\begin{array}{c}
({1\over x_{_4}},{x_{_5}\over x_{_4}},x_{_1},x_{_2},\\
x_{_3},x_{_6},x_{_7},x_{_8})\end{array}\right.\right)
\nonumber\\
&&\hspace{0.0cm}
+{\Gamma(a_{_2}-a_{_4})\Gamma(c_{_1})\over\Gamma(a_{_2})
\Gamma(c_{_1}-a_{_4})}(-x_{_4})^{-a_{_4}}
\nonumber\\
&&\hspace{0.0cm}\times
H_{{\rm\mathrm{IV}}}\left(\left.\begin{array}{c}
(a_{_1},1-c_{_1}+a_{_4},a_{_3},a_{_4}),b\\
(1-a_{_2}+a_{_4},c_{_2})\end{array}\right|\left.\begin{array}{c}
(x_{_5},{x_{_2}\over x_{_4}},x_{_3},{1\over x_{_4}},\\
x_{_1},{x_{_6}\over x_{_4}},{x_{_7}\over x_{_4}},x_{_8})
\end{array}\right.\right)\;.
\label{HF-ConfigIV-13}
\end{eqnarray}

\begin{eqnarray}
&&\widehat{\mathrm{Inv}}_{x_{_5}}H_{{\rm\mathrm{IV}}}
\left(\left.\begin{array}{c}(a_{_1},a_{_2},a_{_3},a_{_4}),b\\ (c_{_1},c_{_2})
\end{array}\right| (x_{_1},\cdots,x_{_8})\right)
\nonumber\\
&&\hspace{-0.5cm}=
{\Gamma(1-b)\Gamma(1-a_{_2}-c_{_2})\over\Gamma(1-c_{_2})\Gamma(1-a_{_2}-b)}
(-x_{_5})^{-a_{_2}}
\nonumber\\
&&\hspace{0.0cm}\times
H_{{\rm\mathrm{III}}}\left(\left.\begin{array}{c}
(a_{_1},a_{_2},a_{_3},a_{_4}),a_{_2}+b\\
(c_{_1},a_{_2}+c_{_2})\end{array}\right|\left.\begin{array}{c}
(x_{_1},x_{_2},x_{_3},x_{_6},\\
{x_{_4}\over x_{_5}},{1\over x_{_5}},x_{_7},x_{_8})\end{array}\right.\right)
\nonumber\\
&&\hspace{0.0cm}
+{\Gamma(1-b)\Gamma(-1+a_{_2}+c_{_2})\over\Gamma(a_{_2})\Gamma(c_{_2}-b)}
(-x_{_5})^{-1+c_{_2}}
\nonumber\\
&&\hspace{0.0cm}\times
H_{{\rm\mathrm{IV}}}\left(\left.\begin{array}{c}
(a_{_1},1+b-c_{_2},a_{_3},a_{_4}),-1+a_{_2}+c_{_2}\\
(c_{_1},c_{_2})\end{array}\right|\left.\begin{array}{c}
({x_{_1}\over x_{_5}},x_{_2},{x_{_3}\over x_{_5}},x_{_6},\\
{1\over x_{_5}},x_{_4},x_{_5}x_{_7},x_{_5}x_{_8})
\end{array}\right.\right)\;.
\label{HF-ConfigIV-16}
\end{eqnarray}

\begin{eqnarray}
&&\widehat{\mathrm{Inv}}_{x_{_6}}H_{{\rm\mathrm{IV}}}
\left(\left.\begin{array}{c}(a_{_1},a_{_2},a_{_3},a_{_4}),b\\ (c_{_1},c_{_2})
\end{array}\right| (x_{_1},\cdots,x_{_8})\right)
\nonumber\\
&&\hspace{-0.5cm}=
{\Gamma(b-a_{_4})\Gamma(c_{_1})\over\Gamma(b)\Gamma(c_{_1}-a_{_4})}
(-x_{_6})^{-a_{_4}}
\nonumber\\
&&\hspace{0.0cm}\times
H_{{\rm\mathrm{VI}}}\left(\left.\begin{array}{c}
(a_{_3},a_{_1},a_{_2},1+a_{_4}-c_{_1},a_{_4}),1-c_{_2}\\
1+a_{_4}-b\end{array}\right|\left.\begin{array}{c}
({x_{_7}\over x_{_6}},x_{_8},x_{_3},{x_{_2}\over x_{_6}},\\
x_{_5},{x_{_4}\over x_{_6}},x_{_1},{1\over x_{_6}})\end{array}\right.\right)
\nonumber\\
&&\hspace{0.0cm}
+{\Gamma(a_{_4}-b)\Gamma(c_{_1})\over\Gamma(a_{_4})\Gamma(c_{_1}-b)}
(-x_{_6})^{-b}
\nonumber\\
&&\hspace{0.0cm}\times
H_{{\rm\mathrm{VII}}}\left(\left.\begin{array}{c}
(a_{_3},a_{_2},a_{_1}),(1-c_{_2},a_{_4}-b)\\
(c_{_1}-b,1-b)\end{array}\right|\left.\begin{array}{c}
({x_{_7}\over x_{_6}},{x_{_8}\over x_{_6}},{1\over x_{_6}},x_{_1}x_{_6},\\
x_{_5}x_{_6},x_{_4},x_{_3}x_{_6},x_{_2})\end{array}\right.\right)\;.
\label{HF-ConfigIV-19}
\end{eqnarray}

\begin{eqnarray}
&&\widehat{\mathrm{Inv}}_{x_{_7}}H_{{\rm\mathrm{IV}}}
\left(\left.\begin{array}{c}(a_{_1},a_{_2},a_{_3},a_{_4}),b\\ (c_{_1},c_{_2})
\end{array}\right| (x_{_1},\cdots,x_{_8})\right)
\nonumber\\
&&\hspace{-0.5cm}=
{\Gamma(a_{_4}-a_{_3})\Gamma(b-a_{_3})\Gamma(c_{_1})\Gamma(c_{_2})\over\Gamma(a_{_4})
\Gamma(b)\Gamma(c_{_1}-a_{_3})\Gamma(c_{_2}-a_{_3})}x_{_7}^{-a_{_3}}
\nonumber\\
&&\hspace{0.0cm}\times
H_{{\rm\mathrm{IV}}}\left(\left.\begin{array}{c}
(a_{_1},a_{_2},a_{_3},1-c_{_2}+a_{_3}),1-c_{_1}+a_{_3}\\
(1-b+a_{_3},1-a_{_4}+a_{_3})\end{array}\right|\left.\begin{array}{c}
(x_{_6},x_{_3},x_{_2},x_{_5},\\
x_{_4},x_{_1},{1\over x_{_7}},{x_{_8}\over x_{_7}})\end{array}\right.\right)
\nonumber\\
&&\hspace{0.0cm}
+{\Gamma(a_{_3}-a_{_4})\Gamma(b-a_{_4})\Gamma(c_{_1})\Gamma(c_{_2})\over\Gamma(a_{_3})
\Gamma(b)\Gamma(c_{_1}-a_{_4})\Gamma(c_{_2}-a_{_4})}x_{_7}^{-a_{_4}}
\nonumber\\
&&\hspace{0.0cm}\times
H_{{\rm\mathrm{II}}}\left(\left.\begin{array}{c}
(a_{_1},a_{_2},1-c_{_1}+a_{_4},a_{_4}),1-c_{_2}+a_{_4}\\
(1-b+a_{_4},1-a_{_3}+a_{_4})\end{array}\right|\left.\begin{array}{c}
(x_{_8},{x_{_6}\over x_{_7}},{x_{_2}\over x_{_7}},x_{_3},\\
{x_{_4}\over x_{_7}},x_{_5},{1\over x_{_7}},x_{_1})\end{array}\right.\right)
\nonumber\\
&&\hspace{0.0cm}
+{\Gamma(a_{_3}-b)\Gamma(a_{_4}-b)\Gamma(c_{_1})\Gamma(c_{_2})\over\Gamma(a_{_3})
\Gamma(a_{_4})\Gamma(c_{_1}-b)\Gamma(c_{_2}-b)}x_{_7}^{-b}
\nonumber\\
&&\hspace{0.0cm}\times
H_{{\rm\mathrm{VII}}}\left(\left.\begin{array}{c}
(1-c_{_2}+b,a_{_2},a_{_1}),(a_{_3}-b,a_{_4}-b)\\
(c_{_1}-b,1-b)\end{array}\right|\left.\begin{array}{c}
({x_{_6}\over x_{_7}},{1\over x_{_7}},{x_{_8}\over x_{_7}},x_{_1}x_{_7},\\
x_{_5}x_{_7},x_{_4},x_{_3}x_{_7},x_{_2})\end{array}\right.\right)\;.
\label{HF-ConfigIV-23-1}
\end{eqnarray}

\begin{eqnarray}
&&\widehat{\mathrm{Inv}}_{x_{_8}}H_{{\rm\mathrm{IV}}}
\left(\left.\begin{array}{c}(a_{_1},a_{_2},a_{_3},a_{_4}),b\\ (c_{_1},c_{_2})
\end{array}\right| (x_{_1},\cdots,x_{_8})\right)
\nonumber\\
&&\hspace{-0.5cm}=
{\Gamma(b-a_{_3})\Gamma(c_{_2})\over\Gamma(b)\Gamma(c_{_2}-a_{_3})}(-x_{_8})^{-a_{_3}}
\nonumber\\
&&\hspace{0.0cm}\times
H_{{\rm\mathrm{V}}}\left(\left.\begin{array}{c}
(a_{_1},a_{_2},a_{_3},1-c_{_2}+a_{_3},a_{_4}),b-a_{_3}\\
c_{_1}\end{array}\right|\left.\begin{array}{c}
(x_{_1},x_{_2},x_{_3},x_{_4},\\x_{_5},{x_{_7}\over x_{_8}},{1\over x_{_8}},
x_{_6})\end{array}\right.\right)
\nonumber\\
&&\hspace{0.0cm}
+{\Gamma(a_{_3}-b)\Gamma(c_{_2})\over\Gamma(a_{_3})\Gamma(c_{_2}-b)}
(-x_{_8})^{-b}
\nonumber\\
&&\hspace{0.0cm}\times
H_{{\rm\mathrm{IV}}}\left(\left.\begin{array}{c}
(a_{_1},a_{_2},1-c_{_2}+b,a_{_4}),b\\(c_{_1},1-a_{_3}+b)
\end{array}\right|\left.\begin{array}{c}
(x_{_1}x_{_8},x_{_2},x_{_3}x_{_8},x_{_4},\\
x_{_5}x_{_8},{x_{_7}\over x_{_8}},{x_{_6}\over x_{_8}},
{1\over x_{_8}})\end{array}\right.\right)\;.
\label{HF-ConfigIV-26}
\end{eqnarray}

\subsection{The reciprocal relations for
$H_{{\rm\mathrm{V}}}$\label{app1-5}}
\indent\indent
\begin{eqnarray}
&&\widehat{\mathrm{Inv}}_{x_{_1}}H_{{\rm\mathrm{V}}}
\left(\left.\begin{array}{c}(a_{_1},\cdots,a_{_5}),b\\ c
\end{array}\right| (x_{_1},\cdots,x_{_8})\right)
\nonumber\\
&&\hspace{-0.5cm}=
{\Gamma(1-b)\Gamma(1-c-a_{_4})\over\Gamma(1-b-a_{_4})\Gamma(1-c)}
(-x_{_1})^{-a_{_4}}
\nonumber\\
&&\hspace{0.0cm}\times
H_{{\rm\mathrm{I}}}\left(\left.\begin{array}{c}
(b+a_{_4},a_{_1},a_{_2},a_{_3},a_{_4},a_{_5})\\
c+a_{_4}\end{array}\right|\left.\begin{array}{c}
({1\over x_{_1}},x_{_8},{x_{_3}\over x_{_1}},x_{_2},\\
{x_{_5}\over x_{_1}},x_{_4},{x_{_7}\over x_{_1}},x_{_6})
\end{array}\right.\right)
\nonumber\\
&&\hspace{0.0cm}
+{\Gamma(-1+a_{_4}+c)\Gamma(1-b)\over\Gamma(a_{_4})\Gamma(c-b)}
(-x_{_1})^{-1+c}
\nonumber\\
&&\hspace{0.0cm}\times
H_{{\rm\mathrm{II}}}\left(\left.\begin{array}{c}
(a_{_1},a_{_2},a_{_3},a_{_5}),-1+a_{_4}+c\\
(c-b,c)\end{array}\right|\left.\begin{array}{c}
({1\over x_{_1}},x_{_1}x_{_8},x_{_1}x_{_2},x_{_3},\\
x_{_1}x_{_4},x_{_5},x_{_1}x_{_6},x_{_7})\end{array}\right.\right)\;.
\label{HF-ConfigV-4}
\end{eqnarray}

\begin{eqnarray}
&&\widehat{\mathrm{Inv}}_{x_{_2}}H_{{\rm\mathrm{V}}}
\left(\left.\begin{array}{c}(a_{_1},\cdots,a_{_5}),b\\ c
\end{array}\right| (x_{_1},\cdots,x_{_8})\right)
\nonumber\\
&&\hspace{-0.5cm}=
{\Gamma(a_{_5}-a_{_1})\Gamma(c)\over\Gamma(a_{_5})\Gamma(c-a_{_1})}
(-x_{_2})^{-a_{_1}}
\nonumber\\
&&\hspace{0.0cm}\times
H_{{\rm\mathrm{IV}}}\left(\left.\begin{array}{c}
(a_{_3},a_{_2},a_{_1},a_{_4}),1-c+a_{_1}\\
(1-b,1+a_{_1}-a_{_5})\end{array}\right|\left.\begin{array}{c}
(x_{_8},x_{_7},x_{_6},x_{_5},\\x_{_4},x_{_1},{x_{_3}\over x_{_2}},
{1\over x_{_2}})\end{array}\right.\right)
\nonumber\\
&&\hspace{0.0cm}
+{\Gamma(a_{_1}-a_{_5})\Gamma(c)\over\Gamma(a_{_1})\Gamma(c-a_{_5})}
(-x_{_2})^{-a_{_5}}
\nonumber\\
&&\hspace{0.0cm}\times
H_{{\rm\mathrm{V}}}\left(\left.\begin{array}{c}
(1-c+a_{_5},a_{_2},a_{_3},a_{_4},a_{_5}),b\\
1-a_{_1}+a_{_5}\end{array}\right|\left.\begin{array}{c}
(x_{_3},{1\over x_{_2}},x_{_1},{x_{_4}\over x_{_2}},\\
x_{_5},{x_{_6}\over x_{_2}},x_{_7},{x_{_8}\over x_{_2}})
\end{array}\right.\right)\;.
\label{HF-ConfigV-7}
\end{eqnarray}

\begin{eqnarray}
&&\widehat{\mathrm{Inv}}_{x_{_3}}H_{{\rm\mathrm{V}}}
\left(\left.\begin{array}{c}(a_{_1},\cdots,a_{_5}),b\\ c
\end{array}\right| (x_{_1},\cdots,x_{_8})\right)
\nonumber\\
&&\hspace{-0.5cm}=
{\Gamma(a_{_4}-a_{_1})\Gamma(1-b)\over\Gamma(a_{_4})\Gamma(1-a_{_1}-b)}
(-x_{_3})^{-a_{_1}}
\nonumber\\
&&\hspace{0.0cm}\times
H_{{\rm\mathrm{IV}}}\left(\left.\begin{array}{c}
(a_{_3},a_{_2},a_{_1},a_{_5}),a_{_1}+b\\
(c,1+a_{_1}-a_{_4})\end{array}\right|\left.\begin{array}{c}
(x_{_1},x_{_6},x_{_7},x_{_4},\\
x_{_5},x_{_8},{x_{_2}\over x_{_3}},{1\over x_{_3}})
\end{array}\right.\right)
\nonumber\\
&&\hspace{0.0cm}
+{\Gamma(a_{_1}-a_{_4})\Gamma(1-b)\over\Gamma(a_{_1})\Gamma(1-a_{_4}-b)}
(-x_{_3})^{-a_{_4}}
\nonumber\\
&&\hspace{0.0cm}\times
H_{{\rm\mathrm{V}}}\left(\left.\begin{array}{c}
(a_{_4}+b,a_{_2},a_{_3},a_{_4},a_{_5}),a_{_1}-a_{_4}\\
c\end{array}\right|\left.\begin{array}{c}
({x_{_1}\over x_{_3}},x_{_8},{1\over x_{_3}},x_{_4},\\
{x_{_5}\over x_{_3}},x_{_6},{x_{_7}\over x_{_3}},x_{_2})
\end{array}\right.\right)\;.
\label{HF-ConfigV-10}
\end{eqnarray}

\begin{eqnarray}
&&\widehat{\mathrm{Inv}}_{x_{_4}}H_{{\rm\mathrm{V}}}
\left(\left.\begin{array}{c}(a_{_1},\cdots,a_{_5}),b\\ c
\end{array}\right| (x_{_1},\cdots,x_{_8})\right)
\nonumber\\
&&\hspace{-0.5cm}=
{\Gamma(a_{_5}-a_{_2})\Gamma(c)\over\Gamma(a_{_5})\Gamma(c-a_{_2})}
(-x_{_4})^{-a_{_2}}
\nonumber\\
&&\hspace{0.0cm}\times
H_{{\rm\mathrm{IV}}}\left(\left.\begin{array}{c}
(a_{_1},a_{_3},a_{_2},a_{_4}),1-c+a_{_2}\\(1-b,1-a_{_5}+a_{_2})
\end{array}\right|\left.\begin{array}{c}(x_{_8},x_{_3},x_{_2},x_{_7},\\
x_{_6},x_{_1},{x_{_5}\over x_{_4}},{1\over x_{_4}})
\end{array}\right.\right)
\nonumber\\
&&\hspace{0.0cm}
+{\Gamma(a_{_2}-a_{_5})\Gamma(c)\over\Gamma(a_{_2})\Gamma(c-a_{_5})}
(-x_{_4})^{-a_{_5}}
\nonumber\\
&&\hspace{0.0cm}\times
H_{{\rm\mathrm{V}}}\left(\left.\begin{array}{c}
(a_{_1},1-c+a_{_5},a_{_3},a_{_4},a_{_5}),b\\1-a_{_2}+a_{_5}
\end{array}%
\right.\right)\;.
\label{HF-ConfigV-25}
\end{eqnarray}

\subsection{The reciprocal relations for
$H_{{\rm\mathrm{VI}}}$\label{app1-6}}
\indent\indent
\begin{eqnarray}
&&\widehat{\mathrm{Inv}}_{x_{_1}}H_{{\rm\mathrm{VI}}}
\left(\left.\begin{array}{c}(a_{_1},\cdots,a_{_5}),b\\ c
\end{array}%
\right.\right)\;.
\label{HF-ConfigVI-22a}
\end{eqnarray}

\subsection{The reciprocal relations for
$H_{{\rm\mathrm{VII}}}$\label{app1-7}}
\indent\indent
\begin{eqnarray}
&&\widehat{\mathrm{Inv}}_{x_{_1}}H_{{\rm\mathrm{VII}}}
\left(\left.%
\right.\right)\;.
\label{HF-ConfigVII-26}
\end{eqnarray}

\subsection{The reciprocal relations for
$H_{{\rm\mathrm{VIII}}}$\label{app1-8}}
\indent\indent
\begin{eqnarray}
&&\widehat{\mathrm{Inv}}_{x_{_1}}H_{{\rm\mathrm{VIII}}}
\left(\left.%
\right.\right)\;.
\label{HF-ConfigVIII-25}
\end{eqnarray}

\subsection{The reciprocal relations for
$H_{{\rm\mathrm{IX}}}$\label{app1-9}}
\indent\indent
\begin{eqnarray}
&&\widehat{\mathrm{Inv}}_{x_{_1}}H_{{\rm\mathrm{IX}}}
\left(\left.\begin{array}{c}(a_{_1},\cdots,a_{_5}),b\\
c\end{array}%
\right.\right)\;.
\label{HF-ConfigIX-22}
\end{eqnarray}

\subsection{The reciprocal relations for
$H_{{\rm\mathrm{X}}}$\label{app1-10}}
\indent\indent
\begin{eqnarray}
&&\widehat{\mathrm{Inv}}_{x_{_1}}H_{{\rm\mathrm{X}}}
\left(\left.%
\right.\right)\;.
\label{HF-ConfigX-25}
\end{eqnarray}

\section{The generalized Gauss-Kummer relations\label{app2}}
\indent\indent
A transformation relation induced by a permutation in the group
\(S_8\) acting on the matroid column indices is referred to as a
generalized Gauss-Kummer relation if the permutation preserves
the geometric representation of the hypergeometric function
while changing the spanning set of the projective space \(\mathbb{P}^4\).
These relations provide an important tool for investigating the analytic
properties of Feynman integrals in the neighborhood of their singular locus.

Like the reciprocal transformation relations, generalized Gauss-Kummer relations
also possess an involutive property: applying the same Gauss-Kummer transformation
twice yields the identity transformation. This property not only reflects the
underlying algebraic structure of the Gauss-Kummer transformations but also
provides a consistency check on the intermediate results obtained in the derivation
and the final transformation relations.

\subsection{The Gauss-Kummer relations for
$H_{{\rm\mathrm{I}}}$\label{app2-1}}
$\vspace{-1.0cm}$
\begin{eqnarray}
&&H_{{\rm\mathrm{I}}}\left(\left.
\right.\right)\;.
\label{Kummer-Config1-63}
\end{eqnarray}

\subsection{The Gauss-Kummer relations for $H_{{\rm\mathrm{II}}}$\label{app2-2}}
$\vspace{-1.0cm}$
\begin{eqnarray}
&&H_{{\rm\mathrm{II}}}\left(\left.%
\right.\right)\;.
\label{Kummer-Config2-14}
\end{eqnarray}

\subsection{The Gauss-Kummer relations for
$H_{{\rm\mathrm{III}}}$\label{app2-3}}
$\vspace{-1.0cm}$
\begin{eqnarray}
&&H_{{\rm\mathrm{III}}}\left(\left.%
\right.\right)\;.
\label{Kummer-Config3-14}
\end{eqnarray}

\subsection{The Gauss-Kummer relations for
$H_{{\rm\mathrm{IV}}}$\label{app2-4}}
$\vspace{-1.0cm}$
\begin{eqnarray}
&&H_{{\rm\mathrm{IV}}}\left(\left.%
\right.\right)\;.
\label{Kummer-Config4-14}
\end{eqnarray}

\subsection{The Gauss-Kummer relations for
$H_{{\rm\mathrm{V}}}$\label{app2-5}}
$\vspace{-1.0cm}$
\begin{eqnarray}
&&H_{{\rm\mathrm{V}}}\left(\left.%
\right.\right)\;.
\label{Kummer-Config5-22}
\end{eqnarray}

\subsection{The Gauss-Kummer relations for
$H_{{\rm\mathrm{VI}}}$\label{app2-6}}
$\vspace{-1.0cm}$
\begin{eqnarray}
&&H_{{\rm\mathrm{VI}}}\left(\left.%
\right.\right)\;.
\label{Kummer-Config6-22}
\end{eqnarray}

\subsection{The Gauss-Kummer relations for
$H_{{\rm\mathrm{VII}}}$\label{app2-7}}
$\vspace{-1.0cm}$
\begin{eqnarray}
&&H_{{\rm\mathrm{VII}}}\left(\left.%
\right.\right)\;.
\label{Kummer-Config7-8}
\end{eqnarray}

\subsection{The Gauss-Kummer relations for
$H_{{\rm\mathrm{VIII}}}$\label{app2-8}}
$\vspace{-1.0cm}$
\begin{eqnarray}
&&H_{{\rm\mathrm{VIII}}}\left(\left.%
\right.\right)
\label{Kummer-Config8-8}
\end{eqnarray}

\subsection{The Gauss-Kummer relations for
$H_{{\rm\mathrm{IX}}}$\label{app2-9}}
$\vspace{-1.0cm}$
\begin{eqnarray}
&&H_{{\rm\mathrm{IX}}}\left(\left.%
\right.\right)\;.
\label{Kummer-Config9-22}
\end{eqnarray}

\subsection{The Gauss-Kummer relations for
$H_{{\rm\mathrm{X}}}$\label{app2-10}}
$\vspace{-1.0cm}$
\begin{eqnarray}
&&H_{{\rm\mathrm{X}}}\left(\left.%
\right.\right)\;.
\label{Kummer-Config10-14}
\end{eqnarray}

\end{document}